\documentclass[11pt,a4paper]{article}

\usepackage[margin=0.8in]{geometry}
\usepackage{amsmath,amssymb,amsthm,mathtools}
\usepackage{booktabs,tabularx,authblk}
\usepackage{xcolor}
\usepackage{siunitx}
\usepackage{braket}
\usepackage[super,sort&compress]{natbib}
\usepackage{tikz,pgfplots}
\usetikzlibrary{arrows.meta,positioning,fit,calc}
\pgfplotsset{compat=1.18}
\usepackage{graphicx}
\usepackage{pdfpages}
\graphicspath{{figures/}}
\usepackage{setspace,needspace}
\usepackage{xr}
\usepackage[hidelinks]{hyperref}
\usepackage[nameinlink,noabbrev]{cleveref}

\DeclareSIUnit{\photon}{photon}
\crefname{equation}{Eq.}{Eqs.}
\crefname{figure}{Fig.}{Figs.}
\crefname{section}{Sec.}{Secs.}
\crefname{table}{Table}{Tables}
\crefname{theorem}{Theorem}{Theorems}
\Crefname{theorem}{Theorem}{Theorems}
\crefname{proposition}{Proposition}{Propositions}
\Crefname{proposition}{Proposition}{Propositions}
\crefname{lemma}{Lemma}{Lemmas}
\Crefname{lemma}{Lemma}{Lemmas}

\newcommand{\Id}{\mathbb I}

\newcommand{\affiliation}[2][]{\affil[#1]{#2}}

\title{The reconstruction cost of destructive interference with a finite quantum reference}
\author[1]{Carolle Tchodimou}
\author[2]{Philippe Djorw\'{e}}
\author[1]{Serge Guy Nana Engo\thanks{Correspondence to serge.nana-engo@facsciences-uy1.cm}}
\affiliation[1]{Department of Physics, Faculty of Science, University of Yaounde I, P.O. Box 812, Yaounde, Cameroon}
\affiliation[2]{Department of Physics, Faculty of Science, University of Ngaoundere, P.O. Box 454, Ngaoundere, Cameroon}
\date{}

\begin{document}
\maketitle

\begin{abstract}
Destructive interference converts small frequency shifts into photons at an otherwise dark output. A finite quantum phase reference can retain information about the scattering paths and reduce the response. We derive an exact identity relating this deficit to the error of reconstructing the reference by reverse conversion. In a resonant three-mode sensor with $N$ reference excitations shared between two ladders, constant-strength transitions give a deficit of order $N^{-1}$. Matching the transitions to the reference envelope yields $N^{-2}$ scaling, with sharp asymptotic coefficients $\pi^2$ for independent profiles and $5\pi^2/4$ for identical profiles under matched hopping and equal linewidths. With bias optimization at finite modulation frequency, ideal carrier selection and broadband counting require frequency-to-linewidth ratios of order $N$ and $N^2$, respectively, to preserve this scaling. Sideband leakage sets these orders even under bounded independent single-tone control with flat reservoirs.
\end{abstract}

\section*{Introduction}

Synthetic gauge fields forged by parametric drives underpin modern non-reciprocal photonics, microwave circulation \cite{sliwa2015reconfigurable,chapman2017widely}, optomechanical isolation \cite{peterson2017demonstration,fang2017generalized,bernier2017nonreciprocal} and electro-optic routing \cite{herrmann2022mirror}. The same control enables coherent--dissipative interference \cite{metelmann2015nonreciprocal,fang2012realizing,estep2014magnetic,sounas2017nonreciprocal}. In a three-mode interferometer, a relative phase imprinted by the drive cancels the detector output at resonance, turning a small local frequency shift $\theta$ into a quadratic increase in the detection probability. An ideal classical drive supplies a phase without tracking the state of the field that sets it. Once that control field is quantized and bounded, however, every conversion between signal and output exchanges an excitation with the drive. Much as the fringe visibility of a quantized beam splitter depends on its photon number \cite{bertet2001complementarity}, the recoil can encode which-path information. Even when the detected amplitudes cancel exactly, reverse conversions need not reconstruct the initial reference state. Related atom--field studies quantify entanglement generated by quantized control fields \cite{vanEnk2002control,silberfarb2004entanglement}. Quantizing the pump of a parametric amplifier likewise changes its signal correlations \cite{hillery1984parametric}. The resulting response deficit can persist when both detected paths leave the same final reference state.

Finite quantum reference frames and Wigner--Araki--Yanase asymmetry constraints provide a resource perspective on this recoil \cite{bartlett2007reference,gour2008resource,ahmadi2013way,ozawa2002conservative,karasawa2007conservation,marvian2014extending,tajima2020coherence}. Related bounds quantify the energy required to implement reversible quantum operations \cite{geaBanacloche2002minimum,chiribella2021energy}, while autonomous clocks quantify the accuracy of timekeeping \cite{erker2017autonomous,woods2019autonomous,woods2022quantum,pearson2021measuring}. Sine envelopes also yield a phase-estimation variance approaching $\pi^2/N^2$ \cite{pegg1989phase,buzek1999optimal,berry2000optimal}. For reversible quantum operations, the required reference energy scales as the inverse square root of the allowed implementation error \cite{chiribella2021energy}. These results concern different operational quantities. Here the reference controls the conversion itself, and the sensor must combine exact extinction at zero shift with a large first-order detector amplitude. Phase visibility alone does not fix that amplitude. Reverse conversion must also reconstruct the initial reference, a condition that makes the attainable coefficient depend on whether the two rail profiles can be engineered independently.

Here we study a resonant three-mode sensor controlled by two quantum reference ladders. The inverse-square scaling and sinusoidal envelopes have precedents in quantum phase estimation, but the quantity optimized here is the detector response under exact destructive interference. A phase distribution that is sharply localized does not by itself specify how the scattering process returns the reference. We derive an identity that connects the lost response to the mismatch of the two reverse conversions with the initial state. It exposes a further cost when the two conversion profiles must have identical magnitudes.

The distinction matters when the reference is treated as part of the scatterer. A detector can receive no photon at resonance even though the amplitudes needed to recover the initial reference do not match. The response to a nearby shift then depends on how these amplitudes combine. We use the identity to obtain sharp asymptotic coefficients for independent and identical profiles in the two-rail model. We also examine how the collection of frequency sidebands changes the modulation frequency needed to preserve the scaling. The resulting tradeoff connects the symmetry of the conversion profiles, the bandwidth of the readout and the resources required to operate the reference.

\section*{Results}

\subsection*{Quantum recoil at a dark-port interferometer}
\label{sec:platform}
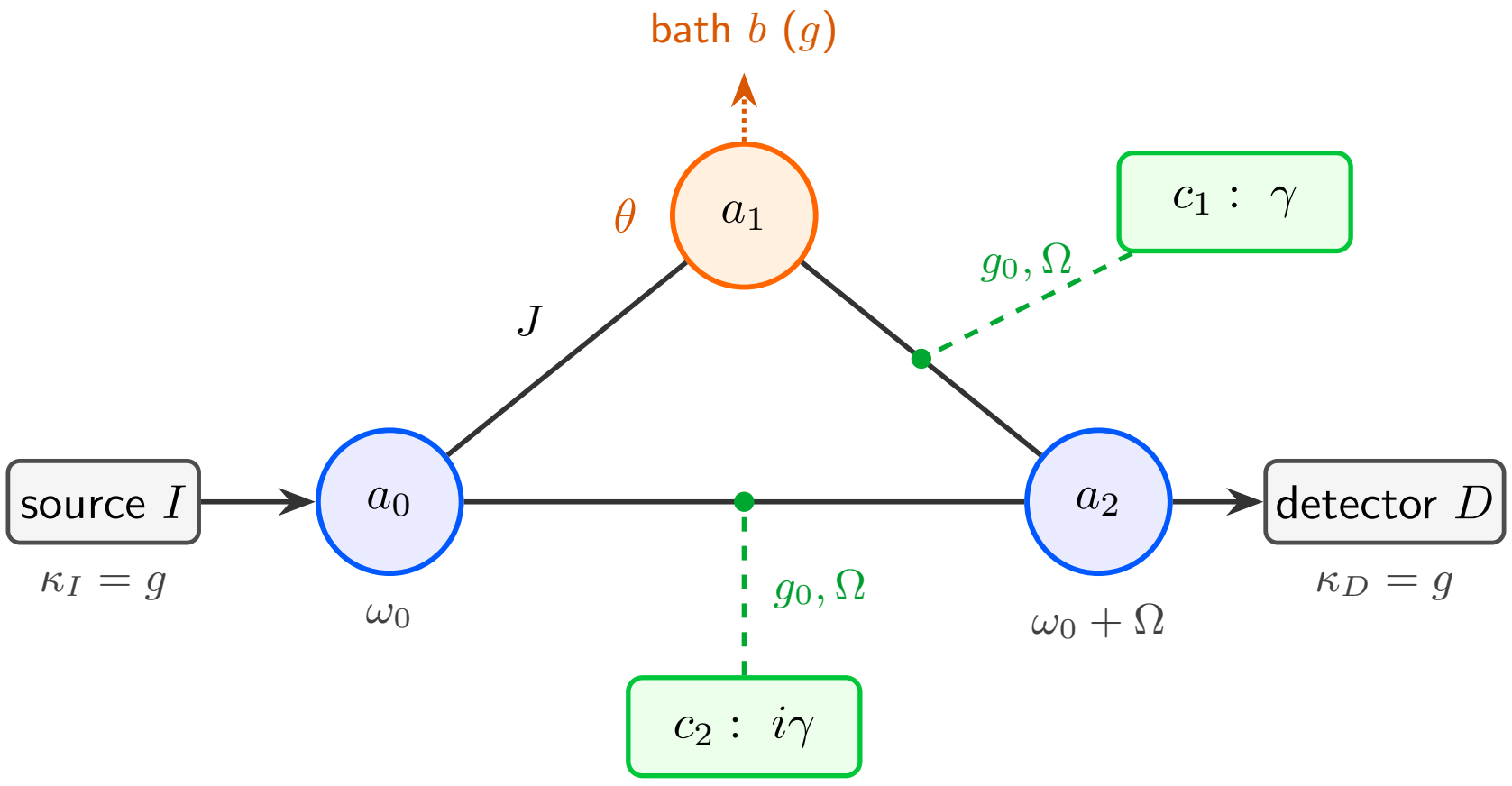
\begin{figure}[t]
\centering
\begin{tikzpicture}[scale=1.0,>=Stealth,font=\sffamily\small,
  mode/.style={circle,draw=blue!65!cyan,fill=blue!8!white,line width=1.1pt,minimum size=10.5mm,inner sep=1pt},
  target/.style={circle,draw=orange!80!red,fill=orange!12!white,line width=1.1pt,minimum size=10.5mm,inner sep=1pt},
  port/.style={rectangle,rounded corners=2.5pt,draw=black!70,fill=black!4,line width=0.9pt,minimum width=14mm,minimum height=6mm,inner sep=2pt},
  refbox/.style={rectangle,draw=green!55!teal,fill=green!8!white,line width=1.0pt,rounded corners=3pt,minimum width=17mm,minimum height=7.2mm},
  link/.style={line width=1.05pt,draw=black!80},
  reclink/.style={line width=1.0pt,dashed,draw=green!55!teal!85!black}]
  \node[target] (a1) at (0,2.1) {$a_1$};
  \node[mode] (a0) at (-2.6,0) {$a_0$};
  \node[mode] (a2) at (2.6,0) {$a_2$};
  \node[below=2pt of a0,font=\sffamily\footnotesize,text=black!75] {$\omega_0$};
  \node[below=2pt of a2,font=\sffamily\footnotesize,text=black!75] {$\omega_0+\Omega$};
  \node[port] (src) at (-4.7,0) {source $I$};
  \node[port] (det) at (4.7,0) {detector $D$};
  \node[below=2pt of src,font=\sffamily\footnotesize,text=black!75] {$\kappa_I=g$};
  \node[below=2pt of det,font=\sffamily\footnotesize,text=black!75] {$\kappa_D=g$};
  \draw[->,link] (src) -- (a0);
  \draw[->,link] (a2) -- (det);
  \draw[link] (a0) -- node[above left=1pt,font=\sffamily\footnotesize] {$J$} (a1);
  \draw[link] (a1) -- coordinate (upper) (a2);
  \draw[link] (a0) -- coordinate (lower) (a2);
  \draw[->,densely dotted,line width=0.95pt,draw=orange!80!red!85!black] (a1) -- ++(0,1.05) node[above,font=\sffamily\footnotesize,text=orange!80!red!85!black] {bath $b$ ($g$)};
  \node[left=3pt,text=orange!80!red!85!black,font=\sffamily\small] at (a1.west) {$\theta$};
  \node[refbox] (c1) at (3.6,2.2) {$c_1:\ \gamma$};
  \node[refbox] (c2) at (0,-1.65) {$c_2:\ i\gamma$};
  \draw[reclink] (c1) -- node[above=1pt,font=\sffamily\footnotesize,text=green!55!teal!80!black] {$g_0,\Omega$} (upper);
  \draw[reclink] (c2) -- node[right=2pt,font=\sffamily\footnotesize,text=green!55!teal!80!black] {$g_0,\Omega$} (lower);
  \fill[green!55!teal!85!black] (upper) circle (2.1pt) (lower) circle (2.1pt);
\end{tikzpicture}
\caption{\textbf{Dark-port interferometer controlled by a quantized phase reference.} An incident photon reaches detector mode $a_2$ either directly by absorbing a quantum from reference mode $c_2$ or via the frequency-shifted target mode $a_1$ by absorbing from $c_1$. Modes $a_0,a_1$ share frequency $\omega_0$, and $a_2$ sits at $\omega_0+\Omega$; the relative phase between the reference amplitudes $\gamma$ and $i\gamma$ enforces destructive interference at $\theta=0$.}
\label{fig:setup}
\end{figure}

A narrowband single photon enters mode $0$ of a resonant three-mode network (\cref{fig:setup}). The unknown frequency shift $\theta$ acts on mode $1$, whose bath is inaccessible, and photons leaving mode $2$ are registered with overall injection--collection efficiency $0<p=\eta_I\eta_D\le1$. Each optical mode has radiative linewidth $g$ (amplitude decay $g/2$); we measure detuning in linewidths as $h=\theta/g$, so the Fisher information scales as $F_h=g^2 F_\theta$.

In the frame rotating at the common frequency of modes $0$ and $1$, the microscopic Hamiltonian is
\begin{equation}
\begin{aligned}
H_{\mathrm{micro}}(\theta)
={}&\theta a_1^\dagger a_1+\Omega\left(a_2^\dagger a_2+c_1^\dagger c_1+c_2^\dagger c_2\right)
+J\left(a_1^\dagger a_0+a_0^\dagger a_1\right)\\
&+g_0\left(c_1+c_1^\dagger\right)\left(a_2^\dagger a_1+a_1^\dagger a_2\right)
+g_0\left(c_2+c_2^\dagger\right)\left(a_2^\dagger a_0+a_0^\dagger a_2\right),
\end{aligned}
\label{eq:Hmicro}
\end{equation}
where real $J$ and $g_0$ couple the optical modes to two bosonic reference modes $c_1,c_2$ at frequency $\Omega$ (matching the offset of mode $2$). In the interaction picture generated by the $\Omega$ terms, $c_\ell a_2^\dagger$ is resonant while $c_\ell^\dagger a_2^\dagger$ oscillates at $2\Omega$. Preparing the chiral coherent state $\ket{\psi_{\mathrm{ref}}}=\ket{\gamma}_{c_1}\ket{i\gamma}_{c_2}$ with mean total occupation $N_{\mathrm{mod}}=2|\gamma|^2$ ($\gamma>0$) and normalizing $J=g/2$, $g_0|\gamma|=g/2$ ($g_0=g/\sqrt{2N_{\mathrm{mod}}}$) produces a directional link matching the direct hopping. In the rotating-wave approximation (RWA), $H_{\mathrm{RWA}}(\theta)=H_{\mathrm{circ}}(\theta)+V_{\mathrm{recoil}}$, with fluctuation coupling $V_{\mathrm{recoil}}=(g/\sqrt{2N_{\mathrm{mod}}})(\delta c_1 a_2^\dagger a_1+\delta c_2 a_2^\dagger a_0+\mathrm{h.c.})$ and ideal single-excitation circulator generator
\begin{equation}
H_{\mathrm{circ}}(\theta)=\frac{g}{2}\begin{pmatrix}
-i & 1 & -i\\
1 & -i & 1\\
i & 1 & -i
\end{pmatrix}
+\theta\,\ket{1}\!\bra{1}.
\label{eq:Hcirc}
\end{equation}
At $\theta=0$, the ideal propagator $G_0:=gH_{\mathrm{circ}}^{-1}(0)$ satisfies $[G_0]_{20}=0$, cancelling the detector port with elastic column $S=(0,i,0)^T$ and slope $g\,\partial_\theta S_{2,0}|_{\theta=0}=-i[G_0\ket{1}\!\bra{1}G_0]_{20}=-i$. For a quantized phase reference, collecting the amplitudes into a vector $S_D(h)$ indexed by orthogonal final reference states defines the leakage $q:=\|S_D(0)\|^2$, response norm $\eta_{\mathrm{tot}}:=\|\partial_h S_D(0)\|^2$, and click probability $P_{\mathrm{click}}(h)=p\|S_D(h)\|^2$. We distinguish the \emph{response deficit} $1-\eta_{\mathrm{tot}}$ from the \emph{information deficit} $1-I/(4p)$ for a given readout. At exact extinction the response deficit equals the limiting binary count-information deficit as $h\to0$. With nonzero background the two generally differ (readout tiers are catalogued in Supplementary \cref{si:tab:S-readout} and \cref{si:sec:S-conventions}).

\begin{figure}[t]
\centering
\includegraphics[width=0.60\linewidth]{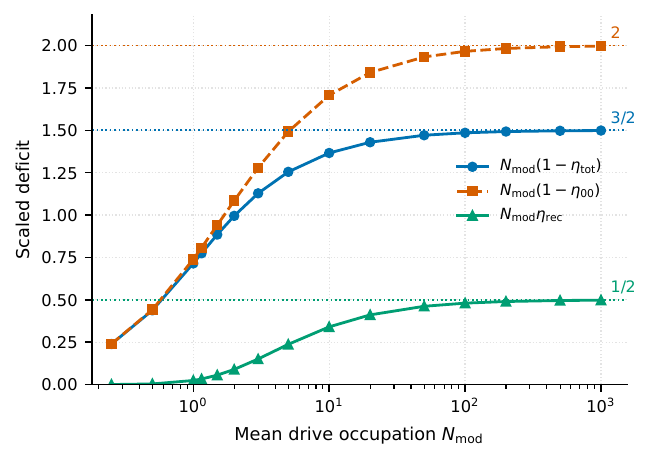}
\caption{\textbf{Recoil redistributes the dark-port response.} Scaled elastic deficit $N_{\mathrm{mod}}(1-\eta_{00})$ (orange) approaches $2$. Collecting the inelastic recoil channel $N_{\mathrm{mod}}\eta_{\mathrm{rec}}$ (green) restores $1/2$, leaving the net deficit $N_{\mathrm{mod}}(1-\eta_{\mathrm{tot}})\to 3/2$ (blue). Dotted guides mark the analytical asymptotes.}
\label{fig:recoil}
\end{figure}

In the RWA, a coherent drive preserves exact extinction at $h=0$, yet its zero-point fluctuations reduce the detector slope through two-step virtual emission and reabsorption of a reference quantum. Eliminating the single-recoil sector produces an effective self-energy $H_{\mathrm{eff}}=H_{\mathrm{circ}}(0)-(ig/N_{\mathrm{mod}})\ket{2}\bra{2}+O(N_{\mathrm{mod}}^{-2})$ (Supplementary \cref{si:sec:S-recoil}), broadening the detector linewidth by $2g/N_{\mathrm{mod}}$ without shifting its resonance. The resulting elastic slope yields $\eta_{00}=1-2/N_{\mathrm{mod}}+O(N_{\mathrm{mod}}^{-2})$. Counting without resolving the final reference state also includes the channel leaving one excitation in $c_1$, with derivative amplitude $d_{10}=i/\sqrt{2N_{\mathrm{mod}}}+O(N_{\mathrm{mod}}^{-3/2})$ and response contribution $\eta_{\mathrm{rec}}=1/(2N_{\mathrm{mod}})+O(N_{\mathrm{mod}}^{-2})$, whereas emission into $c_2$ is suppressed by $[G_0]_{20}=0$ to third order. Summing orthogonal channels restores one quarter of the elastic loss (\cref{fig:recoil}):
\begin{equation}
1-\eta_{\mathrm{tot}}=\frac{3}{2N_{\mathrm{mod}}}+O(N_{\mathrm{mod}}^{-2}),
\qquad
\eta_{\mathrm{rec}}=\frac{1}{2N_{\mathrm{mod}}}+O(N_{\mathrm{mod}}^{-2}).
\label{eq:recoil-law}
\end{equation}

For an arbitrary centered fluctuation state $\ket{\phi}$ with finite third number moment, the same second-order expansion gives $1-\eta_{\mathrm{tot}}=\langle\phi|C|\phi\rangle/(2N_{\mathrm{mod}})+O_\phi(N_{\mathrm{mod}}^{-3/2})$ (Supplementary \cref{si:eq:S-Coperator}). In the chiral basis $a_\pm=(\delta c_1\pm i\delta c_2)/\sqrt2$, exact extinction holds if and only if $a_+\phi=0$. On this dark subspace, $\braket{C}$ depends solely on the fluctuations of $a_-$, achieving the minimum at fixed fluctuation energy $e=\braket{n_1+n_2}$ (Supplementary \cref{si:sec:S-nogo}):
\begin{equation}
 \min_{q=0}\braket{C}=3+e-\sqrt{e(e+1)}.
 \label{eq:energy-dark}
\end{equation}
For a fixed centered dark fluctuation state with the finite-moment assumptions above, the leading deficit obeys the Fano-factor law
\begin{equation}
 \lim_{N_{\mathrm{mod}}\to\infty}N_{\mathrm{mod}}(1-\eta_{\mathrm{tot}})=\frac{5+F}{4},
 \label{eq:fano-dark}
\end{equation}
where $F=\lim_{N_{\mathrm{mod}}\to\infty}\operatorname{Var}(N_{\mathrm{tot}})/N_{\mathrm{mod}}$ is the asymptotic total-number Fano factor. This limit need not be uniform when the fluctuation state or squeezing grows with $N_{\mathrm{mod}}$. The two rails encode a relative $U(1)$ phase. At fixed total number their Schwinger representation has spin $N/2$, and the dark harmonic state is a Fock state of the chiral mode. With a common physical coupling across number sectors, the fixed-number cost and the mismatch from number fluctuations contribute $5/4$ and $F/4$ to the scaled deficit, respectively (Supplementary \cref{si:eq:S-sector-fano}). Taking the large-$N_{\mathrm{mod}}$ limit at fixed squeezing before increasing $r$, dark-mode squeezing ($F=e^{-2r}$) suppresses the coherent deficit from $3/2$ toward $5/4$ through pair correlations \cite{weedbrook2012,yurke1986su2} (by about \qty{9}{\percent} at $r=\num{0.4}$), whereas states populating the bright mode $a_+$—such as a two-mode squeezed vacuum, despite lowering $\braket{C}$ to $\sqrt{15}-1$—induce leakage that degrades counting. Moreover, retaining coherent reference labels after a click at unit access gives the resolved symmetric logarithmic derivative (SLD) information $\eta_{\mathrm{SLD}}=F_{\mathrm{SLD}}/4$. At exact extinction we use its limit from nonzero shift, since the pointwise SLD can differ at the rank change:
\begin{equation}
 \lim_{N_{\rm mod}\to\infty}2N_{\rm mod}(1-\eta_{\rm SLD})
 =\begin{cases}
 \braket{C}+\dfrac{2[\operatorname{Re}\langle a_+^\dagger a_-^\dagger\rangle]^2}{\braket{n_+}}, & \braket{n_+}>0,\\[2.5ex]
 \braket{C}, & a_+\phi=0,
 \end{cases}
 \label{eq:resolved-cost}
\end{equation}
exhibiting non-commuting limits $N_{\mathrm{mod}}\to\infty$ and $\braket{n_+}\to0$ near the dark boundary (Supplementary \cref{si:sec:S-nogo}). For the reduced detected optical state, with other outputs and the final reference traced out, exact extinction makes the output at $h=0$ vacuum. Its squared fidelity with the output at $h$ is $1-P_{\rm click}(h)$. Binary counting therefore attains the local Bures information in the limit for the shift magnitude \cite{safranek2017discontinuities}:
\begin{equation}
 \lim_{h\to0} I_{\mathrm{click}}(h)
 =\lim_{h\to0}\frac{[P'_{\mathrm{click}}(h)]^2}{P_{\mathrm{click}}(h)[1-P_{\mathrm{click}}(h)]}
 =4p\eta_{\mathrm{tot}}.
 \label{eq:counting-opt}
\end{equation}
The model is non-regular at $h=0$, where the pointwise SLD information can differ from this limit. This statement does not optimize measurements on all outputs and the reference. Resolving the sign requires either a known bias $b\ne0$ (regular information $I_{\mathrm{click}}(b)$) or an external phase reference. An uncancelled quadrature background instead makes the zero-shift count slope vanish.

\subsection*{Exact reconstruction identity and inverse-square scaling}
\label{sec:heisenberg}

In the displaced harmonic regime above, the inverse-$N_{\mathrm{mod}}$ floor stems from the $\sqrt{k}$ bosonic matrix elements and the non-negativity of the dark-mode Fano factor ($F\ge0$). Whether this $1/N$ scaling is fundamental or an artifact of harmonic coupling can be tested by replacing the bosonic operators with two finite ladders sharing exactly $N$ excitations,
\begin{equation}
H_{\mathrm{phase}}
=J\left(a_1^\dagger a_0+a_0^\dagger a_1\right)
+J\left(a_2^\dagger a_1 F_1+F_1^\dagger a_1^\dagger a_2\right)
+J\left(a_2^\dagger a_0 F_2+F_2^\dagger a_0^\dagger a_2\right),
\label{eq:Hphase}
\end{equation}
where $F_\ell\ket{k}=f_\ell(k)\ket{k-1}$ ($F_\ell\ket{0}=0$) lowers rail $\ell$ with nonzero amplitude $f_\ell(k)$ in units of $J=g/2$. Excitation conservation restricts any input $\ket{c}=\sum_{k=0}^N c_k\ket{N-k,k}$ to $N$ orthogonal detector states, so each output state combines two adjacent initial occupations. Destructive interference cancels the detector at resonance if and only if
\begin{equation}
 f_1(N-j)c_j+i f_2(j+1)c_{j+1}=0.
 \label{eq:matching}
\end{equation}

For constant couplings ($f_1=f_2=1$), \cref{eq:matching} uniquely selects the uniform superposition $c_k=i^k/\sqrt{N+1}$ for every $N\ge1$. Eliminating modes $0$ and $1$ leaves an open chain whose interior deficit terms cancel pairwise, isolating boundary truncation at the two ends of the ladder (Supplementary \cref{si:eq:S-path-cost}). The exact response is $\eta_{\mathrm{tot}}=1/2$ at $N=1$, and for all $N\ge2$ satisfies
\begin{equation}
 \frac{11}{10(N+1)}\le 1-\eta_{\mathrm{tot}}\le\frac{9}{8(N+1)},
 \qquad
 1-\eta_{\mathrm{tot}}=\frac{\sqrt{5}/2+O(2^{-N})}{N+1}.
 \label{eq:dark-cost}
\end{equation}
Ordinary bosonic lowering ($f(k)=\sqrt{2k/N}$) similarly yields a binomial dark state with $1-\eta_{\mathrm{tot}}=5/(4N)+O(N^{-2})$. By contrast, the sine state $c_k=i^k s_k$ with $s_k=\sqrt{2/(N+2)}\sin[\pi(k+1)/(N+2)]$ suppresses both endpoints \cite{pegg1989phase,buzek1999optimal,berry2000optimal} and lowers the response deficit to $\pi^2/(N+2)^2+O(N^{-3})$, yet under constant links creates a leaky background $q_{\mathrm{leak}}=\pi^2/[4(N+2)^2]+O(N^{-3})$ that destroys local count information at $h=0$ for all $N>1$ (Supplementary \cref{si:sec:S-chain}).

The reconstruction identity applies independently of the choice of matched profile.

\paragraph{Reconstruction identity.}
Consider one incident excitation in the resonant three-mode model with equal radiative linewidths $g$, $J=g/2$, and no additional unmodelled loss. Let $c$ be the normalized initial reference, and let $F_1,F_2$ be the dimensionless conversion operators in \cref{eq:Hphase}. Assume exact extinction, $F_2c=iF_1c$. Define the phase-adjusted detector response $y=4M^{-1}F_1c$, with $\eta_{\mathrm{tot}}=\|y\|^2$ and
\[
 M=2\Id+F_1F_1^\dagger+F_2F_2^\dagger
   -i(F_1F_2^\dagger+F_2F_1^\dagger).
\]
For finite ladders, or on the common domain where these operators and products are defined, the response deficit satisfies (Supplementary \cref{si:eq:S-mismatch})
\begin{equation}
 1-\eta_{\mathrm{tot}}
 =\frac12\left(\|F_1^\dagger y-c\|^2+\|F_2^\dagger y+ic\|^2\right).
 \label{eq:reconstruction}
\end{equation}
Indeed, eliminating the source and target modes gives $My=4F_1c$. Taking the real part of $y^\dagger My=4y^\dagger F_1c$ and using $F_2c=iF_1c$ completes both squares. The identity concerns the response at extinction. Its interpretation as limiting binary count information requires the readout conditions above, and its form depends on the stated scattering model.

The two norms on the right-hand side of \cref{eq:reconstruction} compare states in the same reference Hilbert space. The first compares the reverse conversion along one rail with the prepared state. The second compares the other reverse conversion with that state after accounting for the relative phase imposed by the dark condition. Both terms are nonnegative. In particular, extinction fixes a relation between forward amplitudes, while a vanishing deficit would also require both reverse operations to reproduce the reference with their prescribed phases.

This interpretation is local in the frequency shift. The vector $y$ is the detector slope after removal of a common phase, so its squared norm measures the response available when orthogonal final reference states are summed. The identity does not say that a click leaves the reference unchanged, nor does it assign a probability of successful restoration after an arbitrary interrogation. It instead expresses the deficit in a quantity that can be inferred from the limiting count likelihood as a sum of two squared reconstruction errors. The distinction is useful when comparing controls that produce the same zero-shift dark state but have different transition strengths.

Projecting each adjacent pair in \cref{eq:reconstruction} onto the line fixed by \cref{eq:matching} converts this identity into a discrete Dirichlet gradient inequality (Supplementary \cref{si:sec:S-matched,si:sec:S-identical}). For equal linewidths and $J=g/2$, every exactly dark preparation with nonzero rail transitions satisfies $1-\eta_{\mathrm{tot}}\ge\pi^2/(N+6)^2$, and hence
\begin{equation}
 \liminf_{N\to\infty} N^2(1-\eta_{\mathrm{tot}})\ge \pi^2,
 \label{eq:matched-opt}
\end{equation}
For the sine envelope $s_k$ defined above, the profile $f_1(k)=s_{k-1}/s_k$, $f_2(k)=1$ attains this constant asymptotically. If the two rails share the same magnitude profile, with $J=g/2$ and equal linewidths, the reflection constraint adds one quarter to the leading gradient cost:
\begin{equation}
 \liminf_{N\to\infty}N^2(1-\eta_{\mathrm{tot}})\ge\frac{5\pi^2}{4}.
 \label{eq:matched}
\end{equation}
The choice $f_1(k)=f_2(k)=\sqrt{s_{k-1}/s_k}$ attains the bound asymptotically. These are sharp asymptotic constants for the specified resonant two-rail model at exact extinction. The displayed profiles need not minimize the deficit at every finite $N$. Reaching the asymptotic bounds requires retuning the occupation-dependent transitions as $N$ changes.

The origin of the two coefficients can be seen by considering the neighboring occupations in \cref{eq:matching}. For an independent choice of links, the ratio of the two strengths can follow the ratio of adjacent envelope amplitudes. One rail can therefore be held constant while the other is adjusted. For the sine envelope the amplitudes vanish at the extrapolated ends of the ladder, reducing the endpoint contribution. The remaining cost is controlled by the change of the envelope between neighboring occupations.

Identical profiles impose an additional relation because a link sampled at occupation $k$ on one rail is sampled at the reflected occupation on the other. The forward dark condition then fixes the envelope under reflection. The reverse errors cannot in general be minimized independently at each pair of sites. In the continuum limit the reflection relation forces an extra contribution to the squared error, equal to one quarter of the leading gradient cost. The resulting ratio $5/4$ compares the leading coefficients under the same linewidth and hopping assumptions. It is not a statement that every finite-$N$ device with identical links has exactly a $25\%$ larger deficit.

The finite-$N$ lower bound and the asymptotically saturating constructions answer different questions. The former constrains every allowed dark preparation at a given excitation number. The latter supplies a sequence of devices in which the transition strengths change with $N$. The shift from $N+6$ in the bound to $N+2$ in the sine-envelope scale affects finite-size comparisons. A fit at modest $N$ need not recover the limiting coefficient even when the device follows the prescribed profile.

\begin{figure}[t]
\centering
\includegraphics[width=0.92\linewidth]{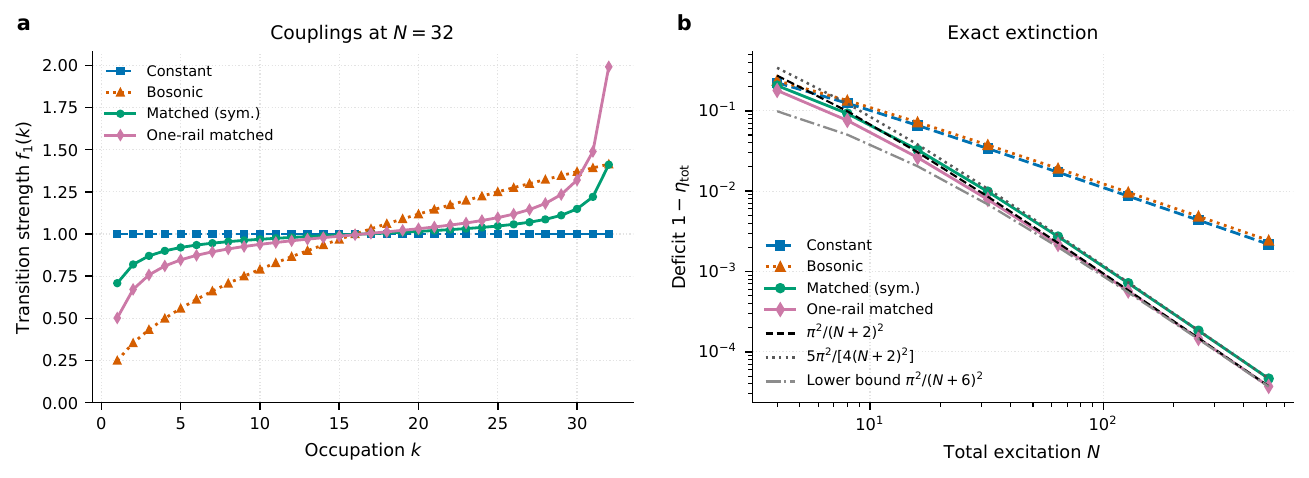}
\caption{\textbf{Matching the coupling profile shifts the response deficit at extinction from $O(N^{-1})$ to $O(N^{-2})$.} \textbf{a}, First-rail transition strengths $f_1(k)$ in units of $J$ at $N=32$ ($f_2=f_1$ except for one-rail asymptotically optimal, where $f_2=1$). \textbf{b}, Response deficit $1-\eta_{\mathrm{tot}}$ at exact extinction. Dashed and dotted guides display the asymptotic scales $\pi^2/(N+2)^2$ and $5\pi^2/[4(N+2)^2]$. The dash-dotted guide is the finite-$N$ lower bound within the resonant two-rail model $\pi^2/(N+6)^2$.}
\label{fig:matched}
\end{figure}

\subsection*{Finite modulation frequency and carrier selection}
\label{sec:finite}
Beyond the RWA, a real quadrature drive couples the photon to both lowering and raising transitions \cite{bloch1940magnetic,shirley1965solution,sambe1973steady}, scattering photons into distinct sidebands. For matched hopping $J=g/2$, extinction across all detector harmonics at zero shift would require $(F_1+iF_2)\phi=0$ and $(F_1^\dagger+iF_2^\dagger)\phi=0$ simultaneously, which fails at every finite positive modulation frequency $\Omega$ for the classical drive, the bosonic reference and all fixed-excitation ladders of \cref{eq:matched-opt,eq:matched} (including bounded extensions above $N$). The counter-rotating penalty also occurs for classical modulation. The Markov model assumes flat reservoir coupling near both $\omega_0+\Omega$ and $\omega_0-\Omega$, with $\omega_0>\Omega$ for the lower sideband to be an open channel. At high frequency, the leading leakage scales as $(g/\Omega)^2$ (Supplementary \cref{si:sec:S-infinite}).

Writing $\epsilon=g/(2\Omega)$, the readout bandwidth sets how fast $\Omega/g$ must grow with $N$ to retain inverse-square sensitivity in the fixed matched designs under bias optimization ($|h|\le1$, flat Markov reservoirs, frequency-independent access $p$, no false clicks). Under ideal carrier selection—counting only the resonant detector frequency—counter-rotating terms displace the carrier by $-\epsilon V/2$ (where $V$ is the resonant signal slope). A bias of order $\epsilon$, such as $h=-\epsilon$ in the proof, gives a quadratic frequency penalty (Supplementary \cref{si:sec:S-rail-bias,si:sec:S-broadband}):
\begin{equation}
 \kappa_0\left(N^{-2}+\epsilon^2\right)\le 1-\sup_{|h|\le1}\frac{I_{\rm car}(h)}{4p}\le K_0\left(N^{-2}+\epsilon^2\right),
 \label{eq:carrier-law}
\end{equation}
for uniform $N,\epsilon,p$-independent constants $\kappa_0,K_0>0$ (valid for $N\ge N_0$, $0<\epsilon\le\epsilon_0$). Thus $\Omega/g\gtrsim N$ is both necessary and sufficient in order of magnitude.

\begin{figure}[t]
\centering
\includegraphics[width=0.92\linewidth]{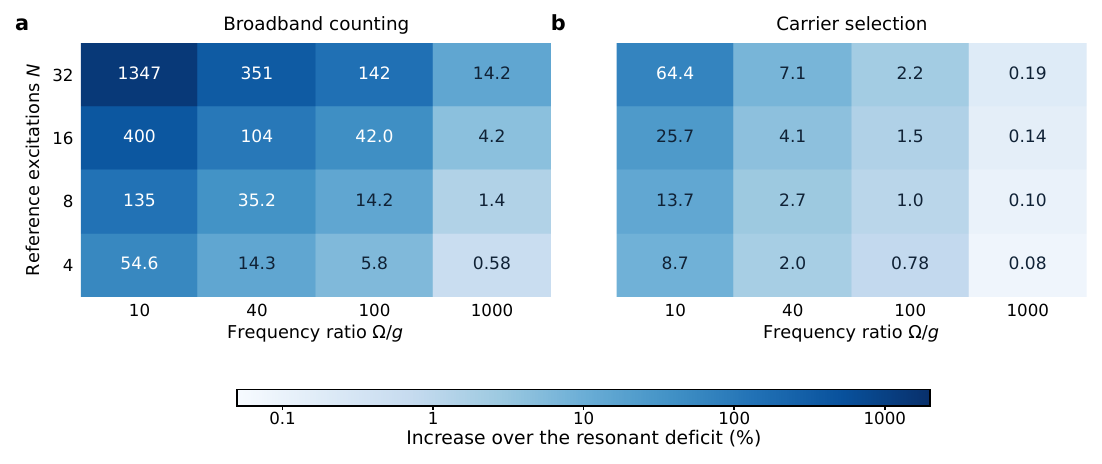}
\caption{\textbf{Carrier selection lowers the required modulation frequency.} Percentage increase $100[(1-\max_h\mathcal K)/(1-\eta_N)-1]$ over the resonant deficit for \textbf{a} broadband counting and \textbf{b} ideal carrier selection, using identical matched rails (\cref{eq:matched}) at $p=1$ with bias optimized over $-1\le h\le1$.}
\label{fig:bandwidth}
\end{figure}

By contrast, broadband counting sums all sidebands into a single click probability. The orthogonal sideband competes with the signal at small bias, pushing the optimal bias to $|h_{\rm opt}|\sim\sqrt{\epsilon}$ and leaving a linear penalty in $\epsilon$ (Supplementary \cref{si:sec:S-broadband}):
\begin{equation}
 1-\sup_{|h|\le1}\mathcal K(h,\epsilon)
 =1-\eta_N+2\sqrt{3-p}\,\epsilon+O\!\left(\epsilon^{3/2}+\epsilon/N\right),
 \label{eq:broadband-law}
\end{equation}
where $\mathcal K=I_{\rm click}/(4p)$. Preserving an $O(N^{-2})$ deficit under broadband counting therefore demands $\Omega/g\gtrsim N^2$. These frequency exponents cannot be improved by retuning the state, independent transition weights or pump phases within the bounded single-tone model ($\|F_\ell\|\le2$, $[F_1,F_2^\dagger]=0$, $0\le J/g\le3/4$, $|h|\le1$): near-ideal information forces almost unit routing into the target bath and thereby a nonzero counter-rotating amplitude. Explicit inequalities valid at every finite excitation number and frequency are derived in Supplementary \cref{si:sec:S-active-bounds}. At $N=16$, $p=1$ and $\Omega/g=10$, the deficit rises from \num{0.0327} (RWA) to \num{0.0411} under carrier selection versus \num{0.1633} under broadband counting (\cref{fig:bandwidth}). For classical modulation at zero bias with unit carrier transmission and residual sideband transmission $\tau$, the high-frequency limit reduces to
\begin{equation}
 \lim_{\Omega/g\to\infty}\frac{I_\tau(0)}{4p}=\frac{1}{1+4\tau}. \label{eq:finite-count}
\end{equation}
This limit assumes a classical modulation. A quantum reference can retain path information in distinct final reference states. For a filter with carrier transmission $\alpha$ and sideband transmission $\beta$, the effective carrier access is $p\alpha$ and the relative sideband transmission is $\beta/\alpha$. Fixed insertion loss reduces information per incident photon. In the classical high-frequency, zero-bias limit, retaining an $O(N^{-2})$ deficit relative to the transmitted carrier requires $\beta/\alpha=O(N^{-2})$. Finite rejection requires a separate likelihood calculation.

The two frequency requirements arise from different ways of using the scattered field. Carrier selection rejects the outgoing sideband before forming the binary likelihood. A residual carrier displacement can then be compensated to leading order by changing the bias, leaving a cost quadratic in $g/\Omega$. Broadband counting retains the sideband but discards its frequency label. Near extinction, clicks generated by that channel contribute to the probability without providing the same leading slope as the carrier. Moving the bias away from the dark point reduces their relative weight, at the price of moving away from the maximum of the resonant information.

The optimal broadband bias balances these effects. The leakage is of order $(g/\Omega)^2$, whereas the optimized information deficit contains a term of order $g/\Omega$. This difference explains why a small background probability can matter substantially for a local estimation task. The result depends on the binary readout and the available bias adjustment. A measurement that resolves the outgoing frequency, or a filter with finite insertion loss and rejection, defines a different likelihood. The ideal carrier result gives a benchmark for that design choice. It does not imply that a physical filter can reject the sideband without reducing the carrier transmission.

The visibility bound gives a useful interpretation of the matched profiles. For a smooth sine envelope the adjacent amplitudes change slowly through the middle of the ladder and vanish at the extrapolated endpoints. Its aligned visibility approaches one with a deficit of order $N^{-2}$. This is the same order as the optimal response deficit, but the two quantities need not have the same coefficient. In particular, imposing identical profiles changes the reverse-conversion cost while leaving the chosen sine envelope unchanged. The response therefore contains information about the conversion dynamics that is absent from the phase visibility alone.

\subsection*{Phase visibility and transition errors}
\label{sec:optionb}
For aligned reference amplitudes the canonical visibility is $\mathcal V_{\mathrm{ref}}=\sum_{k=0}^{N-1}|c_k||c_{k+1}|$. The reconstruction deficit obeys $1-\eta_{\mathrm{tot}}\ge1-\mathcal V_{\mathrm{ref}}$ in the resonant two-rail model (Supplementary \cref{si:sec:S-optionb}). The Holevo variance $\mathcal V_{\mathrm{ref}}^{-2}-1$ approaches $2(1-\mathcal V_{\mathrm{ref}})$ near unit visibility. For the sine envelope the square root of the Holevo variance scales as $\pi/(N+2)$.
Static transition errors break the cancellation condition. For independent relative errors of standard deviation $\sigma$, bias adjustment gives a leading excess deficit proportional to $\sigma$, whereas recalibrating the state gives a contribution proportional to $\sigma^2$ (Supplementary \cref{si:eq:S-nominal-disorder,si:eq:S-calibrated-disorder}). In these limits the corresponding scales for preserving an inverse-square deficit are $\sigma=O(N^{-2})$ and $O(N^{-1})$. Recalibration assumes that the link errors can be measured and the reference prepared accordingly.

The distinction is visible in the statistics of the output. With a fixed nominal state, unequal errors in adjacent conversion amplitudes generate a background even at zero shift. Adjusting the bias suppresses the relative contribution of that background but also reduces the resonant response. Recalibration instead changes the ratios of the prepared amplitudes to restore cancellation for the measured links. Common errors on paired links have a different effect from independent errors because they can preserve the forward cancellation condition. The remaining reverse-conversion error still changes the response. Thus a calibration procedure should characterize both the mismatch between paired links and the variation of their common strength.

\section*{Discussion}
\label{sec:discussion}
The reconstruction identity separates extinction from recovery of the reference by reverse conversion. A reference can erase the which-path record at the detector while failing to return to its initial state. Constant links leave a boundary contribution of order $N^{-1}$. Tailoring the transitions to the reference envelope suppresses this contribution and attains the sharp $N^{-2}$ scale within the resonant two-rail model. Independent and identical profiles incur different costs. The distinction connects a property of the control to an observable slope, while retaining the constraints imposed by the scattering dynamics.

The quantity $4p\eta_{\mathrm{tot}}$ is the limiting binary count information as the bias approaches extinction. At the dark point, opposite shifts can produce the same likelihood. Signed estimation requires a known bias or an additional phase reference, and finite-sample performance depends on the resulting click probability. A local information coefficient therefore does not specify how many interrogations are needed to resolve a particular signed shift. The bounded estimation example in Supplementary \cref{si:sec:S-readout} illustrates how the count likelihood and the allowed parameter interval enter that assessment. The frequencies collected by the detector also matter. Ideal carrier selection and broadband counting impose different modulation-frequency requirements.

The excitation scaling alone does not imply inverse-square scaling with total energy. If each reference excitation carries energy $\hbar\Omega$, the prepared reference energy is $E_{\mathrm{ref}}=N\hbar\Omega$. At fixed linewidth $g$, choosing the smallest modulation frequency of the required order gives $\Omega/g\propto N$ for ideal carrier selection and $\Omega/g\propto N^2$ for broadband counting. The corresponding reference energies scale as $\hbar g N^2$ and $\hbar g N^3$, respectively, up to design-dependent constants. These are resource scalings for the specified frequency-preservation criterion and control class. The flat-bath model also requires an open lower sideband, so increasing the modulation frequency at fixed carrier eventually exceeds the assumed bath window. These energy estimates exclude the probe, the apparatus that prepares the state and the work of resetting it.

The same frequency ratio can be increased by narrowing the linewidth at fixed $\Omega$. In that case the characteristic scattering time grows as $1/g$. Preserving the inverse-square deficit then requires a longer interrogation scale as $N$ increases, even though the energy per reference excitation is fixed. The precise duration of a trial also depends on the input wave packet, the detection window and the preparation sequence. Neither the stationary scattering calculation nor the count-information limit sets a repetition rate. An assessment at fixed total energy or fixed laboratory time would need to include these costs and any recovery of the reference after each trial.

The matched profiles require conversion matrix elements that depend on occupation. A possible route is number-selective control using an anharmonic auxiliary system, provided the relevant transitions can be resolved while maintaining their relative phases. The required selectivity and coherence depend on the device. At larger $N$, more transition amplitudes must be calibrated together, and the static-error analysis shows why bias adjustment alone can become restrictive. Recalibrating the reference state relaxes the scaling of the allowed link errors in the stated weak-disorder regime, provided those errors can be measured and the adjusted state prepared.

Three tests address different parts of the proposal. A numerical scattering calculation checks the response of the assumed Hamiltonian. A spatial resonator array can represent the resonant transfer matrix and test interference along the associated paths. It does not reproduce quantum-reference recoil (Supplementary \cref{si:sec:S-array}). A device with a quantized reference can test the preparation, recoil and reconstruction together.

The two-excitation microwave proposal compares two coupling strengths for the same reference state. The matched and reference settings share the harmonic ratio of successive transition amplitudes, so the contrast can be tested without separately engineering each transition. A direct test of the scattering law compares click probabilities at one known bias. At $h=-\num{0.40}$, the predicted contrast under the noise and access conditions of Supplementary \cref{si:sec:S-microwave} equals three standard errors for about \num{4.81e5} shots per configuration, or \qty{9.6}{\second} of counting at an assumed repetition rate of \qty{100}{\kilo\hertz}.

Measuring the information is a separate task, requiring both the click probability and its derivative with respect to the shift. The three-bias protocol in Supplementary \cref{si:sec:S-microwave} estimates the difference between finite-difference information fractions at a smaller bias. The predicted separation of three estimated standard errors requires about \num{5.54e7} shots per bias and configuration, or 55 minutes of counting across the six settings at the same repetition rate. Both estimates assume independent binomial sampling and calibrated access; preparation, reset, filter tuning and systematic errors are excluded. Establishing the asymptotic exponent further requires measurements across excitation sectors.

The frequency and static-disorder analyses identify distinct design constraints on the inverse-square regime. Ideal carrier selection changes the required growth of $\Omega/g$ from quadratic to linear in $N$, whereas state recalibration changes the tolerated independent transition-error scale from $O(N^{-2})$ to $O(N^{-1})$ in the corresponding weak-disorder limit. Relaxing either constraint leaves the other to be addressed. The resulting architecture requirements distinguish the cost of restoring the reference from that of preserving its response at finite modulation frequency. A complete implementation of the optimal occupation-dependent profiles remains to be demonstrated; the excitation scaling alone does not imply an advantage at equal total energy or interrogation time.

\section*{Methods}
\label{sec:methods}

\paragraph{Notation.} Throughout, $S$ denotes the scattering matrix, $F$ the asymptotic total-number Fano factor, $F_\theta$ and $F_h=g^2 F_\theta$ the dimensional and dimensionless Fisher informations, and $F_{1,2}$ the weighted lowering operators. The normalized count-information fraction is $\mathcal K=I_{\rm click}/(4p)$, $\Omega$ is the modulation frequency (symplectic forms use $\Omega_{jk}$), and $c_{1,2}$ ($\delta c_{1,2}$) are reference annihilation operators (fluctuations).

\paragraph{Model assumptions.}
The resonant analysis uses a single narrowband probe photon, flat Markov baths and scalar access efficiency $p=\eta_I\eta_D$. The target bath is inaccessible. The optical model is linear in the probe excitation, with no Kerr terms. The finite-frequency extension retains the sidebands under the flat-bath assumptions specified in Supplementary \cref{si:sec:S-infinite}.\par

\subsection*{Scattering reduction}
In the resonant bosonic regime, the imaginary part of the generator is $-g\Id/2$, giving a uniform resolvent bound $\|H^{-1}\|\le 2/g$ for states with finite number moments. At fixed excitation $N$, the two-rail sector spans $3N+2$ states; eliminating modes $0$ and $1$ reduces scattering to an open chain of $N$ detector amplitudes (Supplementary \cref{si:eq:S-chain,si:eq:S-return}). Constant couplings leave only endpoint contributions, whereas variable couplings yield the reconstruction identity \cref{eq:reconstruction}.

The finite ladders are specified by their lowering matrix elements and their Hermitian conjugates. For each excitation number, the optical and reference states are restricted to the conserved sector containing one incident photon. The detector states have one fewer reference excitation than the source and target states. This gives a finite scattering problem even when the underlying reference modes are bosonic. The reduction retains the phases of the conversion amplitudes. Independent diagonal phase conventions on the rails can remove the phases of nonzero links without changing the response norm.

The lower bounds are obtained by projecting the reverse-conversion errors onto the direction orthogonal to each allowed pair of link amplitudes. For identical magnitudes the reflected pairs are further constrained by the common profile. The uniform large-$N$ argument controls the envelope gradient and the weak limits of the return errors. The frequency bounds instead use the damped resolvent on the harmonic ladder and estimates uniform in the stated control domain. Finite-sector numerical checks and symbolic identities test the implementation of these reductions. They do not replace the uniform estimates in the supplementary proofs.

\subsection*{Response and information}
The detector amplitude is differentiated by inserting the target projector between two resolvents. Binary detection traces out the reference. The count information is evaluated from the Bernoulli likelihood, with the extinction limit taken from nonzero detuning. Finite-frequency calculations retain the outgoing sidebands in a harmonic scattering equation (Supplementary \cref{si:sec:S-controls}). Static disorder is evaluated using paired draws across profiles and calibration protocols, as described in the supplement.

\paragraph{Use of a large language model.}
A large language model assisted with language editing, scientific drafting, analytical checks and the development and debugging of numerical code. The authors take full responsibility for the content of the article.

\section*{Data availability}
The data supporting the findings of this study are available within the paper and its Supplementary Information files. The numerical source data will be supplied with the submission for referee inspection. All results are theoretical predictions. A public repository with a persistent DOI will be made available upon acceptance.

\section*{Code availability}
The calculation scripts, figure and table generators, dependency versions, random seeds, automated tests and reproduction instructions will be supplied in the review archive at submission. A public repository with a persistent DOI will be made available upon acceptance. The analytical proofs are given in the Supplementary Information.

{\small
\bibliographystyle{naturemag}
\bibliography{03_track_F_references}

@article{erker2017autonomous,
  author  = {Erker, Paul and Mitchison, Mischa T. and Silva, Ralph and Woods, Mischa P. and Brunner, Nicolas and Huber, Marcus},
  title   = {Autonomous quantum clocks: does thermodynamics limit our ability to measure time?},
  journal = {Physical Review X},
  volume  = {7},
  pages   = {031022},
  year    = {2017},
  doi     = {10.1103/PhysRevX.7.031022}
}

@article{woods2022quantum,
  author  = {Woods, Mischa P. and Silva, Ralph and P{\"u}tz, Gabriel and Stupar, Sandra and Renner, Renato},
  title   = {Quantum clocks are more accurate than classical ones},
  journal = {PRX Quantum},
  volume  = {3},
  pages   = {010319},
  year    = {2022},
  doi     = {10.1103/PRXQuantum.3.010319}
}

@article{pegg1989phase,
  author  = {Pegg, David T. and Barnett, Stephen M.},
  title   = {Phase properties of the quantized single-mode electromagnetic field},
  journal = {Physical Review A},
  volume  = {39},
  pages   = {1665--1675},
  year    = {1989},
  doi     = {10.1103/PhysRevA.39.1665}
}

@article{weedbrook2012,
  author  = {Weedbrook, Christian and Pirandola, Stefano and Garc{\'i}a-Patr{\'o}n, Ra{\'u}l and Cerf, Nicolas J. and Ralph, Timothy C. and Shapiro, Jeffrey H. and Lloyd, Seth},
  title   = {Gaussian quantum information},
  journal = {Reviews of Modern Physics},
  volume  = {84},
  number  = {2},
  pages   = {621--669},
  year    = {2012},
  doi     = {10.1103/RevModPhys.84.621}
}

@article{safranek2017discontinuities,
  author  = {\v{S}afr{\'a}nek, Dominik},
  title   = {Discontinuities of the quantum {F}isher information and the {B}ures metric},
  journal = {Physical Review A},
  volume  = {95},
  number  = {5},
  pages   = {052320},
  year    = {2017},
  doi     = {10.1103/PhysRevA.95.052320}
}

@article{woods2019autonomous,
  author  = {Woods, Mischa P. and Silva, Ralph and Oppenheim, Jonathan},
  title   = {Autonomous quantum machines and finite-sized clocks},
  journal = {Annales Henri Poincar{\'e}},
  volume  = {20},
  pages   = {125--218},
  year    = {2019},
  doi     = {10.1007/s00023-018-0736-9}
}

@article{pearson2021measuring,
  author  = {Pearson, Anna N. and Guryanova, Yelena and Erker, Paul and Laird, Edward A. and Briggs, G. Andrew D. and Huber, Marcus and Ares, Natalia},
  title   = {Measuring the thermodynamic cost of timekeeping},
  journal = {Physical Review X},
  volume  = {11},
  number  = {2},
  pages   = {021029},
  year    = {2021},
  doi     = {10.1103/PhysRevX.11.021029}
}

@article{marvian2014extending,
  author  = {Marvian, Iman and Spekkens, Robert W.},
  title   = {Extending {N}oether's theorem by quantifying the asymmetry of quantum states},
  journal = {Nature Communications},
  volume  = {5},
  pages   = {3821},
  year    = {2014},
  doi     = {10.1038/ncomms4821}
}

@article{geaBanacloche2002minimum,
  author  = {Gea-Banacloche, Julio},
  title   = {Minimum energy requirements for quantum computation},
  journal = {Physical Review Letters},
  volume  = {89},
  number  = {21},
  pages   = {217901},
  year    = {2002},
  doi     = {10.1103/PhysRevLett.89.217901}
}

@article{ozawa2002conservative,
  author  = {Ozawa, Masanao},
  title   = {Conservative quantum computing},
  journal = {Physical Review Letters},
  volume  = {89},
  number  = {5},
  pages   = {057902},
  year    = {2002},
  doi     = {10.1103/PhysRevLett.89.057902}
}

@article{tajima2020coherence,
  author  = {Tajima, Hiroyasu and Shiraishi, Naoto and Saito, Keiji},
  title   = {Coherence cost for violating conservation laws},
  journal = {Physical Review Research},
  volume  = {2},
  number  = {4},
  pages   = {043374},
  year    = {2020},
  doi     = {10.1103/PhysRevResearch.2.043374}
}

@article{berry2000optimal,
  author  = {Berry, Dominic W. and Wiseman, Howard M.},
  title   = {Optimal states and almost optimal adaptive measurements for quantum interferometry},
  journal = {Physical Review Letters},
  volume  = {85},
  number  = {24},
  pages   = {5098--5101},
  year    = {2000},
  doi     = {10.1103/PhysRevLett.85.5098}
}

@article{yurke1986su2,
  author  = {Yurke, Bernard and McCall, Samuel L. and Klauder, John R.},
  title   = {{SU(2)} and {SU(1,1)} interferometers},
  journal = {Physical Review A},
  volume  = {33},
  number  = {6},
  pages   = {4033--4054},
  year    = {1986},
  doi     = {10.1103/PhysRevA.33.4033}
}

@article{shirley1965solution,
  author  = {Shirley, Jon H.},
  title   = {Solution of the {S}chr{\"o}dinger equation with a {H}amiltonian periodic in time},
  journal = {Physical Review},
  volume  = {138},
  number  = {4B},
  pages   = {B979--B987},
  year    = {1965},
  doi     = {10.1103/PhysRev.138.B979}
}

@article{sambe1973steady,
  author  = {Sambe, Hideo},
  title   = {Steady states and quasienergies of a quantum-mechanical system in an oscillating field},
  journal = {Physical Review A},
  volume  = {7},
  number  = {6},
  pages   = {2203--2213},
  year    = {1973},
  doi     = {10.1103/PhysRevA.7.2203}
}

@article{bloch1940magnetic,
  author  = {Bloch, Felix and Siegert, Arnold},
  title   = {Magnetic resonance for nonrotating fields},
  journal = {Physical Review},
  volume  = {57},
  number  = {6},
  pages   = {522--527},
  year    = {1940},
  doi     = {10.1103/PhysRev.57.522}
}

@article{fang2012realizing,
  author  = {Fang, Kejie and Yu, Zongfu and Fan, Shanhui},
  title   = {Realizing effective magnetic field for photons by controlling the phase of dynamic modulation},
  journal = {Nature Photonics},
  volume  = {6},
  number  = {11},
  pages   = {782--787},
  year    = {2012},
  doi     = {10.1038/nphoton.2012.236}
}

@article{estep2014magnetic,
  author  = {Estep, Nicholas A. and Sounas, Dimitrios L. and Soric, Jason and Al{\`u}, Andrea},
  title   = {Magnetic-free non-reciprocity and isolation based on parametrically modulated coupled-resonator loops},
  journal = {Nature Physics},
  volume  = {10},
  number  = {12},
  pages   = {923--927},
  year    = {2014},
  doi     = {10.1038/nphys3134}
}

@article{metelmann2015nonreciprocal,
  author  = {Metelmann, Anja and Clerk, Aashish A.},
  title   = {Nonreciprocal photon transmission and amplification via reservoir engineering},
  journal = {Physical Review X},
  volume  = {5},
  number  = {2},
  pages   = {021025},
  year    = {2015},
  doi     = {10.1103/PhysRevX.5.021025}
}

@article{sounas2017nonreciprocal,
  author  = {Sounas, Dimitrios L. and Al{\`u}, Andrea},
  title   = {Non-reciprocal photonics based on time modulation},
  journal = {Nature Photonics},
  volume  = {11},
  number  = {12},
  pages   = {774--783},
  year    = {2017},
  doi     = {10.1038/s41566-017-0051-x}
}

@article{sliwa2015reconfigurable,
  author  = {Sliwa, K. M. and Hatridge, M. and Narla, A. and Shankar, S. and Frunzio, L. and Schoelkopf, R. J. and Devoret, M. H.},
  title   = {Reconfigurable {J}osephson circulator/directional amplifier},
  journal = {Physical Review X},
  volume  = {5},
  number  = {4},
  pages   = {041020},
  year    = {2015},
  doi     = {10.1103/PhysRevX.5.041020}
}

@article{chapman2017widely,
  author  = {Chapman, Benjamin J. and Rosenthal, Eric I. and Kerckhoff, Joseph and Moores, Bradley A. and Vale, Leila R. and Mates, J. A. B. and Hilton, Gene C. and Lalumi{\`e}re, Kevin and Blais, Alexandre and Lehnert, K. W.},
  title   = {Widely tunable on-chip microwave circulator for superconducting quantum circuits},
  journal = {Physical Review X},
  volume  = {7},
  number  = {4},
  pages   = {041043},
  year    = {2017},
  doi     = {10.1103/PhysRevX.7.041043}
}

@article{peterson2017demonstration,
  author  = {Peterson, G. A. and Lecocq, F. and Cicak, K. and Simmonds, R. W. and Aumentado, J. and Teufel, J. D.},
  title   = {Demonstration of efficient nonreciprocity in a microwave optomechanical circuit},
  journal = {Physical Review X},
  volume  = {7},
  number  = {3},
  pages   = {031001},
  year    = {2017},
  doi     = {10.1103/PhysRevX.7.031001}
}

@article{fang2017generalized,
  author  = {Fang, Kejie and Luo, Jie and Metelmann, Anja and Matheny, Matthew H. and Marquardt, Florian and Clerk, Aashish A. and Painter, Oskar},
  title   = {Generalized non-reciprocity in an optomechanical circuit via synthetic magnetism and reservoir engineering},
  journal = {Nature Physics},
  volume  = {13},
  number  = {5},
  pages   = {465--471},
  year    = {2017},
  doi     = {10.1038/nphys4009}
}

@article{bernier2017nonreciprocal,
  author  = {Bernier, Nathan R. and T{\'o}th, L{\'a}szl{\'o} D. and Koottandavida, A. and Ioannou, M. A. and Malz, D. and Nunnenkamp, A. and Feofanov, A. K. and Kippenberg, Tobias J.},
  title   = {Nonreciprocal reconfigurable microwave optomechanical circuit},
  journal = {Nature Communications},
  volume  = {8},
  pages   = {604},
  year    = {2017},
  doi     = {10.1038/s41467-017-00447-1}
}

@article{herrmann2022mirror,
  author  = {Herrmann, Jason F. and Ansari, Vahid and Wang, Jiahui and Witmer, Jeremy D. and Fan, Shanhui and Safavi-Naeini, Amir H.},
  title   = {Mirror symmetric on-chip frequency circulation of light},
  journal = {Nature Photonics},
  volume  = {16},
  number  = {8},
  pages   = {603--608},
  year    = {2022},
  doi     = {10.1038/s41566-022-01026-7}
}

@article{chiribella2021energy,
author={Chiribella, Giulio and Yang, Yuxiang and Renner, Renato},
title={Fundamental Energy Requirement of Reversible Quantum Operations},
journal={Phys. Rev. X},volume={11},pages={021014},year={2021},doi={10.1103/PhysRevX.11.021014}}

@article{bertet2001complementarity,
  author  = {Bertet, P. and Osnaghi, S. and Rauschenbeutel, A. and Nogues, G. and Auffeves, A. and Brune, M. and Raimond, J. M. and Haroche, S.},
  title   = {A complementarity experiment with an interferometer at the quantum--classical boundary},
  journal = {Nature},
  volume  = {411},
  pages   = {166--170},
  year    = {2001},
  doi     = {10.1038/35075517}
}

@article{buzek1999optimal,
  author  = {Bu{\v{z}}ek, V. and Derka, R. and Massar, S.},
  title   = {Optimal quantum clocks},
  journal = {Physical Review Letters},
  volume  = {82},
  number  = {10},
  pages   = {2207--2210},
  year    = {1999},
  doi     = {10.1103/PhysRevLett.82.2207}
}

@article{bartlett2007reference,
  author  = {Bartlett, Stephen D. and Rudolph, Terry and Spekkens, Robert W.},
  title   = {Reference frames, superselection rules, and quantum information},
  journal = {Reviews of Modern Physics},
  volume  = {79},
  number  = {2},
  pages   = {555--609},
  year    = {2007},
  doi     = {10.1103/RevModPhys.79.555}
}

@article{karasawa2007conservation,
  author  = {Karasawa, Tokishiro and Ozawa, Masanao},
  title   = {Conservation-law-induced quantum limits for physical realizations of the quantum {NOT} gate},
  journal = {Physical Review A},
  volume  = {75},
  number  = {3},
  pages   = {032324},
  year    = {2007},
  doi     = {10.1103/PhysRevA.75.032324}
}

@article{gour2008resource,
  author  = {Gour, Gilad and Spekkens, Robert W.},
  title   = {The resource theory of quantum reference frames: manipulations and monotones},
  journal = {New Journal of Physics},
  volume  = {10},
  pages   = {033023},
  year    = {2008},
  doi     = {10.1088/1367-2630/10/3/033023}
}

@article{ahmadi2013way,
  author  = {Ahmadi, Mehdi and Jennings, David and Rudolph, Terry},
  title   = {The {Wigner--Araki--Yanase} theorem and the quantum resource theory of asymmetry},
  journal = {New Journal of Physics},
  volume  = {15},
  pages   = {013057},
  year    = {2013},
  doi     = {10.1088/1367-2630/15/1/013057}
}

@article{vanEnk2002control,
  author = {van Enk, S. J. and Kimble, H. J.},
  title = {On the classical character of control fields in quantum information processing},
  journal = {Quantum Information and Computation},
  volume = {2},
  pages = {1--13},
  year = {2002},
  doi = {10.26421/qic2.1-1}
}

@article{silberfarb2004entanglement,
  author = {Silberfarb, Andrew and Deutsch, Ivan H.},
  title = {Entanglement generated between a single atom and a laser pulse},
  journal = {Physical Review A},
  volume = {69},
  pages = {042308},
  year = {2004},
  doi = {10.1103/PhysRevA.69.042308}
}

@article{hillery1984parametric,
  author = {Hillery, Mark S. and Zubairy, M. Suhail},
  title = {Path-integral approach to the quantum theory of the degenerate parametric amplifier},
  journal = {Physical Review A},
  volume = {29},
  pages = {1275},
  year = {1984},
  doi = {10.1103/PhysRevA.29.1275}
}
}

\section*{Acknowledgements}
The authors received no specific funding for this work.

\section*{Author contributions}
All authors conceived the study. C.T. and P.D. developed the methods and performed the formal analysis. C.T. implemented the calculations and prepared the figures. C.T. and S.G.N.E. validated the results. S.G.N.E. supervised the study and wrote the first draft. All authors reviewed and edited the manuscript.

\section*{Competing interests}
The authors declare no competing interests.

\clearpage


\section*{Supplementary material}

# Supplementary Information: The reconstruction cost of destructive interference with a finite quantum reference


Carolle Tchodimou, Philippe Djorwé, and Serge Guy Nana Engo


This supplement derives the reconstruction identity and the fixed-excitation bounds, then treats finite modulation frequency and transition errors.

## S1 Conventions and scattering observables

Throughout, the target optical coupling sets the frequency unit $g = 1$ and all angles are in radians. The displacement occupation is $N_{\mathrm{mod}} = 2|\gamma|^2$, equal to the total mean reference occupation for the coherent phase reference state $|\gamma\rangle_{c_1} |i\gamma\rangle_{c_2}$. The static coherent amplitude satisfies $g_0|\gamma| = g/2$, hence $g_0 = g/\sqrt{2N_{\mathrm{mod}}}$. The reciprocal microscopic Hamiltonian in Eq. (1) is

$$
\begin{aligned}
H_{\mathrm{micro}}(\theta) &= \theta a_1^\dagger a_1 + \Omega \left( a_2^\dagger a_2 + c_1^\dagger c_1 + c_2^\dagger c_2 \right) + J \left( a_1^\dagger a_0 + a_0^\dagger a_1 \right) \\
&\quad + g_0 \left( c_1 + c_1^\dagger \right) \left( a_2^\dagger a_1 + a_1^\dagger a_2 \right) + g_0 \left( c_2 + c_2^\dagger \right) \left( a_2^\dagger a_0 + a_0^\dagger a_2 \right)
\end{aligned}
\tag{S1}
$$

with real $J = g/2$, written in the frame rotating at the common frequency of modes 0 and 1. In the zero-recoil sector of the displaced rotating-wave approximation (RWA), all optical diagonal entries include the radiative loss $-ig/2$.

For a source photon let $S_D(h) = (S_\alpha(h))_{\alpha \in \mathcal{D}}$ denote the vector of detector amplitudes before external losses. The dimensionless detuning is $h = \theta/g$. The probability at zero signal before access loss is

$$
q := \sum_{\alpha \in \mathcal{D}} |S_\alpha(0)|^2, \tag{S2}
$$

and the registered probability is $pq$, with $p = \eta_I \eta_D$. Define

$$
d_\alpha := \left. \partial_h S_\alpha(h) \right|_{h=0} = g \left. \partial_\theta S_\alpha(\theta) \right|_{\theta=0}, \qquad \eta_{\mathrm{tot}} := \sum_{\alpha \in \mathcal{D}} |d_\alpha|^2, \tag{S3}
$$

so that $\eta_{00} = |d_{00}|^2$ for an initially displaced vacuum. When $q = 0$ the detector output at the origin is vacuum. Its squared fidelity with the output at $h$ equals $1 - p\|S_D(h)\|^2$. Expanding the Bures distance gives $4p\eta_{\mathrm{tot}}$, also the limiting count information. The pointwise symmetric logarithmic derivative (SLD) can give a different value at a rank change [1].

The notation $\eta_{\mathrm{SLD}}$ denotes $F_{\mathrm{SLD}}/4$ for the dimensionless shift $h$. At a rank change, the limit from nonzero shifts is distinguished from the pointwise SLD at the origin. For $0 < q < 1$, consider the resolved output $\rho_D = (1 - q) |\mathrm{vac}\rangle \langle \mathrm{vac}| + |S_D\rangle \langle S_D|$ at unit access. This model retains the coherence between all detected components, including any distinguishing reference labels. Adding the binary weight information to $q$ times the pure-state information of $S_D/\sqrt{q}$ gives $F_h/4$ as

$$
\eta_{\mathrm{SLD}} = \|d_D\|^2 - \frac{\left[ \mathrm{Im}(i_p) \right]^2}{q} + \frac{\left[ \mathrm{Re}(i_p) \right]^2}{1 - q}, \qquad i_p := \sum_\alpha S_\alpha^*(0) \, d_\alpha, \tag{S4}
$$

where $d_D = (d_\alpha)_\alpha$. If only a broadband count is retained, its information at the origin is $4p[\mathrm{Re}\, i_p]^2/[q(1 - pq)]$. This distinction matters whenever the normalized detected state changes. Numerical evaluations at analytic extinction use the limiting value for $q \leq 10^{-18}$.

Table S1 fixes the symbols that recur with related letters.

Four operational readout tiers must be distinguished (Table S2). (1) Broadband binary photon counting discards all reference labels and yields the count information above. (2) A click followed by a classical occupation-basis measurement of the final reference state destroys coherences between distinct final reference

Table S1: Notation.

| Symbol | Meaning |
| --- | --- |
| $C$ | Second-order recoil deficit operator (Sec. S3) |
| $D$, $S_D$, $d_D$ | Detector label, detector amplitudes and their derivative |
| $\mathcal{R}$ | Ordered resolvent product in the recoil expansion |
| $F$ (no index) | Asymptotic total-number Fano factor |
| $F_h$, $F_\theta$ | Fisher information |
| $F_1, F_2, F_\ell$ | Conversion (lowering) operators |
| $p$; $p_j$ | Access product; level populations $\lvert c_j\rvert^2$ |
| $q$, $\eta_{\mathrm{tot}}$ | Resonant background and response norm before access loss |
| $1 - \eta_{\mathrm{tot}}$ | Response deficit |
| $1 - I/(4p)$ | Information deficit for the stated readout |
| $\mathcal{K}$ | Information fraction $I/(4p)$ |
| $S$, $S_-$ | Scattering amplitude or limiting envelope (Sec. S5.2); ladder shift |
| $M$ | Recoil cutoff, return matrix (S53), or number of shots, as stated locally |

labels and therefore yields at most the coherent-click information in general. (3) A click followed by coherent joint access to the detected photon and final reference state corresponds to the resolved-click density matrix $\rho_D$ in Eq. (S4) (at unit access), yielding $\eta_{\mathrm{SLD}}$. (4) Full coherent joint access to all optical outputs (including no-click events) and the final reference state permits joint measurements beyond $\rho_D$. The resolved metric quoted in the main text refers strictly to tier (3), not automatically to tier (2); tier (1) discards both reference populations and coherences.

Table S2: Quantity relevant to each operational readout tier.

| Situation | Relevant quantity | Operational reading |
| --- | --- | --- |
| Tier 1: extinction, $h \to 0$ | $4p\eta_{\mathrm{tot}}$ | Broadband click, no reference access; limiting info on $\lvert h\rvert$ |
| Exactly $h = 0$ | Non-regular statistical model | Regular Cramér–Rao bound does not apply directly |
| Known bias $b \neq 0$ | $I_{\mathrm{click}}(b)$ | Local signed estimation (tier 1) |
| Non-zero background | Full likelihood | $\eta_{\mathrm{tot}}$ alone is not sufficient |
| Tier 2: occupations measured | Classical post-click readout | Destroys inter-label coherence; bounded by tier 3 |
| Tier 3: coherent click and reference | Resolved-state info $4\eta_{\mathrm{SLD}}$ | Unit access; corresponds to Eq. (S4) |
| Tier 4: all fields and reference | Joint optimization | Includes no-click events; outside this work |

# S2 Schur reduction and second-order recoil

In the one-photon sector, the RWA non-Hermitian generator at zero recoil is the $3 \times 3$ matrix

$$H_0 = \frac{g}{2} \begin{pmatrix} -i & 1 & -i \\ 1 & -i & 1 \\ i & 1 & -i \end{pmatrix}, \qquad \tilde{G}_0 := gH_0^{-1} = \begin{pmatrix} i & 0 & -i \\ 1 & i & 0 \\ 0 & 1 & i \end{pmatrix}. \tag{S5}$$

The dimensionless inverse satisfies $H_0(g^{-1}\tilde{G}_0) = \mathbb{I}$ and $(g^{-1}\tilde{G}_0)H_0 = \mathbb{I}$. Unlike the full microscopic Hamiltonian $H_{\mathrm{micro}}$, which is real symmetric, the effective matrix $\tilde{G}_0$ is non-reciprocal ($\tilde{G}_0 \neq \tilde{G}_0^T$) because the displaced chiral clock breaks transpose symmetry in the zero-recoil sector. The phase perturbation acts on the middle mode, $P_1 := |1\rangle\langle 1|$, so the dimensionless derivative of the detector amplitude $d := g\,\partial_\theta S_D$ at bare order is

$$d_0^{(0)} = -ig^2\,[H_0^{-1}P_1H_0^{-1}]_{20} = -i\,[\tilde{G}_0P_1\tilde{G}_0]_{20} = -i, \tag{S6}$$

because $[\tilde{G}_0P_1\tilde{G}_0]_{20} = 1$.

## S2.1 Self-energy from the first recoil sector

Let the first recoil shell consist of two copies of the optical block, one with $(n_1, n_2) = (1, 0)$ and one with $(0, 1)$. The recoil coupling connects the mode-2 component of the zero-recoil block to mode 1 of the $(1, 0)$ copy and to mode 0 of the $(0, 1)$ copy, each with amplitude $g_0$. The Schur complement of the two-copy block is

$$H_{\mathrm{eff}} = H_0 - g_0^2 \left[(H_0^{-1})_{11} + (H_0^{-1})_{00}\right] |2\rangle\langle 2| + O(g_0^4) = H_0 - \frac{ig}{N_{\mathrm{mod}}}\,|2\rangle\langle 2| + O(N_{\mathrm{mod}}^{-2}), \tag{S7}$$

Table S3: Recoil asymptotics of the three-mode RWA plaquette at cutoff $M = 10$.

| $N_{\mathrm{mod}}$ | $\eta_{\mathrm{tot}}$ | $N_{\mathrm{mod}}(1 - \eta_{\mathrm{tot}})$ | $N_{\mathrm{mod}}(1 - \eta_{00})$ | $N_{\mathrm{mod}}\eta_{\mathrm{rec}}$ |
| --- | --- | --- | --- | --- |
| 0.25 | 0.042 992 901 | 0.239 252 | 0.239 675 | 0.000 424 |
| 0.50 | 0.123 789 103 | 0.438 105 | 0.442 018 | 0.003 913 |
| 1.00 | 0.285 167 681 | 0.714 832 | 0.739 090 | 0.024 258 |
| 1.15 | 0.326 705 793 | 0.774 288 | 0.807 268 | 0.032 980 |
| 1.50 | 0.410 235 098 | 0.884 647 | 0.940 283 | 0.055 636 |
| 2.00 | 0.502 379 575 | 0.995 241 | 1.084 805 | 0.089 564 |
| 3.00 | 0.623 953 232 | 1.128 140 | 1.279 159 | 0.151 019 |
| 5.00 | 0.749 050 980 | 1.254 745 | 1.492 203 | 0.237 458 |
| 10.00 | 0.863 385 742 | 1.366 143 | 1.706 719 | 0.340 576 |
| 20.00 | 0.928 527 168 | 1.429 457 | 1.840 637 | 0.411 181 |
| 50.00 | 0.970 584 754 | 1.470 762 | 1.932 671 | 0.461 909 |
| 100.00 | 0.985 148 049 | 1.485 195 | 1.965 683 | 0.480 488 |
| 200.00 | 0.992 537 253 | 1.492 549 | 1.982 673 | 0.490 124 |
| 500.00 | 0.997 005 984 | 1.497 008 | 1.993 028 | 0.496 020 |
| 1000.00 | 0.998 501 498 | 1.498 502 | 1.996 507 | 0.498 005 |

since $(H_0^{-1})_{11} = (H_0^{-1})_{00} = i/g$ (i.e. $(\tilde{G}_0)_{11} = (\tilde{G}_0)_{00} = i$) and $g_0^2 = g^2/(2N_{\mathrm{mod}})$. Writing $Q := |2\rangle\langle 2|$ and expanding the inverse $G_{\mathrm{eff}} := H_{\mathrm{eff}}^{-1}$ gives

$$G_{\mathrm{eff}} = \frac{1}{g}\left[\tilde{G}_0 + \frac{i}{N_{\mathrm{mod}}}\tilde{G}_0 Q \tilde{G}_0 + O(N_{\mathrm{mod}}^{-2})\right]. \tag{S8}$$

The self-energy is supported on $Q$, so $\partial_\theta H_{\mathrm{eff}} = P_1 + Q\Sigma'(\theta)Q$ with a scalar self-energy derivative $\Sigma'$. At extinction $QG_{\mathrm{eff}}(0)\,|0\rangle = 0$, and the derivative of the self-energy makes no contribution to the elastic slope. Thus $d_0 = -ig^2[G_{\mathrm{eff}}P_1G_{\mathrm{eff}}]_{20}$ at $\theta = 0$. The two crossed terms are

$$\left[\tilde{G}_0 Q \tilde{G}_0 P_1 \tilde{G}_0\right]_{20} = i, \qquad \left[\tilde{G}_0 P_1 \tilde{G}_0 Q \tilde{G}_0\right]_{20} = 0, \tag{S9}$$

and therefore

$$d_0 = -i\left(1 - \frac{1}{N_{\mathrm{mod}}} + O(N_{\mathrm{mod}}^{-2})\right), \qquad \eta_{00} = |d_0|^2 = 1 - \frac{2}{N_{\mathrm{mod}}} + O(N_{\mathrm{mod}}^{-2}). \tag{S10}$$

The coefficient 2 in $\eta_{00}$ is the elastic wave-function renormalization.

## S2.2 First inelastic sector

For the $(1, 0)$ sector the detector amplitude involves one crossed recoil vertex and is proportional to $g_0$:

$$d_{10} = +i\frac{g_0}{g}\left[1 + O(N_{\mathrm{mod}}^{-1})\right] = \frac{i}{\sqrt{2N_{\mathrm{mod}}}} + O(N_{\mathrm{mod}}^{-3/2}), \qquad |d_{10}|^2 = \frac{1}{2N_{\mathrm{mod}}} + O(N_{\mathrm{mod}}^{-2}). \tag{S11}$$

The one-vertex contribution to $(0, 1)$ vanishes because $[\tilde{G}_0]_{20} = 0$. Each vertex changes recoil parity, so the next possible amplitude is cubic in $g_0/g$. Two-quantum sectors contribute at order $N_{\mathrm{mod}}^{-2}$ to the squared response. Combining the leading terms gives

$$1 - \eta_{\mathrm{tot}} = \frac{2}{N_{\mathrm{mod}}} - \frac{1}{2N_{\mathrm{mod}}} + O(N_{\mathrm{mod}}^{-2}) = \frac{3}{2N_{\mathrm{mod}}} + O(N_{\mathrm{mod}}^{-2}). \tag{S12}$$

The positive inelastic probability itself is

$$\eta_{\mathrm{rec}} := \sum_{\alpha \neq (0,0)} |d_\alpha|^2 = \frac{1}{2N_{\mathrm{mod}}} + O(N_{\mathrm{mod}}^{-2}), \tag{S13}$$

and satisfies $\eta_{\mathrm{rec}} = \eta_{\mathrm{tot}} - \eta_{00}$ at every finite cutoff. Table S3 lists the finite-$N_{\mathrm{mod}}$ values and their approach to the asymptotic coefficients.

**Cutoff convergence.** The one-photon basis includes all recoil sectors with $n_1 + n_2 \leq M$, of dimension $3(M + 1)(M + 2)/2$. At $N_{\mathrm{mod}} = 1000$ the value of $N_{\mathrm{mod}}(1 - \eta_{\mathrm{tot}})$ changes by less than $10^{-12}$ between $M = 4$ and $M = 12$; at $N_{\mathrm{mod}} = 10$ the shift from $M = 8$ to $M = 12$ is below $10^{-7}$. All displayed recoil data use the cutoff $M = 10$.

# S3 Chiral fluctuations and reference disturbance

Let $a = \delta c_1$, $b = \delta c_2$, $n_1 = a^\dagger a$, $n_2 = b^\dagger b$, and $x = g_0/g$. Writing $R = (H/g)^{-1}$, the detector derivative is $-i\mathcal{R}\phi$ with $\mathcal{R} = R_{21}R_{10}$. The order of the two factors matters because they act on the same reference. Inserting the expansion of $R$ below and keeping terms through second order gives

$$
\begin{aligned}
\mathcal{R} &= \mathbb{I} + x\mathcal{R}_1 + x^2\mathcal{R}_2 + O_\phi(x^3), \qquad \mathcal{R}_1 = a - a^\dagger, \\
\mathcal{R}_2 &= -2 - 3n_1 - 2n_2 - ia^\dagger b + 2ib^\dagger a + iab + a^{\dagger 2}.
\end{aligned}
\tag{S14}
$$

Since $\mathcal{R}_1^\dagger = -\mathcal{R}_1$, the term linear in $x$ vanishes in the squared norm. The deficit is governed by $C = -(\mathcal{R}_2 + \mathcal{R}_2^\dagger + \mathcal{R}_1^\dagger \mathcal{R}_1)$. Using $\mathcal{R}_1^\dagger \mathcal{R}_1 = 1 + 2n_1 - a^2 - a^{\dagger 2}$ gives

$$
\begin{aligned}
C = 3 &+ 4(n_1 + n_2) + 3i(\delta c_1^\dagger \delta c_2 - \delta c_2^\dagger \delta c_1) \\
&+ i(\delta c_1^\dagger \delta c_2^\dagger - \delta c_1 \delta c_2),
\end{aligned}
\tag{S15}
$$

or equivalently

$$
C = 3 + \delta c^\dagger A\, \delta c + \frac{1}{2}\left(\delta c^\dagger B\, \delta c^\dagger + \text{h.c.}\right), \qquad A = \begin{pmatrix} 4 & 3i \\ -3i & 4 \end{pmatrix}, \qquad B = \begin{pmatrix} 0 & i \\ i & 0 \end{pmatrix}, \tag{S16}
$$

with $\delta c = (\delta c_1, \delta c_2)^T$. For a fixed centered state with finite third number moment,

$$
1 - \eta_{\text{tot}} = \frac{\langle \phi | C | \phi \rangle}{2N_{\text{mod}}} + O_\phi(N_{\text{mod}}^{-3/2}), \tag{S17}
$$

The fluctuation vacuum has $\langle C \rangle = 3$, recovering the coherent-state law $1 - \eta_{\text{tot}} = 3/(2N_{\text{mod}}) + O(N_{\text{mod}}^{-2})$. For number states, $\langle C \rangle = 7$ in $|1,0\rangle$ and $|0,1\rangle$, and 11 in $|1,1\rangle$. The superpositions $(|1,0\rangle \pm i\,|0,1\rangle)/\sqrt{2}$ give 4 and 10. If the state has zero pairing moments, the chiral form below reduces to $\langle C \rangle = 3 + 7\langle n_+ \rangle + \langle n_- \rangle$; at fixed $e = \langle n_1 + n_2 \rangle$, this lies between $3 + e$ and $3 + 7e$.

**Chiral decomposition and remainder.** With $a_\pm = (\delta c_1 \pm i\delta c_2)/\sqrt{2}$ and $n_\pm = a_\pm^\dagger a_\pm$,

$$
C = 3 + \left[7n_+ - \tfrac{1}{2}\left(a_+^2 + a_+^{\dagger 2}\right)\right] + \left[n_- + \tfrac{1}{2}\left(a_-^2 + a_-^{\dagger 2}\right)\right]. \tag{S18}
$$

Definite parity in the displaced frame removes odd powers of the coupling from the squared response. With finite fourth moment this improves the remainder to $O_\phi(N_{\text{mod}}^{-2})$. Centering alone does not impose parity, as illustrated by $\phi \propto |0,0\rangle + 0.3\,|1,2\rangle$.

**Exact dark-port condition.** At $\theta = 0$ the detector amplitude of a source photon accompanied by the fluctuation state $\phi$ vanishes if and only if $a_+\phi = 0$. The rows for ports 0 and 1 of the stationary equation fix $\psi_0 = i\psi_1$ and $\psi_1 = \phi$ for vanishing detector component, and the detector-port row reduces to $x(\delta c_1 + i\delta c_2)\phi = 0$ with $x = g_0/g$; invertibility gives uniqueness. The protected family $|0\rangle_+ \otimes |\chi\rangle_-$ contains the coherent fluctuation vacuum, the chiral quanta $a_-^{\dagger m}\,|0\rangle$ and all squeezed $a_-$ states, and for general states $q \simeq \langle n_+ \rangle / N_{\text{mod}}$. The derivation assumes the resonant coupling.

A squeezed $a_-$ vacuum with $\langle a_-^2 \rangle = -\sinh r \cosh r$ has $e = \sinh^2 r$ and $\langle C \rangle = \frac{5}{2} + \frac{1}{2}\exp(-2r) < 3$ while retaining exactly zero dark-port leakage. For $r = 0.2, 0.4, 0.6$, the computed values are $2.8352, 2.7247, 2.6506$, with $q < 10^{-20}$. Thus the infimum within the dark-state family is $5/2$.

For a fixed centered dark fluctuation state, the physical total occupation satisfies

$$
N_{\text{tot}} = N_{\text{mod}} + \sqrt{N_{\text{mod}}}(a_- + a_-^\dagger) + n_1 + n_2.
$$

The finite moments of the fixed fluctuation state ensure that the covariance with $n_1 + n_2$ and its variance contribute vanishing terms to $\text{Var}(N_{\text{tot}})/N_{\text{mod}}$ as $N_{\text{mod}} \to \infty$. Therefore the asymptotic Fano factor is

$$
F = \lim_{N_{\text{mod}} \to \infty} \frac{\text{Var}(N_{\text{tot}})}{N_{\text{mod}}} = 1 + 2\langle n_- \rangle + 2\,\text{Re}\langle a_-^2 \rangle.
$$

On the dark subspace the chiral expression for $C$ gives $\langle C \rangle = (5 + F)/2$, establishing Eq. (5). The squeezed vacuum has $F = e^{-2r}$ and $e = \sinh^2 r \sim 1/(4F)$ as $F \to 0$.

**Resolved-click information and the dark boundary.** Take a fixed centered state with finite third number moment and unit access. Expanding the resolvent with the conventions of Eq. (S14) gives

$$S_D(0) = x(a + ib)\phi + x^2 \left(-a^\dagger a - ia^\dagger b - b^2 + iab\right)\phi + O_\phi(x^3), \qquad d_D = -i\left[\mathbb{I} + x(a - a^\dagger)\right]\phi + O_\phi(x^2).$$

Hence $q = 2x^2 \langle n_+ \rangle + O_\phi(x^3)$. The first-order part of $i_p = S_D^\dagger(0)d_D$ vanishes because the state is centered, and collecting the second order gives

$$i_p = ix^2\langle a^{\dagger 2} + b^{\dagger 2}\rangle + O_\phi(x^3) = 2ix^2\langle a_+^\dagger a_-^\dagger\rangle + O_\phi(x^3).$$

For $\langle n_+ \rangle > 0$, inserting these expressions into Eq. (S4) with $x^2 = 1/(2N_{\mathrm{mod}})$ gives the first line of Eq. (6): the term $[\operatorname{Im} i_p]^2/q$ is of order $x^2$, and $[\operatorname{Re} i_p]^2/(1 - q)$ is of order $x^4$. For $a_+\phi = 0$ one has $q = 0$ identically, the information is the limit $h \to 0$, $\eta_{\mathrm{SLD}} = \eta_{\mathrm{tot}}$, and only $\langle C \rangle$ remains. The bound $|\langle a_+^\dagger a_-^\dagger\rangle|^2 \leq \langle n_+ \rangle (\langle n_- \rangle + 1)$ keeps the added term finite near the boundary but does not make it vanish. For $\phi \propto (1 + \delta a_+^\dagger a_-^\dagger)|0,0\rangle$ with real $\delta$, $\langle C \rangle \to 3$ while the added term tends to 2. A truncated-Fock solution at $N_{\mathrm{mod}} = 10^6$ gives $2N_{\mathrm{mod}}(1 - \eta_{\mathrm{SLD}}) \simeq 5.000$ at $\delta = 0.003$ and $3.000$ at $\delta = 0$.

**Energy–deficit trade-off.** For any centered reference state with chiral occupations $e_\pm = \langle n_\pm \rangle$ and total excitation $e = e_+ + e_-$, the Robertson–Schrödinger inequality $|\langle a_\pm^2 \rangle| \leq \sqrt{e_\pm(e_\pm + 1)}$ applied to Eq. (S18) gives two exact all-state lower bounds:

$$\langle C \rangle_{\min}^{\mathrm{dark}}(e) = 3 + e - \sqrt{e(e + 1)}, \qquad \langle C \rangle_{\min}(e) = 3 + \min_{0 \leq u \leq e}\left[f_7(u) + f_1(e - u)\right], \tag{S19}$$

where $f_c(u) = cu - \sqrt{u(u + 1)}$. Squeezed product vacua realize both bounds. On the dark branch all fluctuations occupy $a_-$. On the unrestricted branch the pairing moments are positive in $a_+$ and negative in $a_-$. Strict convexity, $f_c''(u) = 1/[4(u(u + 1))^{3/2}]$, fixes a unique allocation for $e > 0$. The equation $f_7'(u) = f_1'(e - u) < 0$ implies $u < 7\sqrt{3}/24 - 1/2$. At the energy in Eq. (S23), the dark and unrestricted minima are $2.848\,755$ and $2.820\,768$, respectively.

**Unconditional resolvent bound and finite-moment remainder.** Write $H/g = H_0/g + xV$, $x = g_0/g$, with $V$ linear in the fluctuations. The Hermitian part is self-adjoint and the anti-Hermitian part is $-i\mathbb{I}/2$. Thus $R = (H/g)^{-1}$ has norm at most two. To keep the unbounded reference operators next to the input, use the finite identity

$$R = \sum_{j=0}^{m-1} (-x)^j R_0(VR_0)^j + (-x)^m R(VR_0)^m, \qquad R_0 = gH_0^{-1}. \tag{S20}$$

First expand the right resolvent of $-i[RP_1R]_{20}\phi$ to $m = 3$. For its polynomial term of degree $j$, expand the left resolvent to $m = 3 - j$. Each remainder contains three ladder operators acting through clock-independent matrices, followed by bounded resolvents. For $n = n_1 + n_2$, a word of length $m$ has norm on $\phi$ bounded by $\|(n + m)^{m/2}\phi\|$. The amplitude remainder is therefore $O_\phi(x^3)$ for finite third number moment. With finite fourth moment one may expand one order further. For definite parity the odd terms in the squared norm vanish, leaving an $O_\phi(x^4)$ remainder.

**Gaussian counterexample and operator infimum.** The pairing term in Eq. (S15) means that 3 is not an operator lower bound. For the two-mode squeezed vacuum (TMSV)

$$|\mathrm{TMSV}(r)\rangle = \sqrt{1 - \lambda^2} \sum_{m \geq 0} (-i\lambda)^m |m, m\rangle, \qquad \lambda = \tanh r, \tag{S21}$$

the occupations are $\langle n_1 \rangle = \langle n_2 \rangle = \sinh^2 r$ and $\langle \delta c_1^\dagger \delta c_2^\dagger \rangle = \langle \delta c_1 \delta c_2 \rangle^* = i \sinh r \cosh r$. Therefore

$$\langle C \rangle = 3 + 8\sinh^2 r - 2\sinh r \cosh r = -1 + 4\cosh(2r) - \sinh(2r). \tag{S22}$$

The minimum occurs at $\tanh(2r) = 1/4$, where

$$\langle C \rangle_{\min}^{\mathrm{TMSV}} = \sqrt{15} - 1 \simeq 2.872\,983 < 3, \qquad e = 2\sinh^2 r = \frac{4}{\sqrt{15}} - 1 \simeq 0.032\,796. \tag{S23}$$

The dense solver confirms this counterexample: at $N_{\mathrm{mod}} = 1000$, $5000$, and $20000$, the coefficient $2N_{\mathrm{mod}}(1 - \eta_{\mathrm{tot}})$ equals $2.870\,301$, $2.872\,446$, and $2.872\,849$, converging to $\sqrt{15} - 1$ from below. It violates both $3/(2N_{\mathrm{mod}})$ and $3/(2N_{\mathrm{mod}}^{\mathrm{tot}})$ with $N_{\mathrm{mod}}^{\mathrm{tot}} = N_{\mathrm{mod}} + e$.

Table S4: Second-order deficit operator expectations $\langle\phi|C|\phi\rangle$ and dense-solver coefficients $2N_{\mathrm{mod}}(1-\eta_{\mathrm{tot}})$ at $N_{\mathrm{mod}} = 5000$. The TMSV row uses $\lambda = 4 - \sqrt{15}$, giving $\langle C\rangle = \sqrt{15} - 1$; the dark squeezed $a_-$ row ($r = 0.4$) satisfies $a_+\phi = 0$ ($q_{\mathrm{leak}} = 0$) and has a coefficient below 3.

| State | $e$ | $\langle\phi\vert C\vert\phi\rangle$ | $2N_{\mathrm{mod}}(1-\eta_{\mathrm{tot}})$ |
| --- | --- | --- | --- |
| $\vert 0,0\rangle$ | 0 | 3.000 000 | 2.999 400 |
| $\vert 1,0\rangle$ | 1.000 000 | 7.000 000 | 6.996 302 |
| $\vert 0,1\rangle$ | 1.000 000 | 7.000 000 | 6.996 302 |
| $(\vert 1,0\rangle + i\,\vert 0,1\rangle)/\sqrt{2}$ | 1.000 000 | 4.000 000 | 3.999 200 |
| $(\vert 1,0\rangle - i\,\vert 0,1\rangle)/\sqrt{2}$ | 1.000 000 | 10.000 000 | 9.993 404 |
| $\vert 1,1\rangle$ | 2.000 000 | 11.000 000 | 10.989 809 |
| $(\vert 0,0\rangle - i\,0.12\,\vert 1,1\rangle)/\sqrt{1+0.12^2}$ | 0.028 391 | 2.876 972 | 2.876 425 |
| TMSV($r$) | 0.032 796 | 2.872 983 | 2.872 446 |
| Dark squeezed $a_-$ ($r = 0.4$) | 0.168 717 | 2.724 664 | 2.724 017 |

The quadratic operator is nevertheless bounded below. With $X = (x_1 - p_2)/\sqrt{2}$, $P_X = (p_1 + x_2)/\sqrt{2}$ and $Y = (x_1 + p_2)/\sqrt{2}$ built from the quadratures $x_j = (\delta c_j + \delta c_j^\dagger)/\sqrt{2}$, $p_j = (\delta c_j - \delta c_j^\dagger)/(i\sqrt{2})$, one has $[X, P_X] = i$, $Y$ commuting with both, and

$$C = -1 + 3X^2 + 4P_X^2 + Y^2. \tag{S24}$$

Heisenberg's inequality gives $3\langle X^2\rangle + 4\langle P_X^2\rangle \geq 2\sqrt{12}\,\Delta X\Delta P_X \geq 2\sqrt{3}$ while $\inf\langle Y^2\rangle = 0$ (continuous spectrum). The Nambu matrix

$$\mathcal{M} = \begin{pmatrix} A & B \\ -B^* & -A^T \end{pmatrix} \tag{S25}$$

has spectrum $\{0, 0, \pm 4\sqrt{3}\}$, with a Jordan block at zero. This block belongs to the dynamical matrix $\mathcal{M}$. The self-adjoint quadrature $Y$ has continuous spectrum, so arbitrarily strong squeezing approaches the infimum

$$\inf C = 2\sqrt{3} - 1 \simeq 2.464\,102, \tag{S26}$$

not attained by a normalizable finite-energy state.

For centered families with uniformly bounded third moment of $n_{\mathrm{fl}}$, Eq. (S17) therefore implies

$$1 - \eta_{\mathrm{tot}} \geq \frac{2\sqrt{3} - 1}{2N_{\mathrm{mod}}} + O_{\mathrm{family}}(N_{\mathrm{mod}}^{-3/2}) \simeq \frac{1.232\,05}{N_{\mathrm{mod}}} + O_{\mathrm{family}}(N_{\mathrm{mod}}^{-3/2}). \tag{S27}$$

The bound is not uniform over all states. Within the zero-pairing subclass $\langle C\rangle \geq 3$, so $\frac{3}{2}$ remains a lower bound there and is saturated by the coherent state.

The leading coefficient predicts the finite-energy deficit across several reference preparations (Table S4). The energy constraint in Fig. S1(b) separates the best dark preparation from the optimum when leakage is allowed.

**Finite-$N$ remainder.** For the zero-pairing state

$$|\psi_n\rangle = \sqrt{1 - \frac{e}{n}}\,|0,0\rangle + \sqrt{\frac{e}{n}}\,|n,0\rangle, \qquad e = 1, \quad n = 24, \tag{S28}$$

the expected coefficient is 7. The scaled deficit $2N_{\mathrm{mod}}(1 - \eta_{\mathrm{tot}})$ rises from 5.904 at $N_{\mathrm{mod}} = 100$ to 6.869 at 1000. The large higher moments of this state delay convergence.

**Single-shot reference disturbance.** For an initially coherent phase reference, let $|e_j\rangle$ denote a single excitation of displaced mode $j$. The part of the scattered state with one recoil quantum, to first order in both $x$ and $h$, has optical components

$$ixh\bigl(i\,|e_2\rangle,\, i\,|e_1\rangle + |e_2\rangle,\, |e_1\rangle\bigr)^T.$$

The squared weights sum to $4x^2h^2$. The component at port 1 shares the unperturbed optical output and produces a coherent change of the reference state. Only ports 0 and 2 contribute to the leading impurity, which is twice their combined weight. Thus

$$\lim_{h\to 0} \frac{N_{\mathrm{mod}}}{h^2}\Delta n_{\mathrm{tot}} = 2 + O(N_{\mathrm{mod}}^{-1}), \qquad \lim_{h\to 0} \frac{N_{\mathrm{mod}}}{h^2}(1 - \operatorname{Tr}\rho_{\mathrm{clock}}^2) = 2 + O(N_{\mathrm{mod}}^{-1}). \tag{S29}$$

At $N_{\mathrm{mod}} = 1000$ and $h = 1 \times 10^{-3}$ the two scaled quantities are 1.997 000 and 1.993 515, respectively.

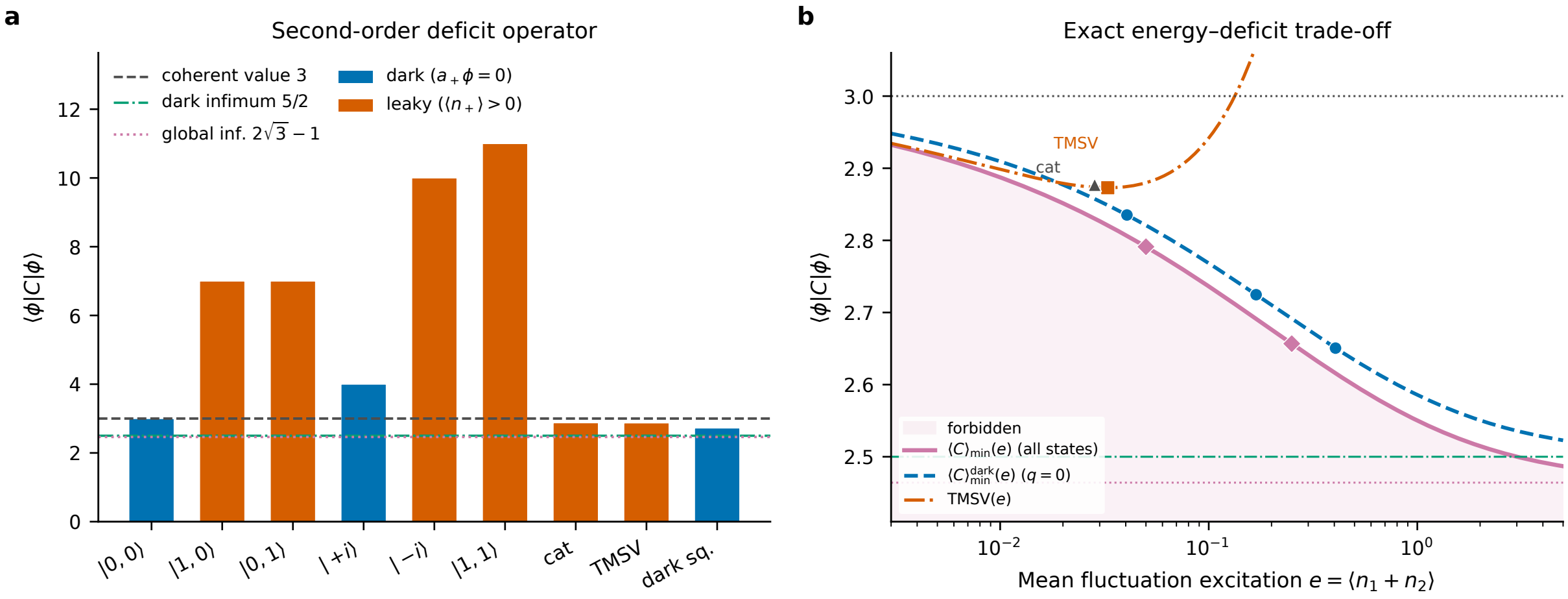


Figure S1: **Response deficit at fixed fluctuation energy.** The plotted coefficient concerns the derivative norm. For centered leaky pure states the resolved information includes the phase correction in Eq. (6). **a**, Expectations $\langle\phi|C|\phi\rangle$ for centered Fock-basis states, the cat state $(|0,0\rangle - i\,0.12\,|1,1\rangle)/\sqrt{1+0.12^2}$, the optimal TMSV state, and the dark squeezed state ($r = 0.4$); bars are color-coded by exact dark-port protection ($a_+\phi = 0$, blue) versus leaky states ($\langle n_+\rangle > 0$, orange). Horizontal guides mark 3, 5/2, and $2\sqrt{3}-1 = 2.464\,102$. **b**, Exact all-state lower bound $\langle C\rangle_{\min}(e)$ (solid purple; diamonds show Fock cross-checks at $e = 0.05, 0.25$), dark-branch lower bound $\langle C\rangle_{\min}^{\mathrm{dark}}(e)$ (dashed blue; circles show $r = 0.2, 0.4, 0.6$), and the TMSV curve (dash-dot orange), with the forbidden region shaded below $\langle C\rangle_{\min}(e)$.

# S4 Scattering beyond the rotating-wave approximation

## S4.1 Exact scattering on the full harmonic ladder

In the rotating frame of mode 2 and the two rails, put $\epsilon = g/(2\Omega)$ and use Fourier components at $2k\Omega$ [2, 3]. The counter-rotating term produces a frequency correction analogous to the Bloch–Siegert shift [4]. We follow the high-frequency expansion [5, 6] through to the detected fields. The dimensionless stationary equation is

$$(H(h) - k/\epsilon)X_k + KX_{k+1} + K^\dagger X_{k-1} = \delta_{k0}u, \qquad k \in \mathbb{Z}. \tag{S30}$$

Here $u = |0\rangle \otimes \phi$ denotes the incident photon and initial reference. The resonant block $H$ contains the loss $-i\mathbb{I}/2$, the direct hopping $1/2$, the shift $hP_1$ and detector row $(F_2, F_1)/2$ with its adjoint column. The counter-rotating operator $K$ has only the detector row $(F_2^\dagger, F_1^\dagger, 0)/2$. Thus each conversion uses the real optical coupling to the phase reference quadrature, including both lowering and raising. In the classical case $(F_1, F_2) = (1, i)$, equivalent to cosine and sine modulations of amplitude $g$ in the laboratory frame. For displaced bosonic phase references $F_1 = 1 + 2x\delta c_1$, $F_2 = i + 2x\delta c_2$ with $x = g_0/g$. The detected field is the sequence $S_k = i[X_k]_2$.

**Existence without a cutoff.** For bounded links the lossless part is a bounded self-adjoint perturbation of the diagonal harmonic operator. For bosons undo the time-independent displacement of the rotating-frame reference. In this basis the integer $n_1 + n_2 + |2\rangle\langle 2| + 2k$ is conserved. On each fixed integer sector the hopping grows at most as a sector-dependent constant times $\sqrt{1+|k|}$, hence has relative bound zero with respect to the harmonic diagonal. Self-adjointness follows by relative boundedness on each sector and then by direct sum. Restoring the scalar loss bounds the full inverse by two in norm, independently of frequency and sector.

**Bath window.** The flat-bath Markov approximation assumes a reservoir coupling spectrum that is constant over the linewidth of each relevant harmonic. In the harmonic index of Eq. (S30) the sidebands are spaced by $2\Omega$. For a carrier input at $\omega_0$ the physical frequencies are listed below.

| Port | Harmonic | Rotating-frame offset | Laboratory frequency |
| --- | --- | --- | --- |
| Modes $0, 1$ (source, target bath) | carrier | 0 | $\omega_0$ |
| Mode 2 (detector) | resonant conversion | 0 | $\omega_0 + \Omega$ |
| Mode 2 (detector) | counter-rotating sideband | $-2\Omega$ | $\omega_0 - \Omega$ |
| Modes $0, 1$ | second order | $\pm 2\Omega$ | $\omega_0 \pm 2\Omega$ |

To leading order, the detector-port coupling must therefore be approximately equal within a few linewidths of both $\omega_0 + \Omega$ and $\omega_0 - \Omega$, two frequencies separated by $2\Omega$, and the other ports must be flat near $\omega_0$. Higher

harmonics carry higher powers of $g/\Omega$. The scalar Markov damping used in the theorems is a flat-reservoir idealization over the harmonics. In a physical implementation the dominant lower sideband requires $\omega_0 > \Omega$ and calibrated bath windows around both converted frequencies. A large $\Omega/g$ can be reached by reducing $g$ with the resonant hopping scaled accordingly. A reservoir with different spectral coupling requires a frequency-dependent self-energy.

**Why exact cancellation fails.** If all detector amplitudes vanish, the uncoupled source and target equations force $X_k = 0$ for $k \neq 0$ and $X_0 = w = (i, 1, 0)^T \otimes \phi$ at $h = 0$. The two detector rows at $k = 0, -1$ require

$$(F_1 + iF_2)\phi = 0, \qquad (F_1^\dagger + iF_2^\dagger)\phi = 0. \tag{S31}$$

These conditions also suffice. The second operator equals 2 classically and $2(1 + a_-^\dagger/\sqrt{N_{\mathrm{mod}}})$ in the displaced bosonic model. A displaced creation operator has no kernel, as follows from the canonical commutator. For inputs outside the ladder-operator domain the same conclusion follows by testing the row equations on finite number vectors in the undisplaced basis.

For two independent ladders initially sharing $N \geq 1$ excitations, the first condition gives Eq. (S52). For each $1 \leq j \leq N$ the component of the second condition at final occupation $(N + 1 - j, j)$ is

$$f_1(N - j + 1)^* c_j + i f_2(j)^* c_{j-1} = i \, \frac{|f_1(N - j + 1)|^2 + |f_2(j)|^2}{f_2(j)} c_{j-1}.$$

It cannot vanish for nonzero transition strengths. This uses no transition above level $N$. It applies also to rails ending at $N$. The detected probability is a sum of nonnegative contributions from orthogonal final charge sectors. Off-diagonal coherences between initial charge sectors vanish when the reference is traced out. Thus a mixture or coherent superposition can be exactly dark only if every populated sector is dark.

**Controlled high-frequency expansion.** Let $G = H^{-1}$. Write $X_k \sim \sum_{n \geq 0} \epsilon^n X_k^{[n]}$ with $X_0^{[0]} = Gu$ and $X_{k \neq 0}^{[0]} = 0$. For $n \geq 1$ compute first the off-centre terms and then the carrier,

$$\begin{aligned} X_k^{[n]} &= (H X_k^{[n-1]} + K X_{k+1}^{[n-1]} + K^\dagger X_{k-1}^{[n-1]})/k, \quad k \neq 0, \\ X_0^{[n]} &= -G(K X_1^{[n]} + K^\dagger X_{-1}^{[n]}). \end{aligned} \tag{S32}$$

No term with $|k| > n$ contributes at order $n$. To justify through order $n$, substitute the polynomial through order $n+1$ into the full equation. Its residual has norm $O(\epsilon^{n+1})$ by cancellation of all lower powers. The inverse bound gives the same error in the solution. The argument also applies to the $h$ derivative since $\partial_h H = P_1$ is bounded. For the bosonic expansion it suffices that the input have all number moments finite. In the undisplaced basis $G$ preserves total optical-plus-clock charge and is uniformly bounded, while each hopping shifts charge by at most two and costs at most a square root of the occupation. This controls each finite product, without assuming a norm-convergent series of unbounded operators.

For a resonantly dark input $Gu = w$ at zero shift. The only first-order terms are $X_{-1}^{[1]} = -Kw$ and $X_0^{[1]} = GK^\dagger Kw$. Their detector components are orthogonal in frequency, giving

$$q = \epsilon^2 \left( \|Kw\|^2 + \|[GK^\dagger Kw]_2\|^2 \right) + O_\phi(\epsilon^3). \tag{S33}$$

For centered displaced bosonic fluctuations satisfying the resonant dark condition the first term alone is $1 + (1 + \langle n_- \rangle)/N_{\mathrm{mod}}$. For either profile in Eqs. (12) and (13) on levels $0, \ldots, N$, the two contributions to each interior component of $Kw$ add in phase. Keeping just the path that raises the second occupation and using $|f_\ell| \geq 1/2$ gives $\|Kw\|^2 \geq (1 - |c_N|^2)/16 \geq 1/32$. The bounded link norms make the residual constants uniform in $N$. The leakage is therefore of order $(g/\Omega)^2$ uniformly for both families at high frequency. Keeping this background $q$ of order $N^{-2}$ or smaller requires and suffices that $\Omega/g$ grow at least linearly with $N$ in this regime. This is a statement about $q$, not a bound on the optimized information.

**Filtering the counter-rotating sideband.** At $h = 0$ the probabilities in the resonant output and the $k = -1$ sideband before access loss are $\epsilon^2/4$ and $\epsilon^2$ to leading order. Their derivatives are $-\epsilon + O(\epsilon^3)$ and $O(\epsilon^3)$ by the harmonic expansion. Let an ideal filter transmit the resonant output and a fraction $\tau$ of the $k = -1$ intensity, with fixed transmission at each frequency over the local shift range. Other harmonics enter only at higher orders. The click probability after filtering satisfies

$$P_\tau(0) = p\epsilon^2(1/4 + \tau) + O(p\epsilon^4), \qquad P_\tau'(0) = -p\epsilon + O(p\epsilon^3).$$

The Bernoulli information gives Eq. (16). This calculation assumes classical modulation. For a quantum phase reference, distinct final reference states can carry additional path information even within one harmonic. For classical modulation the leading filtered background lies below the resonant signal when

$$\epsilon^2\left(\tfrac{1}{4}+\tau\right) \ll \eta_{\text{tot}}h^2, \qquad \frac{\Omega}{g} \gtrsim \frac{N}{2}\sqrt{\tfrac{1}{4}+\tau}, \tag{S34}$$

where the second condition sets the background at the inverse-square deficit scale. This is a background scale comparison, not a sufficient condition for the optimized information at nonzero $\tau$. At $\tau = 0$ the separate carrier-selection argument applies. For a transmitted probability $p\alpha Q_\tau(h)$, the normalized information is $\alpha Q_\tau'^2/[4Q_\tau(1 - p\alpha Q_\tau)]$. Its leading small-probability limit is linear in $\alpha$.

**Independent false clicks.** Suppose a detector fires spuriously with probability $d$ per trial, independently of the photon and with the same $d$ for both filter settings. The observed probability is $P_{\text{obs}} = d + (1 - d)P_\tau$. At fixed $p > 0$, if $d/(p\epsilon^2) \to \lambda < \infty$, substitution into the binary likelihood gives

$$\lim_{\epsilon\to 0} \frac{I_{\text{obs}}(0)}{4p} = \frac{1}{1 + 4\tau + 4\lambda}. \tag{S35}$$

With insertion transmission $\alpha$ for the carrier and absolute sideband transmission $\beta$, use $p_{\text{eff}} = p\alpha$ and $\tau = \beta/\alpha$ for $\alpha > 0$. The same limit gives $I/(4p\alpha) = 1/(1 + 4\beta/\alpha + 4\lambda)$ when $d/(p\alpha\epsilon^2) \to \lambda$. Thus at fixed nonzero relative sideband transmission the limiting deficit remains positive. To keep this contribution of order $N^{-2}$ in this classical high-frequency, zero-bias limit requires $\beta/\alpha = O(N^{-2})$. A fixed insertion loss also reduces the information per incident photon. For finite $N$ and frequency the full likelihood is needed to evaluate the remaining terms. The gain from rejecting the sideband is then $(5 + 4\lambda)/(1 + 4\lambda)$. For fixed $0 < d < 1$, $I_{\text{obs}}(0) \sim (1 - d)p^2\epsilon^2/d$ at either filter setting.

**Exact classical coefficients.** Use Eq. (S32) and its derivative with $G' = -GP_1G$. In order $k = 0, -1$ the nonzero detector terms through second order are

$$\begin{aligned} S &= (i\epsilon/2 - 3\epsilon^2/8,\ -i\epsilon + 5\epsilon^2/4) + O(\epsilon^3), \\ S' &= (-i + 3\epsilon/4 + 25i\epsilon^2/16,\ -\epsilon/2 - 7i\epsilon^2/8) + O(\epsilon^3). \end{aligned} \tag{S36}$$

With $J = \text{diag}(1, -1, 1)$, conjugating the full matrix by complex conjugation followed by $J$ gives the negative of the matrix at $(-h, -\epsilon)$. Consequently $S(-h, -\epsilon) = S(h, \epsilon)^*$. At zero shift the squared norms are even in $\epsilon$, and the real and imaginary parts of $S^\dagger S'$ are odd and even, respectively. Thus

$$q = \tfrac{5}{4}\epsilon^2 + O(\epsilon^4), \qquad \|S'\|^2 = 1 - \tfrac{37}{16}\epsilon^2 + O(\epsilon^4), \qquad S^\dagger S' = -\epsilon/2 - i\epsilon^2/2 + O(\epsilon^3).$$

Inserting these expansions into Eq. (S4) gives

$$1 - \eta_{\text{SLD}} = \frac{181}{320}(g/\Omega)^2 + O((g/\Omega)^4), \qquad q = \frac{5}{16}(g/\Omega)^2 + O((g/\Omega)^4). \tag{S37}$$

For a broadband count at $h = t\epsilon$ with fixed real $t$, the two leading amplitudes are $i\epsilon(1/2 - t)$ and $-i\epsilon$. Hence

$$\lim_{\epsilon\to 0} \frac{I_{\text{click}}(t\epsilon)}{4p} = \frac{(t - 1/2)^2}{1 + (t - 1/2)^2}. \tag{S38}$$

**Optimal broadband bias.** Fix $0 < p \leq 1$ and a compact bias interval containing zero in its interior. Set $Q = \|S\|^2$ and $\mathcal{K} = Q'^2/[4Q(1 - pQ)]$. At $\epsilon = 0$, $Q = h^2/(1 + h^2)$ and $\mathcal{K} = [(1 + h^2)^2(1 + (1 - p)h^2)]^{-1} = 1 - (3 - p)h^2 + O(h^4)$. Convergence away from zero is uniform on compact sets by Eq. (S32). At $h = t\epsilon$, bounded $t$ gives a limit strictly below one by Eq. (S38), so a maximizer satisfies $h \to 0$ and $|h|/\epsilon \to \infty$. In that region the carrier amplitude is $-i(h - \epsilon/2)$ and the orthogonal sideband amplitude is $-i\epsilon$, up to higher orders. The sideband derivative does not interfere with its amplitude at leading order. Moreover, the symmetry $\mathcal{K}(h, \epsilon) = \mathcal{K}(-h, -\epsilon)$ excludes a correction linear in $\epsilon$ alone. Therefore

$$1 - \mathcal{K}(h, \epsilon) = (3 - p)h^2 + \frac{\epsilon^2}{h^2} + o\left(h^2 + \frac{\epsilon^2}{h^2}\right).$$

Minimizing the leading terms gives $h_{\text{opt}}^2 = \epsilon/\sqrt{3 - p}\,[1 + o(1)]$ and $1 - \max_h \mathcal{K} = 2\sqrt{3 - p}\,\epsilon + o(\epsilon)$. Direct solution of the harmonic equations at $\epsilon = 10^{-5}$ and $p = 0.3, 1$ reproduces the deficit to within $2 \times 10^{-5}$ in relative value.

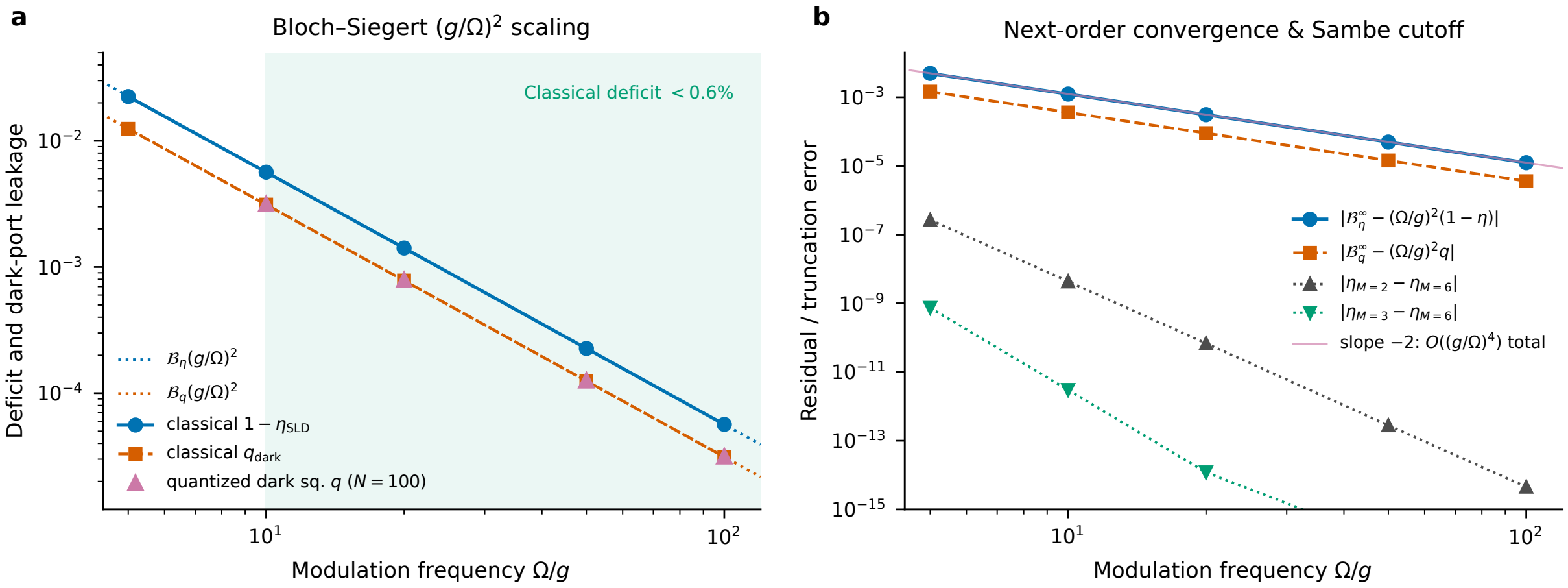


Figure S2: **Leakage beyond the rotating-wave approximation.** **a**, Classical response in the resolved sideband basis and leakage for classical and quantized drives. **b**, Residuals after extracting the leading quadratic correction, compared with the change on increasing the harmonic cutoff.

The harmonic calculations in Fig. S2 illustrate the approach to the exact coefficients. Iterating the harmonic recurrence and its derivative through fourth order in $\epsilon = g/(2\Omega)$ gives $q = (5/4)\epsilon^2 + O(\epsilon^4) = (5/16)(g/\Omega)^2 + O((g/\Omega)^4)$ and $1 - \eta_{\mathrm{SLD}} = (181/80)\epsilon^2 + O(\epsilon^4) = (181/320)(g/\Omega)^2 + O((g/\Omega)^4)$. In powers of $g/\Omega$ the classical deficit coefficient is therefore $181/320 = 0.565\,625$ and the leakage coefficient $5/16 = 0.312\,500$. At $\Omega/g = 100$, $N_{\mathrm{mod}} = 100$, harmonic cutoff two and recoil cutoff four, $(\Omega/g)^2 q$ is $0.315\,93$ for vacuum, $0.320\,61$ for one dark quantum and $0.316\,15$ for a squeezed dark mode with $r = 0.4$.

## S4.2 Carrier selection for a matched phase reference

Consider the sine state with either transition profile in Eqs. (12) and (13), with both rails ending at $N$. Hold the state and couplings fixed as the bias varies, keep all counter-rotating terms, and retain only the resonant detector harmonic $v(h, \epsilon) = i[X_0]_2$, with $\epsilon = g/(2\Omega)$. Its information fraction is

$$\mathcal{K}_0(h, \epsilon) = \frac{[\operatorname{Re} v^\dagger \partial_h v]^2}{\|v\|^2(1 - p\|v\|^2)}.$$

Let $V = \partial_h v$ and $A_0 = \partial_\epsilon v$ at $h = \epsilon = 0$, $w_N = A_0 - V$, $\eta_N = \|V\|^2$ and $\Delta_N^{\mathrm{car}} = \min_{\lambda \in \mathbb{R}} \|A_0 - \lambda V\|^2$.

**Supplementary Theorem S1** (Uniform carrier-selection law)**.** *There are constants $N_0$, $\epsilon_0 > 0$ and $K_0 > 0$, independent of $N$, $\epsilon$ and $p$, such that for $N \geq N_0$, $0 < \epsilon \leq \epsilon_0$ and $0 < p \leq 1$,*

$$\left| 1 - \mathcal{K}_0(-\epsilon, \epsilon) - \left( 1 - \eta_N + \frac{\eta_N \Delta_N^{\mathrm{car}}}{\|w_N\|^2} \right) \right| \leq K_0 \epsilon^2, \qquad \Delta_N^{\mathrm{car}} \leq \frac{K_0}{N^2}, \qquad \|w_N\| = \frac{3}{2} + O(N^{-1}).$$

*Consequently $1 - \sup_{|h| \leq 1,\, \mathcal{K}_0 \text{ defined}} \mathcal{K}_0(h, \epsilon) \leq K_1(N^{-2} + \epsilon^2)$ for a constant $K_1 > 0$ independent of $N$, $\epsilon$ and $p$.*

The leading counter-rotating correction to the carrier is parallel to its resonant signal, up to a return error of order $N^{-1}$. A bias away from the displaced dark point makes the normalized count information regular. Uniform analyticity and a symmetry of the coupling graph control the remaining frequency dependence.

**Uniform analyticity.** We work on the finite-dimensional Hilbert space $\mathcal{H}_N^{\mathrm{cons}} = \ell^2(\mathcal{B}_N)$ spanned by the conserved sector $(k, m, n_1, n_2)$ with $n_1 + n_2 + \delta_{m,2} + 2k = N$ and $0 \leq n_1, n_2 \leq N$, equipped with the Euclidean norm and its induced operator 2-norm $\| \cdot \|$. Let $\mathsf{L}_{h,\epsilon}$ be the operator on the left of Eq. (S30), restricted to $\mathcal{H}_N^{\mathrm{cons}}$. Its anti-Hermitian part at real $h, \epsilon$ is $-i\mathbb{I}/2$. The transition weights lie in $[0, 2]$ and each state couples to a bounded number of states, so the regular blocks have 2-norms bounded independently of $N$. Split the harmonics into the carrier ($k = 0$) and its complement ($k \neq 0$). On the complement the operator is $\mathsf{A}/\epsilon + \mathsf{B}_N(h)$, where $\mathsf{A} = \operatorname{diag}(-k)$ on $k \neq 0$ and $\|\mathsf{A}^{-1}\| \leq 1$. Its inverse extends analytically through $\epsilon = 0$,

$$(\mathsf{A}/\epsilon + \mathsf{B}_N)^{-1} = \epsilon(\mathbb{I} + \epsilon \mathsf{A}^{-1} \mathsf{B}_N)^{-1} \mathsf{A}^{-1}.$$

The Neumann series converges for small complex $\epsilon$ with a radius independent of $N$. The carrier Schur complement is $H(h)$ plus a uniformly $O(\epsilon)$ correction. Since $\|H(h)^{-1}\| \leq 4$ for $|\operatorname{Im} h| \leq 1/4$, it too has a uniformly

bounded analytic inverse for sufficiently small $|\epsilon|$ and $|\operatorname{Re} h| \leq 5/4$. This proves joint analyticity of the detector fields in a common complex neighborhood of $|h| \leq 1$, $\epsilon = 0$, with uniform bounds on every fixed-order derivative by Cauchy's estimates. The Taylor coefficients are those of Eq. (S32). In particular, since $v(0,0) = 0$,

$$\frac{v(-\epsilon,\epsilon)}{\epsilon} = w_N + \epsilon a_N + O(\epsilon^2), \qquad \partial_h v(-\epsilon,\epsilon) = V + \epsilon \widetilde{b}_N + O(\epsilon^2),$$

where the coefficients and remainders are bounded uniformly in $N$ for either sign of $\epsilon$.

**Parity.** The coupling matrix of $\mathsf{L}$ is real, symmetric and bipartite for all harmonics. Define a diagonal sign matrix $\mathsf{J}$ with entry $(-1)^{n_1}$ on mode 0 and $(-1)^{n_1+1}$ on modes 1 and 2, where $(n_1, n_2)$ are the rail occupations of the state; every resonant, counter-rotating and direct link changes its sign. Hence $\overline{\mathsf{L}}_{h,\epsilon} = -\mathsf{J}\mathsf{L}_{-h,-\epsilon}\mathsf{J}$, with the bar denoting entrywise conjugation. The source obeys $\bar{u} = (-1)^N \mathsf{J}u$, so $\overline{X(h,\epsilon)} = (-1)^{N+1}\mathsf{J}X(-h,-\epsilon)$. It follows that $\mathcal{K}_0(h,\epsilon) = \mathcal{K}_0(-h,-\epsilon)$, and $f_N(\epsilon) = \mathcal{K}_0(-\epsilon,\epsilon)$ is even.

**Static estimate.** With $F_\ell$ the weighted lowering operators of Sec. S5.2, truncated at level $N$, set $\chi = (iF_2^\dagger + F_1^\dagger)c$. The counter-rotating field is $Kw = \chi/2$ on the detector, and it returns to modes $(0,1)$ as $(F_2\chi, F_1\chi)/4$. Solving the resonant equations with this source gives

$$A_0 = 4M^{-1}z, \qquad z = \frac{i}{8}\left(F_1^2 + F_2^2 - 2iF_1F_2\right)\chi, \qquad V = -4iM^{-1}F_1c,$$

with $M$ as in Eq. (S53). Therefore

$$A_0 + \tfrac{1}{2}V = 4M^{-1}r_N, \qquad r_N = z - \tfrac{i}{2}F_1c, \qquad \|A_0 + \tfrac{1}{2}V\| \leq 2\|r_N\|. \tag{S39}$$

**Supplementary Lemma S1** (Bloch–Siegert return)**.** *For both matched profiles,* $\|r_N\| = O(N^{-1})$.

*Proof.* Write $s_m$ for the sine amplitudes. On the occupation $(N+1-m, m)$ one has $\chi = i^m \tilde{g}_m$ with $\tilde{g}_m = f_1(N+1-m)s_m + f_2(m)s_{m-1}$ for $1 \leq m \leq N$, and $\tilde{g}_0 = \tilde{g}_{N+1} = 0$. On the detector occupation $(N-1-j, j)$, $0 \leq j < N$,

$$r_{N,j} = \frac{i^{j+1}}{8}\Big[f_1(N-j)f_1(N+1-j)\,\tilde{g}_j - f_2(j+1)f_2(j+2)\,\tilde{g}_{j+2} + 2f_1(N-j)f_2(j+1)\,\tilde{g}_{j+1} - 4f_1(N-j)s_j\Big],$$

where a term containing a transition above level $N$ is absent. Let $m_j = \min(j+1, N-j)$. The sine formula gives $s_j \leq K_2 m_j N^{-3/2}$, $|s_{m+1} - s_m| \leq K_2 N^{-3/2}$ and $|f_\ell(k) - 1| \leq K_2/\min(k, N+1-k)$ for $1 \leq k \leq N$ (with an $N$-independent constant $K_2 > 0$). For $1 \leq j \leq N-2$ all terms are present and every weight is $1 + O(1/m_j)$, while $s_m = s_j + O(N^{-3/2})$ for $|m-j| \leq 2$. Each product in the bracket thus equals $s_j$ times its integer coefficient plus $O(N^{-3/2})$. These coefficients are $2 - 2 + 4 - 4 = 0$. At $j = 0$ and $j = N-1$ every amplitude that occurs is $O(N^{-3/2})$ and the weights are bounded. Hence $|r_{N,j}| \leq K_3 N^{-3/2}$ for all $j$, and summing $N$ squares proves the claim. $\square$

**Proof of Supplementary Theorem S1.** By Eq. (S39) and Supplementary Lemma S1, $\|A_0 + V/2\| = O(N^{-1})$. Then $\Delta_N^{\mathrm{car}} \leq \|A_0 + V/2\|^2 = O(N^{-2})$, and $w_N = -\tfrac{3}{2}V + O(N^{-1})$. Since $\eta_N \to 1$, $\|w_N\| \to 3/2$, so $\|w_N\|$ is bounded away from zero for $N \geq N_0$. The quotient extends continuously to $\epsilon = 0$ after dividing $v$ by $\epsilon$. Since $\|w_N\|$ is bounded away from zero and $1 - p\|v\|^2 \geq 1/2$ for small $|\epsilon|$ and large $N$, the uniform expansions give $f_N(\epsilon) = f_N(0) + c_N\epsilon + O(\epsilon^2)$ for $f_N(\epsilon) := \mathcal{K}_0(-\epsilon,\epsilon)$. Parity forces $c_N = 0$. Finally $f_N(0) = (\operatorname{Re} V^\dagger w_N)^2/\|w_N\|^2$, which by the Gram identity equals $\eta_N - \eta_N\Delta_N^{\mathrm{car}}/\|w_N\|^2$. Since $1 - \eta_N = O(N^{-2})$ (Sec. S5.2), the bound follows. $\square$

## S4.3 Matching lower bound and the broadband law

Throughout this subsection the state and couplings are those of Supplementary Theorem S1. Only $h$ is varied, with $|h| \leq 1$, and the filter and detector introduce neither insertion loss nor false clicks. All constants are independent of $N$, $\epsilon$ and $0 < p \leq 1$. Suprema of count information are taken over biases with a regular binary likelihood, allowing its limiting value at a boundary when it exists.

**Transfer to the classical drive.** Let the classical model be Eq. (S30) with $(F_1, F_2) = (1, i)$. For a classical vector $x$ (optical mode $\mu$, harmonic $k$) define the embedding $(\mathsf{E}x)$ on a finite-rail state with rail occupations $(n_1, n_2)$ by $i^{n_2}s_{n_2}x_{\mu k}$. For each bounded harmonic index the allowed occupations omit at most a fixed number of sine amplitudes at the endpoints. Their squared weights are $O(N^{-3})$, so $\mathsf{E}^\dagger\mathsf{E} = \mathbb{I} + O(N^{-3})$ on any fixed finite set of harmonics.

**Supplementary Lemma S2** (Transfer)**.** *For each of the operators $H(h)$, $K$, $K^\dagger$ and $H(h)^{-1}$, and for harmonics $|k|$ bounded, $\|\mathsf{O}_N \mathsf{E}x - \mathsf{E}\,\mathsf{O}_{\mathrm{cl}}x\| \le K_4\|x\|/N$ for an $N$-independent constant $K_4 > 0$.*

*Proof.* The phases $i^{n_2}$ turn every finite-rail link into the corresponding classical link with $(F_1, F_2) = (1, i)$. The remaining differences come from the weights, from shifts of the index of $s$, and from links or states missing at the ends. With $m = \min(n_2 + 1, N + 1 - n_2)$, the weights of a link are $1 + O(1/m)$ up to a bounded shift of $m$, $s_{n_2} = O(mN^{-3/2})$, and neighboring values of $s$ differ by $O(N^{-3/2})$. Missing links occur where $s = O(N^{-3/2})$. Each of the $O(N)$ components of the difference is thus $O(N^{-3/2})$, which proves the claim for $H, K, K^\dagger$. For the inverse, put $y = H_{\mathrm{cl}}^{-1}x$. Then $H_N^{-1}\mathsf{E}x - \mathsf{E}y = H_N^{-1}(\mathsf{E}\,H_{\mathrm{cl}}y - H_N\mathsf{E}y)$ and $\|H_N^{-1}\|$ is bounded. $\square$

The bounds hold for complex $h$ with $|h| \le 5/4$, $|\operatorname{Im} h| \le 1/4$, where $\|H^{-1}\| \le 4$. Induction on the recursion (S32) therefore gives $X_N^{[n]}(h) = \mathsf{E}X_{\mathrm{cl}}^{[n]}(h) + O_n(N^{-1})$ at every fixed order $n$, and Cauchy estimates give the same for $h$ derivatives. Consequently every fixed-order Taylor coefficient of $\|v\|^2$, $\|\partial_h v\|^2$ and the corresponding broadband sums converges to its classical value with error $O(N^{-1})$. At $\epsilon = 0$ the transfer estimate holds uniformly on $|h| \le 1$, where the classical detector probability $h^2/(1 + h^2)$ is at most $1/2$. Uniform continuity in $\epsilon$ therefore bounds the total detector probability by $3/4$ for sufficiently large $N$ and small $|\epsilon|$. All factors $1 - pQ$ for the carrier or broadband probability $Q$ are then bounded below by $1/4$.

**Supplementary Theorem S2** (Carrier selection: matching bounds)**.** *There are $N_0, \epsilon_0, \kappa_0, K_5 > 0$, independent of $p$, such that for $N \ge N_0$, $0 < \epsilon \le \epsilon_0$ and $0 < p \le 1$,*

$$\kappa_0\,(N^{-2} + \epsilon^2) \le 1 - \sup_{|h|\le 1} \mathcal{K}_0(h, \epsilon) \le K_5\,(N^{-2} + \epsilon^2).$$

*In this range, the proof gives the stronger lower bound $1 - \eta_N + \epsilon^2$ for the deficit.*

*Proof.* The upper bound is Supplementary Theorem S1. For the lower bound, Cauchy–Schwarz gives, at every bias,

$$\mathcal{K}_0(h, \epsilon) \le \mathsf{M}_N(h, \epsilon) := \frac{\|\partial_h v\|^2}{1 - p\|v\|^2}.$$

$\mathsf{M}_N$ is smooth, even under $(h, \epsilon) \to (-h, -\epsilon)$, and $\mathsf{M}_N(0, 0) = \eta_N$. In the classical model, the carrier coefficients through order two, obtained from Eq. (S32), are

$$v_0 = -\frac{h}{h - i}, \quad v_1 = \frac{i(h^2 - ih - 2)}{4(h - i)^2}, \quad v_2 = \frac{i(h - 3i)(4h^3 - 7ih^2 - 3h - 2i)}{16(h - i)^3}.$$

Differentiating these coefficients gives

$$\|\partial_h v\|^2 = 1 - 2h^2 + 2h\epsilon - \tfrac{41}{16}\epsilon^2 + O_4, \qquad \|v\|^2 = h^2 - h\epsilon + \tfrac{1}{4}\epsilon^2 + O_4,$$

where $O_4 = O((|h| + |\epsilon|)^4)$. The quadratic Taylor form of $\mathsf{M}_N$ has the corresponding uniform fourth-order remainder by analyticity and parity. Hence

$$\mathsf{M}_{\mathrm{cl}} = 1 - (2 - p)\left(h - \tfrac{\epsilon}{2}\right)^2 - \tfrac{33}{16}\epsilon^2 + O_4.$$

By Supplementary Lemma S2 the quadratic form of $\mathsf{M}_N$ differs from the classical one by $O((h^2 + \epsilon^2)/N)$. The negative of the classical quadratic form, minus $\epsilon^2$, is uniformly positive definite for $0 < p \le 1$. The smallest eigenvalue of this quadratic form has a positive lower bound on $0 \le p \le 1$ (its completed-square form is $(2 - p)(h - \epsilon/2)^2 + 17\epsilon^2/16$). Hence, by choosing $N$ large and $\delta$ small, these errors and the fourth-order remainder can be absorbed, yielding $\mathsf{M}_N \le \eta_N - \epsilon^2$ for $|h|, |\epsilon| \le \delta$. For $\delta \le |h| \le 1$, $\mathsf{M}_N(h, \epsilon) = \mathsf{M}_N(h, 0) + O(\epsilon)$ and $\mathsf{M}_N(h, 0) \to [(1 + h^2)(1 + (1 - p)h^2)]^{-1}$ uniformly, which stays below $\eta_N - \epsilon^2$ for large $N$ and small $\epsilon$. Finally $1 - \eta_N \ge \pi^2/(N + 6)^2$. $\square$

**Supplementary Theorem S3** (Broadband counting)**.** *Let $\mathcal{K}$ be the information fraction of the count summed over all detector harmonics. There exist $N_0, \epsilon_0 > 0$ and a remainder bound independent of $p$ such that for $N \ge N_0$, $0 < \epsilon \le \epsilon_0$ and $0 < p \le 1$,*

$$1 - \sup_{|h|\le 1} \mathcal{K}(h, \epsilon) = 1 - \eta_N + 2\sqrt{3 - p}\,\epsilon + O\!\left(\epsilon^{3/2} + \frac{\epsilon}{N}\right).$$

*Proof.* Let $v = v(h, \epsilon)$ be the carrier and $r$ the vector of the other detector harmonics. Primes denote $\partial_h$ at fixed $\epsilon$. Uniform analyticity and parity give

$$v = hV + \epsilon A_0 + O((|h| + |\epsilon|)^2), \qquad \|r\|^2 = \epsilon^2\big(b_N^2 + O(h^2 + |\epsilon|)\big), \qquad \operatorname{Re} r^\dagger r' = O(\epsilon^2|h| + |\epsilon|^3).$$

Here the squared norm of the first sideband coefficient is even in $h$, and $b_N = 1 + O(N^{-1})$ by Supplementary Lemma S2. Write $m = \|v\|$ and $Q = m^2 + \|r\|^2$. The resonant information has a regular extension at $h = 0$,

$$\mathcal{K}_{\mathrm{res}}(h) = \eta_N - a_N h^2 + O(h^4), \qquad a_N = 3 - p + O(N^{-1}).$$

Indeed $v(h, 0)/h$ is analytic near zero and bounded away from zero for large $N$. Transfer of its Taylor coefficients and those of the derivative gives the classical curvature $3 - p$ with error $O(N^{-1})$.

*Carrier information outside the narrow central region.* For $h \neq 0$ set $t = \epsilon/h$ and write

$$u_N(h, t) = v(h, ht)/h, \qquad d_N(h, t) = \partial_h v(h, ht), \qquad G_N(h, t) = \frac{(\operatorname{Re} u_N^\dagger d_N)^2}{\|u_N\|^2 (1 - p h^2 \|u_N\|^2)}.$$

The derivative in $d_N$ is evaluated at fixed frequency before the substitution. The quotient defining $u_N$ extends analytically to $h = 0$, with $u_N(0, t) = V + tA_0$ and $d_N(0, t) = V$. For small $|h|, |t|$ its norm is bounded away from zero, uniformly in $N$. The real-analytic function $G_N$ has uniformly bounded mixed derivatives, and parity gives $G_N(h, t) = G_N(-h, t)$. The Gram identity yields

$$G_N(0, t) - G_N(0, 0) = -\frac{\eta_N t^2 \Delta_N^{\mathrm{car}}}{\|V + tA_0\|^2} = O(t^2/N^2).$$

Integrating the bounded derivative $\partial_t \partial_h^2 G_N$, with the first $h$ derivative zero at $h = 0$, gives

$$\mathcal{K}_0(h, \epsilon) - \mathcal{K}_{\mathrm{res}}(h) = G_N(h, t) - G_N(h, 0) = O\left(\epsilon |h| + \frac{\epsilon^2}{N^2 h^2}\right). \tag{S40}$$

This estimate controls the effect of the carrier displacement in the joint limit.

*Location and value of the optimum.* Fix a sufficiently large constant $L$ and a sufficiently small $\delta > 0$. For $|h| \leq \sqrt{\epsilon}/L$, the sideband has norm at least $\kappa_1 \epsilon$ while $m \leq K_6(|h| + \epsilon)$. Consequently $1 - m^2/Q \geq \kappa_2 L^2 \epsilon$ at sufficiently small $\epsilon$. Cauchy–Schwarz and $m/Q \leq 1/(2\|r\|)$ give

$$\mathcal{K} \leq \frac{\|v'\|^2}{1 - pQ} \frac{m^2}{Q} + O\big(\epsilon(|h| + \epsilon)\big).$$

The first factor is at most $\eta_N + K_7 \epsilon$ by the uniform quadratic expansion (parity eliminates linear terms), so $\mathcal{K} \leq \eta_N - 4\epsilon$ for large enough $L$.

For $L\sqrt{\epsilon} \leq |h| \leq \delta$ one has $m \geq |h|/2$. The carrier-only term of the broadband information equals $\mathcal{K}_0 (m^2/Q)(1 - pm^2)/(1 - pQ)$. The cross and square terms involving $r^\dagger r'$ are $O(\epsilon^2)$, so $\mathcal{K} \leq \mathcal{K}_0 + K_8 \epsilon^2$. By Eq. (S40) and the resonant expansion,

$$\mathcal{K} \leq \eta_N - \tfrac{1}{2} a_N h^2 + O\big(\delta\epsilon + \epsilon/N^2 + \epsilon^2\big) \leq \eta_N - 4\epsilon$$

after choosing $\delta$ small, $N$ large and $L$ large. For $\delta \leq |h| \leq 1$, the uniform transfer to the classical resonant information, which has a strict gap from unity on this interval for all $p$, gives the same upper bound at small $\epsilon$.

The remaining region has $|h| = \tau\sqrt{\epsilon}$, $\tau \in [1/L, L]$. There, $m^2 = h^2 \eta_N [1 + O(\sqrt{\epsilon})]$ and $\|r\|^2 = \epsilon^2 b_N^2 [1 + O(\epsilon)]$. The sideband derivative contributes $O(\epsilon^2)$, and the factor $m^2/Q$ reduces the information by $\epsilon b_N^2/\tau^2$ to leading order. Together with Eq. (S40), this yields the uniform expansion

$$\mathcal{K} = \eta_N - \epsilon \left( a_N \tau^2 + \frac{b_N^2}{\tau^2} \right) + O(\epsilon^{3/2} + \epsilon/N^2).$$

The minimizer of the coefficient is $\tau = (b_N^2/a_N)^{1/4}$, contained in this interval for large $L$. It achieves $2\sqrt{a_N} b_N \epsilon$, with $2\sqrt{a_N} b_N = 2\sqrt{3 - p} + O(N^{-1}) < 4$. The constants in the region estimates can be chosen uniformly in $p$, since $1 - pQ \geq 1/4$, and uniformly in $N$ once $\eta_N$ is bounded away from zero. First choose $L$ so that the scaled minimizer lies strictly inside $[1/L, L]$ for all $p \in (0, 1]$, then reduce $\delta, \epsilon_0$ and increase $N_0$ as required. The bound inside the scaled region is uniform in $\tau$ on this compact interval. Evaluating at its minimizer gives the matching lower estimate on the supremum. The corresponding information exceeds the upper bound outside this region, establishing the stated supremum and remainder. The unique minimum in the scaled magnitude also gives $|h_{\mathrm{opt}}|/\sqrt{\epsilon} = (3 - p)^{-1/4} + o(1)$ in the joint limit. $\square$

## S4.4 Frequency requirements under active reoptimization

The frequency exponents are not specific to a fixed matched design. The following bound allows the reference preparation and all independent transition weights to vary with frequency. It uses the full scattering unitarity rather than an expansion around a prescribed dark state.

**Supplementary Theorem S4** (Control-independent frequency requirements)**.** *In Eq.* (S30)*, allow real $0 \leq J/g \leq 3/4$, $|h| \leq 1$, arbitrary independent bounded rail operators $\|F_\ell\| \leq 2$ with $[F_1, F_2^\dagger] = 0$, and any normalized reference state. The lowering and raising couplings remain adjoints of each other, as required by single-frequency real quadrature modulation. Let $\delta_M = 1 - I_M/(4p)$ be the binary-count information deficit for carrier selection ($M = 0$) or broadband detection ($M = \mathrm{all}$). For every $0 < p \leq 1$ and $\epsilon > 0$,*

$$
\begin{aligned}
\delta_0 &\geq \min\left\{d_*, \frac{\epsilon^2}{400(1+\epsilon^2/4)}\right\}, \\
\delta_{\mathrm{all}} &\geq \min\left\{d_*, \frac{\epsilon}{50}\right\}, \qquad d_* := \frac{1}{4000000}.
\end{aligned}
\tag{S41}
$$

*The controls may be reoptimized at each $\epsilon$ and excitation number, but are fixed in the local derivative with respect to $h$. The bounds include classical complex scalar controls.*

*Proof. Target-channel routing and information.* Use units $g = 1$ and write $R = \mathsf{L}^{-1}$ for the full resolvent. Let $u$ be the unit carrier source input and $S = \mathbb{I} + iR$ the full unitary scattering operator, including all output ports and harmonics. Unitarity follows from the scalar anti-Hermitian part $-i\mathbb{I}/2$ of $\mathsf{L}$. Denote the target projector by $P_1$, the entire detector projector by $P_D$, and the measured detector projector by $P_M \leq P_D$. Set $v = P_M S u$, $Q_M = \|v\|^2$, $x = \|P_1 S u\|^2$, $Q_{\mathrm{all}} = \|P_D S u\|^2$. For a regular count likelihood write $w = v/\sqrt{Q_M}$. Since $u \perp P_1$ and $|\langle u, S^\dagger w\rangle|^2 = Q_M$,

$$
\|P_1 S^\dagger w\|^2 \leq 1 - Q_M.
$$

The derivative in the measured port is $v' = iP_M S P_1 S u$. It follows that

$$
\mathcal{K}_M = \frac{(\mathrm{Re}\langle w, v'\rangle)^2}{1 - pQ_M} \leq \frac{x(1 - Q_M)}{1 - pQ_M} \leq x \leq 1 - Q_{\mathrm{all}}. \tag{S42}
$$

Thus near-ideal information forces almost unit routing into the target bath, even if the input is not chosen to be resonantly dark.

*An unavoidable counter-rotating amplitude.* Suppose $\delta_M \leq d_*$ and put $t = \sqrt{\delta_M} \leq 1/2000$. Write $X = Ru$ and denote its three optical components by $X_j$, with the reference input $c$ embedded at harmonic zero. Equation (S42) implies

$$
\|X_0 - ic\| \leq t, \quad \|X_2\| \leq t, \quad 1 - t^2 \leq \|X_1\|^2 \leq 1.
$$

Let the subscript $s$ denote the collection of nonzero harmonics. The target equations on those harmonics have diagonal inverse norm at most 2, so $\|X_{1,s}\| \leq 2(Jt + 2t) \leq 11t/2$. The carrier source equation gives $\|JX_{1,0} - c/2\| \leq 5t/2$. Since $1 - 32t^2 \leq \|X_{1,0}\| \leq 1$, these bounds yield

$$
\tfrac{1}{2} - \tfrac{5}{2}t \leq J \leq \tfrac{1}{2} + 3t, \qquad \|X_{1,0} - c\| \leq 12t, \quad \|X_1 - c\| \leq 18t.
$$

Moreover $\|v'\| \geq \sqrt{(1 - t^2)(1 - pQ_M)} \geq 1 - t^2$. For $e_1$ the carrier target vector with reference $c$, the resolvent derivative and $\|R\| \leq 2$ give

$$
\|P_D R e_1\| \geq 1 - t^2 - 36t > 0.96.
$$

To relate this to the link strengths, eliminate modes $0, 1$ before the detector in the resolvent. Their uncoupled inverse is harmonic diagonal and has norm at most 2; the detector block of $R$ also has norm at most 2. Acting on $e_1$, the coupling between these blocks has resonant and counter-rotating terms proportional to $F_\ell c$ and $F_\ell^\dagger c$, respectively, with prefactors of magnitude at most 1. Therefore, writing

$$
a = F_1 c, \quad b = F_2 c, \quad U = \|a\| + \|b\|, \quad W = \|F_1^\dagger c\| + \|F_2^\dagger c\|,
$$

one has $2(U + W) \geq \|P_D R e_1\|$, hence $\max(U, W) > 0.24$. The carrier detector equation also gives $\|a + ib\| \leq 40t$: the terms from $X_{1,0} - c$, $X_{0,0} - ic$, $X_{1,1}$ and $X_{0,1}$ are bounded by $2(12 + 1 + 11/2 + 1)t$, and the detector diagonal contributes at most $t$.

Set $\chi = (F_1^\dagger + iF_2^\dagger)c$ and write $e = b - ia$, so that $\|e\| \leq 40t$. The cross-rail commutator gives $\langle F_1^\dagger c, F_2^\dagger c\rangle = \langle b, a\rangle$, with the inner product conjugate-linear in its first argument. Thus

$$
\|\chi\|^2 = \|F_1^\dagger c\|^2 + \|F_2^\dagger c\|^2 + 2\,\mathrm{Re}(i\langle b, a\rangle) \geq W^2/2 + 2\|a\|^2 - 2\|e\|\|a\|.
$$

The last term is at least $-80t\|a\|$. If $W > 0.24$, minimizing $2\|a\|^2 - 80t\|a\|$ gives $-800t^2$. If $U > 0.24$, then $U \leq 2\|a\| + 40t$ and the increasing quadratic $2\|a\|(\|a\| - 40t)$ is at least 0.0198. In either case $\|\chi\| \geq 0.14$.

In the $k = -1$ detector equation, the numerator of $-2(1/\epsilon - i/2)X_{2,-1}$ differs from $\chi$ by a vector of norm at most $2(12 + 1 + 11/2 + 1)t = 39t$. Hence, with $r = \|X_{2,s}\|$,

$$
r \geq \frac{\epsilon}{20\sqrt{1 + \epsilon^2/4}}. \tag{S43}
$$

Since $r^2 \leq Q_{\text{all}} \leq \delta_M$, this proves the carrier bound (and initially the same bound for broadband detection). It also gives $\epsilon^2 \leq 400d_*/(1 - 100d_*) < 1/256$ in the near-ideal regime, without imposing a high-frequency assumption in the theorem.

*Broadband counting.* For $\epsilon < 1/16$, split the harmonics into the carrier and its complement. The complement operator is $\mathsf{A}/\epsilon + \mathsf{B}$, with $\|\mathsf{A}^{-1}\| \leq 1$ and $\|\mathsf{B}\| \leq 8$ (the regular terms have norms bounded by the diagonal, direct hopping and three conversion blocks). The carrier-to-complement block has norm at most $\sqrt{2} \leq 2$, since $K$ and $K^\dagger$ act on orthogonal optical input subspaces. The complement inverse is bounded by $2\epsilon$. With $\|X\| \leq 2$ and $\|X'\| \leq 4$, the projected equations yield

$$\|X_s\| \leq 8\epsilon, \qquad \|X_s'\| \leq 2\epsilon(8\epsilon + 8) \leq 18\epsilon.$$

Take $Q = Q_{\text{all}}$, $m^2 = Q - r^2$ and $z = r/\sqrt{Q}$. Applying the same unitarity estimate as in (S42) to the normalized carrier component alone and bounding the sideband derivative gives

$$\sqrt{\mathcal{K}_{\text{all}}} \leq \sqrt{1 - z^2} + \frac{18\epsilon z}{\sqrt{1 - pQ}} \leq \sqrt{1 - z^2} + 19\epsilon z.$$

For the carrier term use $w_c = \Pi_{k=0} P_D S u/m$ when $m > 0$. Unitarity gives $\|P_1 S^\dagger w_c\|^2 \leq 1 - m^2$. Its contribution to $\sqrt{\mathcal{K}_{\text{all}}}$ is at most $(m/\sqrt{Q})\sqrt{x(1 - m^2)/(1 - pQ)} \leq \sqrt{1 - z^2}$. The sideband term uses $\|X_s'\| \leq 18\epsilon$ and $Q \leq d_*$. When $m = 0$ the carrier contribution is zero. Since $0 \leq \mathcal{K}_{\text{all}} \leq 1$, $1 - \mathcal{K}_{\text{all}} \geq 1 - \sqrt{\mathcal{K}_{\text{all}}}$. Using $\sqrt{1 - z^2} \leq 1 - z^2/2$ and completing the square yields $\delta_M \geq z^2/4 - 361\epsilon^2$. Multiplying by $Q$ and using $Q \leq \delta_M$ and (S43),

$$\delta_M^2 + 361\epsilon^2 \delta_M \geq \frac{r^2}{4} \geq \frac{\epsilon^2}{1600(1 + \epsilon^2/4)}.$$

For $\delta_M \leq d_*$ and $\epsilon < 1/16$, divide by $\epsilon^2$ and subtract $361\delta_M$. The resulting lower bound on $\delta_M^2/\epsilon^2$ is $[1600(1 + \epsilon^2/4)]^{-1} - 361d_* > 1/2500$. This proves $\delta_M \geq \epsilon/50$. Outside the near-ideal region, both bounds follow from $\delta_M \geq d_*$. Singular likelihoods are included by limits from regular biases; an identically constant likelihood carries no information. Mixed reference preparations obey the same bounds by purification on an inert reference space, which leaves the binary probabilities unchanged. $\square$

**Explicit attainable bounds.** The fixed matched profiles also admit quantitative sufficient conditions, without an unspecified large-$N$ threshold. Use $N \geq 1$, $0 < \epsilon \leq 1/32$ and let $D_N = 2\sin[\pi/(2(N + 2))]$. Then

$$\begin{aligned} 1 - \mathcal{K}_0(-\epsilon, \epsilon) &\leq 400D_N^2 + 160000\epsilon^2, \\ 1 - \mathcal{K}_{\text{all}}(-\sqrt{\epsilon}, \epsilon) &\leq 200D_N^2 + 8000\epsilon. \end{aligned} \tag{S44}$$

The bounds are conservative; sharper high-frequency expansions for the fixed designs are given by Supplementary Theorems S1 to S3.

To prove (S44), let $P$ project onto harmonic zero, $G = H(0)^{-1}$ on that harmonic, $T$ be the complementary block of $\mathsf{L}$ and $C$ the carrier-to-complement block. Set

$$b_\epsilon = \frac{\epsilon}{1 - 8\epsilon}, \qquad d = |h| + 2b_\epsilon, \quad a = 4d + 2\sqrt{2}b_\epsilon, \quad B = 8d^2 + 64\epsilon b_\epsilon.$$

Then $\|T^{-1}\| \leq b_\epsilon$ and $\|C\| \leq \sqrt{2}$. The Schur complement gives $PRP = (H(0) + hP_1 - C^\dagger T^{-1} C)^{-1}$. Using $\|G\|, \|PRP\| \leq 2$ and bounding the complementary solution yields $\|(R - G)P\| \leq a$, with $G$ embedded at harmonic zero. Expansion to first order uses $\|T^{-1} - \epsilon \mathsf{A}^{-1}\| \leq 8\epsilon b_\epsilon$ and the exact second-order resolvent identity, so the carrier amplitude satisfies

$$\|v_0 - hV - \epsilon A_0\| \leq B, qquad\|v_s\| \leq 2\sqrt{2}b_\epsilon.$$

The identity $S^0 u = ie_1$ at resonance for a matched state, where $S^0 = \mathbb{I} + iG$ on the carrier, gives $\|P_1 S u\|^2 \geq 1 - a^2$. Write $Z = iSP_1Su$ and $Z^0 = -S^0 e_1$. Then $\|Z - Z^0\| \leq 2a$ and $\|P_M Z^0\|^2 = \eta_N$ for either selection. Hence

$$\|v_M'\|^2 \geq 1 - a^2 - (\sqrt{1 - \eta_N} + 2a)^2.$$

Put $\ell = h - \epsilon/2 \neq 0$ and $\rho_N = \|A_0 + V/2\|$. The loss from projecting $v_M'$ on the real line spanned by $v_M$ is at most $\|v_M' - v_M/\ell\|^2$. The binary denominator $1 - pQ_M \leq 1$ can only increase the information. Consequently a finite-size sufficient bound at $|h| \leq 1$, retaining the exact static quantities, is

$$1 - \mathcal{K}_M \leq a^2 + (\sqrt{1 - \eta_N} + 2a)^2 + \left( 2a + \frac{\epsilon\rho_N + B + \mathbf{1}_{M=\text{all}} 2\sqrt{2}b_\epsilon}{|h - \epsilon/2|} \right)^2. \tag{S45}$$

If the right-hand side is less than one the count is regular.

For a size-only bound, extend $s$ by $s_{-1} = s_{N+1} = 0$. Then $\sum_{j=-1}^{N}(s_{j+1} - s_j)^2 = D_N^2$. Let $d_-$ have components $i^j s_j$ for $0 \leq j < N$ on the $N-1$ sector, and $d_+$ components $i^j s_j$ for $1 \leq j \leq N$ on the $N+1$ sector (each rail ends at $N$). For the independent profile define $t_j = s_{j+1}$, and for the shared profile define $t_j = \sqrt{s_j s_{j+1}}$, $0 \leq j < N$. In either case $f_1(N-j)s_j = f_2(j+1)s_{j+1} = t_j$. Each $t_j$ lies between $s_j$ and $s_{j+1}$. Thus the norm of the vector of differences from either neighboring envelope is at most $D_N$. For the adjoint actions a factor $x\sqrt{x/y}$ can also occur, where $x, y$ are neighboring positive amplitudes and $1/2 \leq x/y \leq 2$. In that case $|x\sqrt{x/y} - y| \leq 2|x - y|$. Missing endpoint components are bounded by the first differences to zero. Summing the squared differences gives the following common bound on the ladder actions

$$
\begin{aligned}
\|F_1 c - d_-\|,\ \|F_2 c - i d_-\| &\leq 3D_N, \\
\|F_1^\dagger d_- - c\|,\ \|F_2^\dagger d_- + ic\| &\leq 3D_N, \\
\|F_1^\dagger c - d_+\|,\ \|F_2^\dagger c + i d_+\| &\leq 3D_N, \\
\|F_1 d_+ - c\|,\ \|F_2 d_+ - ic\| &\leq 3D_N.
\end{aligned}
$$

The phases here follow from the convention $c_j = i^j s_j$. Applying $H(0)$ to the trial vector $(0, ic, d_-)$ for $Ge_1$ leaves a residual of norm at most $9D_N/2$. Since $\|G\| \leq 2$ and the undetected component of $e_1 + i(0, ic, d_-)$ vanishes, $\sqrt{1 - \eta_N} = \|(\mathbb{I} - P_D)S^0 e_1\| \leq 9D_N$. Likewise $\|Kw - d_+\| \leq 3D_N$ and $\|K^\dagger d_+ - w/2\| \leq 3D_N$ for $w = (ic, c, 0)$. Using $A_0 = iP_D G K^\dagger K w$, $V = -iP_D G e_1$ and $P_D G u = 0$,

$$
\rho_N \leq 2\|K^\dagger K w - w/2\| \leq 2(3\sqrt{2} + 3)D_N \leq 15D_N.
$$

For $h = -\epsilon$, $a \leq 28\epsilon$ and $B \leq 328\epsilon^2$. For $h = -\sqrt{\epsilon}$, $a \leq 9\sqrt{\epsilon}$ and $B \leq 36\epsilon$. These follow from $b_\epsilon \leq 2\epsilon$ and $\epsilon \leq 1/32$. In Eq. (S45), the carrier choice gives the upper bound

$$
(9D_N + 56\epsilon)^2 + 784\epsilon^2 + (10D_N + 275\epsilon)^2 \leq 400D_N^2 + 160000\epsilon^2.
$$

For broadband, $15\sqrt{\epsilon} \leq 3$ and $b_\epsilon \leq 4\epsilon/3$, hence $2\sqrt{2}b_\epsilon/\sqrt{\epsilon} \leq 4\sqrt{\epsilon}$. The last squared term is bounded using $18 + 36 + 4 = 58 < 60$, giving

$$
(9D_N + 18\sqrt{\epsilon})^2 + 81\epsilon + (3D_N + 60\sqrt{\epsilon})^2 \leq 200D_N^2 + 8000\epsilon.
$$

**Consequences for the drive frequency.** Together, Eqs. (S41) and (S44) give matching frequency exponents even when the reference state, link amplitudes, hopping and pump phases are reoptimized within the bounded single-tone model. In particular, a deficit $\leq A/N^2 < d_*$ requires

$$
\frac{\Omega}{g} \geq \frac{N\sqrt{1 - 100A/N^2}}{40\sqrt{A}} \quad \text{(carrier)}, \qquad \frac{\Omega}{g} \geq \frac{N^2}{100A} \quad \text{(broadband)}.
$$

Linear and quadratic frequency growth, respectively, suffice with the fixed matched profiles. The sharp asymptotic expansion for those profiles has the more restrictive hypotheses of the preceding subsection, but the order bounds above are explicit. The hypotheses of independent bounded links and a single real quadrature drive are essential to the leakage argument; additional tones, different bath spectra and other measurement schemes need not satisfy these bounds.

**Uniform expansions and finite filter rejection.** The sharper expansions of the preceding subsection hold jointly in $N$ and $\epsilon$ for the two fixed matched profiles, with only the bias optimized over $|h| \leq 1$. If an external filter imposes an $N$-dependent carrier transmission $\alpha_N > 0$ with no sideband leakage, the low-probability count information scales linearly with $\alpha_N$ ($p_{\text{eff}} = p\alpha_N$). If the relative sideband transmission $\tau = \beta/\alpha_{\text{car}} > 0$ stays fixed, balancing $a_N h^2$ against $\tau\epsilon^2/h^2$ restores a linear-in-$\epsilon$ bias-optimized penalty of order $\sqrt{\tau}\,\epsilon$, This leading-order balance suggests a crossover at $\tau$ of order $N^{-2}$ when $\Omega/g$ grows linearly with $N$. The exact count likelihood with finite sideband transmission must be used to analyze the joint limit.

# S5 Two-rail bounds at fixed excitation

## S5.1 Exact reduction at fixed excitation

Let $N \geq 1$ denote the fixed excitation number and order the input by $k = k_2$. For each $k$ the dimensionless block of modes $0, 1$ has inverse

$$
B^{-1} = \frac{1}{1 + ih} \begin{pmatrix} i - 2h & 1 \\ 1 & i \end{pmatrix}.
$$

Detector state $j$ couples with amplitude $1/2$ to mode 1 at $k = j$ and mode 0 at $k = j + 1$. Let $A$ be the adjacency matrix of the open path $j = 0, \ldots, N - 1$. The diagonal self-energy is $i/2$ and the nearest-neighbor self-energy is $1/[4(1 + ih)]$. Multiplying the Schur equation by $-4(1 + ih)$ and using $S_D = i\psi_D$ gives

$$[4i(1 + ih)\mathbb{I} + A]S_D(h) = 2i\bigl(c_j + (i - 2h)c_{j+1}\bigr)_{j=0}^{N-1}. \tag{S46}$$

The imaginary part of the matrix is $4\mathbb{I}$ for real $h$. Thus $S_D(0) = 0$ exactly when $c_{j+1} = ic_j$. The kernel is one-dimensional, so a mixed state with zero background must also be supported on this ray.

**Cost of exact cancellation.** Set $v_j = i^j$. For the normalized dark input, differentiation gives $d_D = 4(4i\mathbb{I} + A)^{-1}v/\sqrt{N + 1}$. Since $v^\dagger v = N$,

$$1 - \eta_{\text{tot}} = \frac{1 + (Av)^\dagger(16\mathbb{I} + A^2)^{-1}Av}{N + 1}. \tag{S47}$$

For $N \geq 2$ the interior entries of $Av$ vanish and both end entries have unit modulus. The spectral bound $0 \leq A^2 \leq 4\mathbb{I}$ then proves Eq. (10). To obtain the limiting coefficient, put $B_N = (16\mathbb{I} + A^2)^{-1}$. Its convergent expansion

$$B_N = \frac{1}{16}\sum_{r \geq 0}(-A^2/16)^r$$

has norm ratio at most $1/4$. The endpoint diagonal entries agree with those of the semi-infinite path through terms $r < N$, since a closed walk of length $2r$ starting at the endpoint cannot reach site $N$ and return. The off-diagonal endpoint entries vanish for $2r < N - 1$. Hence their respective errors from the semi-infinite diagonal limit and zero are both $O(2^{-N})$. For the half-line path, the endpoint resolvent $m(z) = \langle 0|(z\mathbb{I} - A_\infty)^{-1}|0\rangle$ satisfies $m = (z - m)^{-1}$ by deleting the first site. At $z = 4i$ the root with negative imaginary part is $m(4i) = i(2 - \sqrt{5})$. Thus $(B_\infty)_{00} = -\operatorname{Im} m(4i)/4 = (\sqrt{5} - 2)/4$ and

$$1 - \eta_{\text{tot}} = \frac{\sqrt{5}/2 + O(2^{-N})}{N + 1}.$$

For $N = 1$, $A = 0$. The single remaining component in Eq. (S46) gives

$$S_D(h) = \frac{-ih}{\sqrt{2}(1 + ih)}, \qquad P_{\text{click}}(h) = \frac{ph^2}{2(1 + h^2)}. \tag{S48}$$

Its derivative in probability is $ph/(1 + h^2)^2$.

**Sine envelope.** Write $c_k = i^k f_k$ with $f_k$ real. Conjugating Eq. (S46) by the diagonal phases $i^j$ and dividing by $i$ leaves a real matrix at $h = 0$. Replacing $h$ by $-h$ complex conjugates the transformed equation, so the count probability is even. For $f_k = \sqrt{2/(N + 2)}\sin[(k + 1)t]$, $t = \pi/(N + 2)$, we obtain

$$1 - \eta_{\text{tot}} = \frac{\pi^2}{(N + 2)^2} + O(N^{-3}), \qquad q_{\text{leak}} = \frac{\pi^2}{4(N + 2)^2} + O(N^{-3}). \tag{S49}$$

To derive these coefficients, first extend the sine to all integer sites. For a plane wave $w^j$ after removal of the chiral phase, $w = e^{it}$, the zero-shift response factors for the amplitude and its derivative are

$$s(t) = \frac{1 - w}{2 + i\sin t}, \qquad d(t) = -i\frac{(1 + w)^2}{(2 + i\sin t)^2}. \tag{S50}$$

Their squared moduli are $t^2/4 + O(t^4)$ and $1 - t^2 + O(t^4)$, respectively. The two waves at $\pm t$ combine to give a shifted sine of the same frequency for each output. Summing its square over any $N + 2$ consecutive sites gives the corresponding squared modulus after normalization.

Only two sites are omitted in the finite detector. Near either end, each extended solution at distance $m$ from that end is $O((1 + m)N^{-3/2})$, since $s(0) = 0$ and $d(t)/d(0) = 1 + O(t^2)$. Cutting the chain introduces source errors of order $N^{-3/2}$ at the endpoints. The Neumann series for $(4i\mathbb{I} + A)^{-1}$ has terms of range $l$ bounded in norm by $2^{-l}/4$. The corrections therefore decay geometrically into the interior, with at most an extra linear factor for the differentiated equation. Their squared norms and cross terms with the extended solutions are $O(N^{-3})$. This proves Eq. (S49).

The sine envelope minimizes the discrete Dirichlet energy with virtual endpoints $f_{-1} = f_{N+1} = 0$ [7]. Its eigenvalue is

$$\lambda_1 = 4\sin^2\left(\frac{\pi}{2(N + 2)}\right). \tag{S51}$$

The scattering metric also depends on how the chain ends. At $N = 100$ the scaled deficit in Table S5 is 9.738 791 for the response norm and 9.738 806 after the SLD projection in Eq. (S4). The scaled leakage is 2.364 219.

Table S5: Sine-state response with constant links. At $N = 1$ the two paths cancel exactly.

| $N$ | $\eta_{\text{tot}}$ | $q_{\text{leak}}$ | $(N+2)^2(1-\eta_{\text{tot}})$ | $(N+2)^2 q$ |
| --- | --- | --- | --- | --- |
| 1 | 0.500 000 | 0 | 4.500 000 | 0 |
| 2 | 0.631 521 | 0.020 185 | 5.895 659 | 0.322 961 |
| 3 | 0.743 220 | 0.023 461 | 6.419 491 | 0.586 516 |
| 5 | 0.849 413 | 0.020 764 | 7.378 747 | 1.017 415 |
| 7 | 0.901 745 | 0.016 130 | 7.958 673 | 1.306 538 |
| 11 | 0.949 101 | 0.009 759 | 8.601 931 | 1.649 288 |
| 15 | 0.969 079 | 0.006 366 | 8.936 231 | 1.839 706 |
| 23 | 0.985 172 | 0.003 266 | 9.267 686 | 2.041 115 |
| 31 | 0.991 342 | 0.001 970 | 9.428 624 | 2.145 295 |
| 47 | 0.996 008 | 0.000 938 | 9.583 979 | 2.251 345 |
| 63 | 0.997 714 | 0.000 546 | 9.658 934 | 2.304 949 |
| 100 | 0.999 064 | 0.000 227 | 9.738 791 | 2.364 219 |

## S5.2 Matching the coupling to a finite phase reference

**Exact response identity.** Use the three optical modes of Eq. (8) with the shifts replaced by $F_1, F_2$. These are the restrictions of $F_\ell |k\rangle = f_\ell(k) |k-1\rangle$ to total occupation $N$, with $F_\ell |0\rangle = 0$ on its own rail. Nonzero weights can be complex. Set $c = \sum_k c_k |N-k, k\rangle$. Extinction requires

$$F_2 c = iF_1 c, \qquad c_{j+1} = i\frac{f_1(N-j)}{f_2(j+1)} c_j. \tag{S52}$$

The row of links in this model is $(F_2, F_1)/2$. From the inverse doublet in Sec. S5.1, $T = -iM/4$ and $U_{A'}c = -iF_1 c$, where

$$M = 2\mathbb{I} + F_1F_1^\dagger + F_2F_2^\dagger - i(F_1F_2^\dagger + F_2F_1^\dagger), \qquad y = 4M^{-1}F_1 c. \tag{S53}$$

Here $y$ denotes the response with its common phase removed, so $\eta_{\text{tot}} = \|y\|^2$. The Hermitian part of $M$ is at least $2\mathbb{I}$. Taking the real part of $y^\dagger M y = 4y^\dagger F_1 c$ and using Eq. (S52) gives

$$2(1 - \eta_{\text{tot}}) = \|F_1^\dagger y - c\|^2 + \|F_2^\dagger y + ic\|^2. \tag{S54}$$

Thus a dark input loses response precisely to the extent that the two reverse conversions fail to reconstruct it.

**Bosonic extension.** On the two-mode Fock space set $F_\ell = (g_0/J)c_\ell$, with $J = g/2$, including the displacement in $c_\ell$. The same elimination applies to the resonant model on the common operator domain. For a normalized dark state $c$ with $F_2 c = iF_1 c$, set $y = 4M^{-1}F_1 c$ as in Eq. (S53). Expanding the squares in Eq. (S54) gives $2 + y^\dagger(F_1F_1^\dagger + F_2F_2^\dagger)y - 4\,\mathrm{Re}(y^\dagger F_1 c)$. The real part of $y^\dagger M y = 4y^\dagger F_1 c$ reduces this expression to $2 - 2\|y\|^2$. The identity is exact for states on the domain of these products. The Fano relation additionally requires the large-displacement limit at fixed centered fluctuations.

**Complex phases do not enlarge the class.** For any $N$-dependent complex nonzero weights $f_\ell(k) = |f_\ell(k)|e^{i\theta_{\ell,k}}$ $(k = 1, \ldots, N)$, define the diagonal rail unitaries $U_\ell |k\rangle = e^{i\phi_\ell(k)} |k\rangle$ with $\phi_\ell(0) = 0$ and $\phi_\ell(k) - \phi_\ell(k-1) = -\theta_{\ell,k}$. Conjugating the lowering operators gives $U_\ell^\dagger F_\ell U_\ell |k\rangle = |f_\ell(k)| |k-1\rangle$, making all nonzero weights positive simultaneously across every sector while preserving the relation $|f_1(k)| = |f_2(k)|$, exact extinction, and the response norm $\eta_{\text{tot}}$ (including across sector interfaces). It therefore suffices to consider positive weights. The lower bound for identical links uses compactness of the envelope and weak convergence of the return errors, followed by the discrete reflection-current identity in Eq. (S57). No uniform bound on the nonzero transition strengths is required.

The matched bounds below use $J = g/2$ and equal linewidths as in the main text. The profile normalization in Fig. 3 fixes the geometric mean of each matched profile to one, since the sine envelope has equal endpoint amplitudes.

**Sharp optimal constant $\pi^2$ (lower bound for all couplings within the stated model).** Put $p_j = |c_j|^2$. In the two squares of Eq. (S54), the unmatched endpoints contribute $p_0 + p_N$. For each $j$ set $a = f_1(N-j)$ and $b = f_2(j+1)$. The paired contribution is the squared distance from $(c_j, -ic_{j+1})$ to $y_j(a^*, b^*)$. Projection onto this complex line removes

$$\frac{|ac_j - ibc_{j+1}|^2}{|a|^2 + |b|^2} = \frac{4p_jp_{j+1}}{p_j + p_{j+1}},$$

where $bc_{j+1} = iac_j$ by Eq. (S52). Subtracting this projection from $p_j + p_{j+1}$ and summing gives

$$2(1 - \eta_{\text{tot}}) \geq \Phi_N(p) := p_0 + p_N + \sum_{j=0}^{N-1} \frac{(p_j - p_{j+1})^2}{p_j + p_{j+1}}. \tag{S55}$$

By Cauchy–Schwarz, $(p_j - p_{j+1})^2/(p_j + p_{j+1}) \geq 2w_j(p_{j+1} - p_j) - w_j^2(p_j + p_{j+1})$ for any real $w_j$, and on the boundaries $p_0 \geq (2w_{-1} - w_{-1}^2)p_0$ and $p_N \geq (-2w_N - w_N^2)p_N$ since $2w - w^2 \leq 1$. Regrouping by $p_k$ yields

$$\Phi_N(p) \geq \sum_{k=0}^{N} p_k \left[2 - (1 - w_{k-1})^2 - (1 + w_k)^2\right].$$

For $N = 1$, $\Phi_1 \geq 1$, so $L_1 \geq 1/2 > \pi^2/49$. Otherwise put $\delta = \pi/(N + 6)$ and $R = \sqrt{2 - 2\delta^2}$. Start at $w_{-1} = 1$ and take

$$w_k = -1 + \sqrt{R^2 - (1 - w_{k-1})^2}, \quad 0 \leq k < N.$$

We show that every iterate is at least $1 - R$. This both permits the next step and allows $w_N = -1$ in the final bracket. Suppose a first crossing occurred at $k < N$. Up to and including that step write $d_j = w_{j-1} - w_j$. The recurrence gives $2d_j = 2\delta^2 + w_{j-1}^2 + w_j^2 > 0$. Also $(1 - w_{j-1}) + (1 + w_j) \geq R$ since both terms are nonnegative and their squared sum is $R^2$. Thus $d_j \leq 2 - R$ and $\delta^2 + w_{j-1}w_j = d_j(2 - d_j)/2 > 0$. The angles $\theta_j = \arctan(w_j/\delta)$ decrease in steps smaller than $\pi/2$, with

$$\theta_{j-1} - \theta_j \leq \tan(\theta_{j-1} - \theta_j) = \delta \left(1 + \frac{d_j}{2 - d_j}\right).$$

Since $\sum_{j=0}^{k} d_j \leq 2$, a crossing would imply

$$\pi - \delta \left(1 + \frac{1}{R - 1}\right) \leq \arctan(1/\delta) + \arctan((R - 1)/\delta) < \theta_{-1} - \theta_k \leq \delta(N + 2/R).$$

This contradicts $1 + 1/(R - 1) + 2/R < 6$. Indeed $R = \sqrt{2 - 2\pi^2/(N + 6)^2}$ increases strictly with $N$, so $1 + 1/(R - 1) + 2/R$ decreases strictly with $N$; at $N = 2$ ($R = \sqrt{2 - \pi^2/32} \simeq 1.3006$), it equals $5.8644 < 6$ (approaching $2 + 2\sqrt{2} \simeq 4.8284$ as $N \to \infty$). Thus $1 - R \leq w_k \leq 1$ for every iterate. Taking $w_N = -1$ makes the final bracket at least $2 - R^2 = 2\delta^2$; the preceding brackets equal $2\delta^2$ by construction. Since $\sum_k p_k = 1$, this proves $L_N \geq \delta^2$.

**Attainment by the two matched profiles.** Take $s_j = \sqrt{2/(N + 2)} \sin[\pi(j + 1)/(N + 2)]$ and $r_j = s_{j+1}/s_j$ for $0 \leq j < N$. For $t = 1$ or $1/2$, set $a_j = f_1(N - j) = r_j^t$ and $b_j = f_2(j + 1) = r_j^{t-1}$. Reflection of the sine gives the profiles in the main text. Both have $c_j = i^j s_j$ and $1/2 \leq r_j \leq 2$. Use $v_j = i^j s_j$ on the detector chain.

Let $m_j = \min(j + 1, N - j)$, $\alpha = \pi/(N + 2)$ and $u_j = r_j - 1$. The sine formula gives $s_j \leq C m_j N^{-3/2}$ and $r_j = \cos \alpha + \sin \alpha \cot[(j + 1)\alpha]$. Consequently $|u_j| \leq C/m_j$ and $|u_{j \pm 1} - u_j| \leq C/m_j^2$ for existing neighbors. The latter follows from the cotangent difference formula and $\sin[(j + 1)\alpha] \geq c\, m_j/(N + 2)$; neighboring values of $m_j$ differ by at most one. Constants here and below are independent of $N$.

In the interior, the residual $(Mv - 4F_1c)_j/v_j$ is

$$2 + a_j^2 + b_j^2 + b_j a_{j+1} r_j - a_j b_{j-1}/r_{j-1} - 4a_j.$$

Expanding the powers about $r = 1$, the constant term vanishes. The coefficient of $u_j$ is $(4t - 2) + 2t - (2t - 2) - 4t = 0$ when neighboring ratios are replaced by $r_j$. The replacement error is $O(m_j^{-2})$, as is the quadratic Taylor remainder, since the ratios stay in $[1/2, 2]$. The residual is thus $O(N^{-3/2}/m_j)$ at each interior site. At the two endpoints the missing terms leave a residual $O(N^{-3/2})$, because the links are bounded and the endpoint amplitudes have that order. Summing squares gives $\|Mv - 4F_1c\| = O(N^{-3/2})$. Since the Hermitian part of $M$ is at least $2\mathbb{I}$, $\|y - v\| \leq \|M^{-1}\| \|Mv - 4F_1c\| = O(N^{-3/2})$.

For $y = v$, the interior return errors after removing phases are $(a_j - 1)s_j$ and $(b_j - r_j)s_j$. Taylor expansion gives $t(s_{j+1} - s_j)$ and $(t - 2)(s_{j+1} - s_j)$, respectively, with errors $O(N^{-3/2}/m_j)$ per site. The unmatched ends contribute $O(N^{-3/2})$ in norm. Replacing $v$ by $y$ changes the return errors by $O(N^{-3/2})$ because the links are bounded. The exact sine gradient satisfies

$$\sum_{j=0}^{N-1} (s_{j+1} - s_j)^2 = 4 \sin^2(\alpha/2) - s_0^2 - s_N^2 = \frac{\pi^2}{(N + 2)^2} + O(N^{-3}).$$

The leading error vectors have norm $O(N^{-1})$, so their cross terms with the remainders are $O(N^{-5/2})$. Applying Eq. (S54) yields

$$1 - \eta_{\text{tot}} = \left[1 + (t-1)^2\right] \frac{\pi^2}{(N+2)^2} + O(N^{-5/2}).$$

The flat second rail attains the coefficient $\pi^2$, and identical links attain $5\pi^2/4$.

**Why identical rails cost an extra quarter.** We minimize the leading deficit over all common magnitude profiles, allowing arbitrary dependence on $N \geq 2$. No smoothness and no uniform upper or lower bound on the nonzero weights is assumed. Each ladder has an independent phase convention, so the lowering weights may be taken positive. Write $c_j = i^j s_j$ with $s_j > 0$, where $s$ now denotes any normalized dark envelope, $\sum_{j=0}^{N} s_j^2 = 1$. Set $a_j = f(N-j)$, $b_j = f(j+1)$ and $Rj = N-1-j$ on the $N$ detector sites. Since $a_j s_j = b_j s_{j+1}$ and $a_{Rj} = b_j$, the ratios $s_{j+1}/s_j$ telescope to $s_{N-j} = s_j$. Writing $y_j = i^j z_j$, the return equation becomes the real system

$$(2 + a_j^2 + b_j^2) z_j + b_j a_{j+1} z_{j+1} - a_j b_{j-1} z_{j-1} = 4 a_j s_j,$$

Missing terms at the endpoints are omitted. The solution $z$ is real because the transformed system and source are real and $M$ is invertible. Put $A_j = a_j z_j$, $B_j = b_j z_j$ and

$$u_j = \tfrac{1}{2}(A_j + B_j - s_j - s_{j+1}), \qquad v_j = \tfrac{1}{2}(A_j - B_j - s_j + s_{j+1}).$$

The proof uses the return errors to control the discrete envelope gradient. A bounded $N^2 L_N$ gives compactness in $H^1$ and weak $L^2$ limits for the two error fields. Reflection of the return equation then fixes the odd part of the mean error on $\{S > 0\}$. This contributes at least one quarter of the limiting gradient energy in addition to the gradient term itself. The zero set contributes no gradient energy almost everywhere. The following lemmas give the details.

**Supplementary Lemma S3** (Exact decomposition)**.** *With* $L_N := 1 - \eta_{\text{tot}}$*,*

$$L_N = \tfrac{1}{2}(s_0^2 + s_N^2) + \sum_j (u_j^2 + v_j^2), \qquad v_j = (s_{j+1} - s_j) \left(1 + \frac{u_j}{s_j + s_{j+1}}\right). \tag{S56}$$

*Proof.* The first relation is Eq. (S54), whose interior return errors are $u_j + v_j = A_j - s_j$ and $u_j - v_j = B_j - s_{j+1}$. The second follows from the dark ratio, $B_j = A_j s_j / s_{j+1}$. □

**Supplementary Lemma S4** (Uniform bounds and compactness)**.** *Let* $\ell = 1/N$ *and take a subsequence with* $L_N \leq K\ell^2$*. Let* $S_N$ *be the piecewise linear interpolant of* $S_N(j\ell) = s_j/\sqrt{\ell}$*,* $j = 0, \ldots, N$*, and let* $U_N = u_j/\ell^{3/2}$*,* $V_N = v_j/\ell^{3/2}$ *on the cell* $[j\ell, (j+1)\ell)$*,* $j = 0, \ldots, N-1$*. Then a further subsequence satisfies* $S_N \to S$ *uniformly and weakly in* $H^1(0,1)$*, with* $S \geq 0$*,* $S(x) = S(1-x)$*,* $S \in H_0^1$*,* $\int S^2 = 1$*, and* $U_N \rightharpoonup U$*,* $V_N \rightharpoonup V$ *in* $L^2(0,1)$*.*

*Proof.* First, Eq. (S56) gives $\delta_j = v_j - \delta_j u_j/(s_j + s_{j+1})$ for $\delta_j = s_{j+1} - s_j$, with $|\delta_j|/(s_j + s_{j+1}) \leq 1$ because $s_j > 0$. Hence $|\delta_j| \leq |v_j| + |u_j|$ and

$$\|S_N'\|_2^2 = \ell^{-2} \sum_j \delta_j^2 \leq 2L_N/\ell^2 \leq 2K.$$

Exact integration over the cells gives

$$\int_0^1 S_N^2 = 1 - \tfrac{1}{2}(s_0^2 + s_N^2) - \tfrac{1}{6} \sum_j \delta_j^2 = 1 + O(\ell^2).$$

The endpoint values $S_N(0) = S_N(1) = s_0/\sqrt{\ell}$ are $O(\sqrt{\ell})$ because $s_0^2 \leq L_N$. Finally $\|U_N\|_2^2 + \|V_N\|_2^2 = \ell^{-2} \sum_j (u_j^2 + v_j^2) \leq K$. The $H^1$ bound gives uniform subsequential convergence in one dimension by equicontinuity and boundedness, as well as weak $H^1$ convergence. Weak compactness in $L^2$ gives the two error limits. The endpoint and normalization identities pass to the limit. □

**Supplementary Lemma S5** (Limit of the current identity)**.** *On* $\Omega_+ = \{S > 0\}$ *one has* $V = S'$ *and* $U(1-x) - U(x) = S'(x)$ *almost everywhere.*

*Proof.* Write the real return equation at site $j$ and at the reflected site $Rj = N-1-j$. Because $a_{Rj} = b_j$, $b_{Rj} = a_j$, and $s_{N-j} = s_j$ (so $a_{Rj} s_{Rj} = b_j s_{j+1} = a_j s_j$), reflection preserves both the diagonal $D_j := 2 + a_j^2 + b_j^2$ and the drive $4a_j s_j$, while reversing the two off-diagonal signs:

$$\begin{aligned} D_j z_j + b_j a_{j+1} z_{j+1} - a_j b_{j-1} z_{j-1} &= 4a_j s_j, \\ D_j z_{Rj} + a_j b_{j-1} z_{R(j-1)} - b_j a_{j+1} z_{R(j+1)} &= 4a_j s_j, \end{aligned}$$

with out-of-range terms ($j = -1$ and $j = N$) set to zero (since $R(j+1) = Rj - 1$ and $R(j-1) = Rj + 1$). Multiplying the first line by $z_{Rj}$, subtracting the second multiplied by $z_j$, and canceling $D_j z_j z_{Rj}$ gives

$$b_j a_{j+1}(z_{j+1} z_{Rj} + z_{R(j+1)} z_j) - a_j b_{j-1}(z_{j-1} z_{Rj} + z_{R(j-1)} z_j) = 4 a_j s_j (z_{Rj} - z_j).$$

Using $a_j s_j = b_j s_{j+1} = H_j(a_j + b_j)/2$ with harmonic mean $H_j = 2 s_j s_{j+1}/(s_j + s_{j+1})$, and noting that $u_{Rj} - u_j = (A_{Rj} + B_{Rj} - A_j - B_j)/2 = (a_j + b_j)(z_{Rj} - z_j)/2$ (since $s_{Rj} = s_{j+1}$ and $s_{Rj+1} = s_j$), we obtain the discrete reflection-current identity

$$\begin{aligned} J_j - J_{j-1} = 4H_j(u_{Rj} - u_j), \qquad H_j = \frac{2 s_j s_{j+1}}{s_j + s_{j+1}}, \\ J_j = b_j a_{j+1}(z_{j+1} z_{Rj} + z_{R(j+1)} z_j) = A_{j+1} A_{Rj} + B_{R(j+1)} B_j, \qquad J_{-1} = J_{N-1} = 0. \end{aligned} \tag{S57}$$

The boundary conditions $J_{-1} = J_{N-1} = 0$ follow immediately from the missing terms at $j = 0$ and $j = N - 1$. Take $\psi \in C_c^\infty(\Omega_+)$. On a compact neighborhood of its support, $S \geq \delta > 0$, so $s_j \geq \delta\sqrt{\ell}/2$ for large $N$, while $|u_j|, |v_j| \leq \sqrt{K}\,\ell$. Hence $u_j/(s_j + s_{j+1}) = O(\sqrt{\ell})$ and $V = S'$ there by Eq. (S56). Also $H_j/\sqrt{\ell} \to S$ uniformly, since the harmonic mean lies between its arguments, and $A_j/\sqrt{\ell}, B_j/\sqrt{\ell} \to S$ uniformly, since each return error is $O(\ell)$. Because $J_j = A_{j+1} A_{Rj} + B_{R(j+1)} B_j$ depends solely on the return products $A_j, B_j$ and not on the bare couplings $f(k)$ separately, no uniform upper or lower bound on $f(k)$ is needed to pass to the limit. Consequently $J_j/\ell \to 2S^2$ uniformly. Put $\psi_j = \psi(j\ell)$. Summation by parts gives

$$\sum_{j=0}^{N-1} \ell\, \frac{J_j - J_{j-1}}{\ell^2} \psi_j = -\sum_{j=0}^{N-2} \ell\, \frac{J_j}{\ell}\, \frac{\psi_{j+1} - \psi_j}{\ell} \longrightarrow -\int 2S^2 \psi'.$$

Reflection $x \mapsto 1 - x$ maps cell $j$ exactly onto cell $Rj$. The right-hand side of Eq. (S57), treated by uniform convergence of $H_j/\sqrt{\ell}$ and weak convergence of $U_N$, converges to $\int 4S[U(1-x) - U(x)]\psi$. Thus $(2S^2)' = 4S[U(1-x) - U(x)]$ in distributions on $\Omega_+$, which gives the claim. $\square$

**Supplementary Lemma S6** (Lower bound)**.** $\liminf_{N\to\infty} N^2 L_N \geq 5\pi^2/4$.

*Proof.* If the lower limit is infinite there is nothing to prove; otherwise take a subsequence realizing it and apply Supplementary Lemmas S4 and S5. The set $\Omega_+$ is symmetric and $S'(1-x) = -S'(x)$, so the odd part of $U$ equals $-S'/2$ on $\Omega_+$. Since $S' = 0$ almost everywhere on $\{S = 0\}$, $\|V\|_2^2 \geq \|S'\|_2^2$ and $\|U\|_2^2 \geq \|S'\|_2^2/4$. Weak lower semicontinuity and the Dirichlet inequality yield

$$\liminf_{N\to\infty} N^2 L_N \geq \int_0^1 (U^2 + V^2)\, dx \geq \frac{5}{4} \int_0^1 |S'|^2\, dx \geq \frac{5}{4}\pi^2.$$

$\square$

The square-root profile above attains this limit. The bound is a lower limit and carries no explicit finite-$N$ remainder. Every subsequence attaining it has limiting envelope $\sqrt{2}\sin(\pi x)$ by equality in the Dirichlet inequality and positivity. If the full sequence of scaled deficits converges to the bound, compactness gives uniform convergence of the full sequence of envelopes. Supplementary Lemma S3 and the identity (S57) were also checked in floating point on random positive profiles for $N = 2, 3, 5, 9, 20$, with residuals below $2 \times 10^{-12}$.

**Static-disorder susceptibility.** Let $a_j = f_1(N-j)$ and $b_j = f_2(j+1)$, $0 \leq j < N$, and perturb the nominal links multiplicatively by $1 + \sigma Z_{a,j}$ and $1 + \sigma Z_{b,j}$. The pairs are independent and identically distributed across $j$, with zero means, unit marginal variances, finite fourth moments and local correlation $\rho$. We use real weights and the phase convention $c_j = i^j s_j$. With state recalibration $a_j s_j = b_j s_{j+1} = v_j$ exactly. In this real gauge the detector response $y$ obeys $My = 4v$ with diagonal $2 + a_j^2 + b_j^2$, upper diagonal $b_j a_{j+1}$ and lower diagonal $-b_j a_{j+1}$. Denote by $\Delta_0$ the ideal resonant deficit of the chosen matched profile and by $\Delta_{\mathrm{rec}}$ its recalibrated deficit. For the sine profiles with independent or identical ideal links, including a fixed window shift, the controlled limit $\sigma\sqrt{N} \to 0$ gives

$$\Delta_{\mathrm{rec}} = \Delta_0 + \frac{6 - 4\rho}{\sqrt{5}} \sigma^2 + o_{\mathbb{P}}(N^{-2} + \sigma^2). \tag{S58}$$

Here $o_{\mathbb{P}}(r_N)$ denotes a remainder divided by $r_N$ that tends to zero in probability under the link-error ensemble.

To derive the coefficient, write $y = v + e$, so $e = -M^{-1}(Mv - 4v)$. The dark recurrence eliminates adjacent amplitudes from the residual:

$$\begin{aligned} (Mv - 4v)_j = v_j \big[ & a_j^2 + b_j^2 - 2 \\ & + \mathbf{1}_{j<N-1} a_{j+1}^2 - \mathbf{1}_{j>0} b_{j-1}^2 \big]. \end{aligned} \tag{S59}$$

The two paired return errors in Eq. (S54) are $(a_j^2 - 1)s_j + a_j e_j$ and $(b_j^2 - 1)s_{j+1} + b_j e_j$, with endpoint errors $-s_N$ and $-s_0$. In the bulk the links approach unity. Let $E$ act by $(Eu)_j = u_{j+1}$, and set $T = 4\mathbb{I} + E - E^{-1}$ on the infinite path. Writing $\alpha_j = \sigma Z_{a,j}$, $\beta_j = \sigma Z_{b,j}$, the new residual is, to leading order, the nominal envelope times $2[(1 + E)\alpha + (1 - E^{-1})\beta]$. The disorder-induced change of $e$ is correspondingly the envelope times

$$-2T^{-1}[(1 + E)\alpha + (1 - E^{-1})\beta].$$

For Fourier variable $k$, let $z = e^{ik}$ and $t = 4 + z - z^{-1}$. The multipliers are $L_a = -2(1 + z)/t$ and $L_b = -2(1 - z^{-1})/t$. For independent errors the half-sum of the squared transfer functions of the two return errors is

$$\frac{|2 + L_a|^2 + |L_b|^2 + |L_a|^2 + |2 + L_b|^2}{2} = \frac{12}{4 + \sin^2 k}. \tag{S60}$$

Its Brillouin-zone mean is $6/\sqrt{5}$. If the errors are identical within a pair, $\alpha = \beta$, the transfer function of either error has squared magnitude $|2 + L_a + L_b|^2 = 16/|t|^2$, with mean $2/\sqrt{5}$. Covariance linearity gives $(6 - 4\rho)/\sqrt{5}$ for arbitrary local correlation $\rho$.

For completeness, the bulk expansion controls the full finite path in the joint limit. Let $s^0$ be the normalized nominal envelope. Its maximum is $O(N^{-1/2})$, its discrete gradient has norm $O(N^{-1})$, and the nominal deviations of the squared links from unity weighted by $s^0$ have norm $O(N^{-1})$; these estimates follow from the sine ratios, including the endpoints where $s_j^0 = O((j + 1)N^{-3/2})$ or its reflection. The log ratios of perturbed to nominal amplitudes are partial sums of $\log(1 + \alpha_j) - \log(1 + \beta_j)$. With probability tending to one, all factors are positive and the maximal partial sum is $O_{\mathbb{P}}(\sigma\sqrt{N} + N\sigma^2)$, by the maximal inequality for centered independent pairs and the quadratic Taylor remainder. After normalization, $s_j/s_j^0 = 1 + o_{\mathbb{P}}(1)$ uniformly. Also $\max_j(|\alpha_j| + |\beta_j|) = o_{\mathbb{P}}(1)$. Thus changing the envelope and the inverse of $M$ multiplies the nominal $O(N^{-1})$ residual and the $O_{\mathbb{P}}(\sigma)$ local noise residual by $o_{\mathbb{P}}(1)$.

The finite inverse satisfies $\|M^{-1}\| \leq 1/2$; at the bounded nominal weights it also has exponentially decaying entries, by a finite-range Neumann series for $(M^\dagger M)^{-1}M^\dagger$. To replace the nominal inverse by the bulk convolution on the weighted noise, extend the noise to the infinite path and restrict the filtered vector to $0 \leq j < N$. Commuting the envelope through the nearest-neighbor operator gives a squared mean norm $O(\sigma^2/N^2)$ from its discrete gradient; the link deviations give the same bound, and missing end terms carry squared envelope weight $O(N^{-3})$. Applying the inverse bound makes these corrections $o_{\mathbb{P}}(N^{-1} + \sigma)$. The remaining cross term between the deterministic nominal return errors and the filtered centered noise has variance $O(\sigma^2/N^3)$, since the noise covariance operator is bounded and the maximum squared envelope weight is $O(N^{-1})$. The weighted quadratic noise term concentrates around its Fourier mean: the convolution coefficients decay exponentially, and independence across pairs with finite fourth moments bounds its variance by $O(\sigma^4 \sum_j (s_j^0)^4) = O(\sigma^4/N)$. Together with the exact reconstruction identity, these estimates prove Eq. (S58). Local common-mode errors preserve the prepared amplitude ratios exactly, but still change the reverse conversions and thus leave a nonzero quadratic cost.

**Classical phase jitter.** For the balanced classical drive let its relative phase be $\pi/2 + \delta$, with independent, unobserved, centered Gaussian jitter of standard deviation $\sigma_\phi$ per trial. At zero detuning the three-mode scattering matrix gives

$$Q(0, \delta) = \frac{2(1 - \cos\delta)}{4 + \sin^2\delta}, \qquad \overline{Q}(0) = \frac{\sigma_\phi^2}{4} + O(\sigma_\phi^4).$$

The observed Bernoulli probability is $p\overline{Q}(h)$, with the probability averaged before computing information. For small jitter and $h^2 \asymp \sigma_\phi$, symmetry and the resonant expansion give $1 - \mathcal{K} = \overline{Q}(0)/h^2 + (3 - p)h^2 + o(\sigma_\phi)$. Optimizing the bias therefore gives $1 - \mathcal{K}_{\mathrm{opt}} = \sqrt{3 - p}\,\sigma_\phi + o(\sigma_\phi)$. This classical noise cost is linear in phase width after bias optimization. It is a different comparison from the quadratic Holevo phase width of a smooth finite reference, whose visibility and response need not coincide.

**Bias adjustment without state recalibration.** At fixed nominal input, eliminating the two undetected modes at $h = 0$ gives source $2v^0(\alpha - \beta)$. The same bulk inverse yields $q/\sigma^2 \to (1 - \rho)/\sqrt{5}$ in probability for the resonant leakage $q$. Consider $0 < \sigma = o(N^{-1/4})$ and $\rho < 1$. The count law is even in $h$. Writing $Q(h) = \|S_D(h)\|^2 = q + \eta_2 h^2 + \eta_4 h^4 + O(h^6)$ gives $\eta_2 = 1 - \Delta_0 + o_{\mathbb{P}}(\sigma)$ and $\eta_4 = -1 + o_{\mathbb{P}}(1)$: the first-order link correction to $\eta_2$ is a centered linear functional with variance $O(\sigma^2/N)$ (bounded local resolvent filters and envelope weights), and its second-order remainder is $O_{\mathbb{P}}(\sigma^2)$ by the uniform resolvent bound. More explicitly, each term of the first derivative contains one link-error factor between bounded local kernels acting on the sine envelope, so its coefficient vector has norm $O(N^{-1/2})$. In the quadratic remainder, two such factors acting on nominal response vectors each have norm $O_{\mathbb{P}}(\sigma)$; terms with a squared local perturbation have the same order in the quadratic form by the fourth-moment bound. The intervening resolvents have uniformly bounded norms.

The fourth-order coefficient tends to that of the bulk directed response $h^2/(1+h^2)$. The analytic expansion is uniform near zero, since damping bounds the scattering resolvent and all its fixed-order derivatives.

At $h^2 \asymp \sigma$, substitution into $\mathcal{K} = Q'^2/[4Q(1-pQ)]$ gives excess deficit $q/h^2 + (3-p)h^2 + o_{\mathbb{P}}(\sigma)$. At fixed nonzero bias the limiting directed count law has strictly smaller information; biases tending to zero faster or slower than $h^2 \asymp \sigma$ cannot minimize this leading cost (either the leakage ratio or the detuning loss dominates). Hence at fixed $0 < p \leq 1$ the optimized nominal deficit on $|h| \leq 1$ satisfies

$$\Delta_{\mathrm{nom}} = \Delta_0 + 2\sqrt{(3-p)(1-\rho)/\sqrt{5}}\,\sigma + o_{\mathbb{P}}(\sigma). \tag{S61}$$

The singular case $\rho = 1$ has no leakage from the link mismatch and no such linear penalty. For independent errors, Eqs. (S58) and (S61) show that maintaining the inverse-square deficit is compatible with errors of order $N^{-1}$ after recalibration but requires errors of order $N^{-2}$ with bias adjustment alone. Fixed nonzero disorder eventually lies outside these controlled scaling limits; in particular the variance of accumulated independent log-ratio errors grows as $2k\sigma^2$ before higher-order corrections.

**Charge sectors and relative phase.** In the resonant interaction the conserved charge is $Q = n_{c_1} + n_{c_2} + n_{a_2}$. With one incident photon and detector occupation fixed to one, a component initially in sector $N$ ends with reference occupation $N-1$. Distinct sectors are orthogonal after tracing the reference. Consequently the detector probability and its response norm are weighted sums over initial $N$ sectors, with weights $P_N$. This statement concerns the reduced detector readout. At fixed $N$, the two bosonic rails carry the Schwinger spin $j = N/2$, and the relevant phase is their relative phase. A chiral Fock state $|0\rangle_+|N\rangle_-$ is binomial in the physical rails and obeys exact darkness. For a displaced bosonic reference the sector response must be evaluated with the same physical coupling in every sector. Substituting the separately matched fixed-$N$ asymptote into this sum does not give an exact Fano law. The fixed-fluctuation expansion above provides the stated asymptotic law with its moment assumptions.

**Fixed-charge bosonic comparison.** For $f(k) = \sqrt{2k/N}$, normalization fixes the hopping at half occupation. Equation (S52) gives $c_k = i^k\sqrt{\binom{N}{k}/2^N}$. The vector $F_1 c$ is the same normalized spin state with $N-1$ excitations. On that sector $M/4 = (1 + 1/(2N))\mathbb{I} - iX/(2N)$, where $X = c_1^\dagger c_2 + c_2^\dagger c_1$ uses the bosonic rail operators. In the symmetric and antisymmetric modes, $X$ is the occupation difference. Each excitation in the chiral superposition has equal weight in those modes. Hence

$$\eta_{\mathrm{tot}} = \sum_{j=0}^{N-1} \frac{2^{1-N}\binom{N-1}{j}}{(1+1/(2N))^2 + (2j-N+1)^2/(4N^2)}. \tag{S62}$$

The centered difference has second moment $N-1$ and fourth moment $3(N-1)^2 - 2(N-1)$. Writing the denominator as $1+u$, the identity $1/(1+u) = 1 - u + u^2/(1+u)$ yields $1 - \eta_{\mathrm{tot}} = 5/(4N) + O(N^{-2})$. This fixed-number result uses a different preparation from the displaced coherent phase reference.

**A common coupling across charge sectors.** Let $m = N_{\mathrm{mod}}$ and keep the physical coupling fixed, so $F_\ell = \sqrt{2/m}\,c_\ell$ on the harmonic rails. In the dark subspace the bright chiral mode is empty. The component with $n$ excitations in the other chiral mode is a fixed-number binomial state in the physical rails. Its response is

$$\eta_{n|m} = 4\frac{n}{m} \sum_{j=0}^{n-1} \frac{2^{1-n}\binom{n-1}{j}}{[1+(n+1)/m]^2 + [(2j-n+1)/m]^2}, \qquad n \geq 1. \tag{S63}$$

The expression follows from the return matrix on the $n-1$ sector, $M = 2[1+(n+1)/m]\mathbb{I} - (2i/m)X$, where $X = c_1^\dagger c_2 + c_2^\dagger c_1$. Its eigenvalue distribution in the chiral state is binomial. Distinct total-number sectors leave orthogonal reference states after detection, so $\eta_{\mathrm{tot}} = \sum_{n \geq 1} P_n \eta_{n|m}$, with $P_n$ the initial sector probabilities. Expanding at fixed centered fluctuations gives the leading scaled cost $5/4 + F/4$. The term $5/4$ remains for a fixed-number preparation, while the additional term reflects variation of the sector number at a common coupling.

## S5.3 Phase-reference visibility and transition errors

**Relation to Holevo phase-reference infidelity.** For a normalized two-rail state $c = \sum_{k=0}^{N} c_k\,|N-k,k\rangle$, the canonical phase visibility in a fixed phase convention is $|\sum_{k=0}^{N-1} c_k^* c_{k+1}|$. For aligned adjacent phases, or after

compensating their known differences, this becomes $\mathcal{V}_{\mathrm{ref}}(c) = \sum_{k=0}^{N-1} |c_k|\,|c_{k+1}|$. We use the aligned visibility below. Summation by parts gives

$$2\bigl(1 - \mathcal{V}_{\mathrm{ref}}(c)\bigr) = |c_0|^2 + |c_N|^2 + \sum_{k=0}^{N-1} \bigl(|c_{k+1}| - |c_k|\bigr)^2. \tag{S64}$$

For the sine envelope $c_k \propto \sin[\pi(k+1)/(N+2)]$, the boundary term is $O(N^{-3})$ and the discrete gradient sum equals $\pi^2/(N+2)^2 + O(N^{-3})$. In fact, the projection bound in Eq. (S55) gives

$$2(1 - \eta_{\mathrm{tot}}) \geq \Phi_N(p) \geq 2(1 - \mathcal{V}_{\mathrm{ref}}), \qquad p_j = |c_j|^2.$$

The second inequality follows term by term from $(p-q)^2/(p+q) \geq (\sqrt{p} - \sqrt{q})^2$, with the zero-over-zero term defined as zero. Hence $1 - \eta_{\mathrm{tot}} \geq 1 - \mathcal{V}_{\mathrm{ref}}$ in the stated resonant two-rail model. The factor of two in the gradient cost is essential. The ratio below compares aligned visibility and response; it is not bounded below by one. Thus $(1-\eta_{\mathrm{tot}})/[2(1-\mathcal{V}_{\mathrm{ref}})]$ approaches 1 for one-rail matching (0.9891 at $N = 256$) and $5/4$ for symmetric matching (1.2376 at $N = 256$). For the uniform state $|c_k| = (N+1)^{-1/2}$, $2(1 - \mathcal{V}_{\mathrm{ref}}) = 2/(N+1)$, giving the asymptotic ratio $\sqrt{5}/4 \simeq 0.559\,017$ ($0.559\,017$ already at $N = 8$–$256$).

## S5.4 A two-excitation microwave test

Consider two signal resonators coupled to an output through their respective storage modes. The exchange interaction is that of Eq. (1). For a direct hopping $J/(2\pi) = 25\,\mathrm{MHz}$ and equal loaded linewidths $g/(2\pi) = 50\,\mathrm{MHz}$, the proposed matched setting uses $g_0 = 2^{-1/4}J$, or $g_0/(2\pi) = 21.02\,\mathrm{MHz}$; the reference uses $g_0 = J$. These are design values for a narrowband interrogation. Unmonitored loss enters through the access branching fractions, with the couplings calibrated to the loaded linewidth. The comparison holds the excitation number fixed and varies the overall coupling amplitude. At $N = 2$ the matched and reference settings have the same harmonic ratio between successive transitions and the same dark reference state. The test probes the scattering response, while determining the asymptotic exponent requires measurements across excitation sectors.

For $p = 0.35$, $\Omega/g = 40$ and bias $h = -0.05$, a model with false-click probability $1 \times 10^{-6}$, relative sideband transmission 0.01 and independent unobserved Gaussian relative-phase jitter of standard deviation 0.01 rad gives normalized count-information fractions $\mathcal{K} = 0.635\,615$ and $0.604\,409$ for the matched and reference settings, respectively. For rail occupations indexed by $j, k$, the jitter multiplies $\rho_{jk}$ by $\exp[-\sigma_\phi^2(j-k)^2/2]$. The carrier has unit transmission, and all other harmonics have the stated sideband transmission. False clicks act independently, so $P = d + (1-d)pQ$ for false-click probability $d$ and transmitted probability $Q$ before access loss. The information fractions combine the local slopes and click probabilities under this noise model. A test of the information requires measuring the click rate and its derivative, for example at biases on either side of $h$ with independently calibrated access. A difference in click rates at one bias alone tests the scattering law. Preparation, reset and calibration determine the total acquisition time.

**Preparation and verification.** At $N = 2$ the common dark state is $(|2,0\rangle + i\sqrt{2}\,|1,1\rangle - |0,2\rangle)/2$. A conceptual preparation loads $|2,0\rangle$ and applies a balanced phase-controlled exchange between the storage modes. Number measurements verify populations, and a phase-sensitive interference measurement verifies their relative coherence independently of the dark-port test. If the prepared-state fidelity is $\mathcal{F}$, its contribution to the registered background is bounded by $p(1-\mathcal{F})$ in the ideal dark model. Independent storage loss at rate $\gamma_c$ per excitation gives a no-loss probability $e^{-2\gamma_c t}$ over preparation and interrogation time $t$. The timing and fidelity must be measured for a chosen device.

**Direct scattering contrast.** At $h = -0.40$, the same noise and access model gives click probabilities $P_{\mathrm{m}} = 0.032\,666\,7$ and $P_{\mathrm{r}} = 0.031\,588\,4$ for the matched and reference settings. Independent binomial samples of $R$ shots per setting give variance $[P_{\mathrm{m}}(1-P_{\mathrm{m}})+P_{\mathrm{r}}(1-P_{\mathrm{r}})]/R$ for their estimated difference. Equating the predicted contrast to three standard errors gives

$$R = \frac{9[P_{\mathrm{m}}(1 - P_{\mathrm{m}}) + P_{\mathrm{r}}(1 - P_{\mathrm{r}})]}{(P_{\mathrm{m}} - P_{\mathrm{r}})^2} \simeq 4.81 \times 10^5.$$

This requires about 9.6 s of counting over the two settings at an assumed repetition rate of 100 kHz. The contrast tests the scattering probabilities rather than the local information. The timing assumes independent shots and stable, calibrated access and excludes preparation, reset and calibration.

**Statistical cost of the slope comparison.** The information comparison requires measurements at three biases for each configuration. Let $P_-, P_0, P_+$ be the registered probabilities at $h-a, h, h+a$ with $h=-0.05$ and $a=0.02$. The finite-difference slope is $s=(P_+-P_-)/(2a)$ and the estimated information fraction is $\mathcal{K}_a = s^2/[4pP_0(1-P_0)]$. For independent binomial samples of $R$ shots at each bias, first-order propagation gives

$$R\,\mathrm{Var}(\widehat{\mathcal{K}}_a) \simeq \mathcal{K}_a^2 \left[ \frac{P_+(1-P_+)+P_-(1-P_-)}{a^2 s^2} + \frac{(1-2P_0)^2}{P_0(1-P_0)} \right]. \tag{S65}$$

The finite-difference fractions are $0.634\,728$ and $0.603\,597$ for the matched and reference settings. Their predicted difference equals three estimated standard errors at approximately $5.54\times 10^7$ shots per bias and configuration. This estimate uses six settings, hence about $3.32\times 10^8$ shots in total. At an assumed repetition rate of 100 kHz, counting alone takes about $3.32\times 10^3$ s. The calculation excludes systematic calibration errors, preparation, reset and filter tuning. It estimates a difference in finite-difference information at fixed excitation number. Establishing the scaling exponent requires measurements across excitation sectors.

## S5.5 Spatial representation of the resonant sector

The resonant transfer law can also be tested in a linear array. Let $A_j, B_j$ denote a photon in modes $0,1$ with rail occupations $(N-j,j)$, and $D_j$ a photon in mode 2 with occupations $(N-1-j,j)$. In the order $A_0, B_0, D_0, A_1, \ldots, D_{N-1}, A_N, B_N$ the generator is a chain of $3N+2$ sites. The bonds from $A_j$ through $A_{j+1}$ are $g(1, f_1(N-j), f_2(j+1))/2$, followed by the final $A_N, B_N$ bond of strength $g/2$. Each site has linewidth $g$ and the $B_j$ sites alone receive the shift $gh$.

A phase-resolved transmission measurement from the $A$ to the $D$ sites reconstructs the detector amplitude by coherently combining input columns with weights $c_j$. Relative port phases and gains must be calibrated before taking the squared norm. This emulates the resonant transfer law and its scaling, while the spatial encoding does not reproduce the preparation cost or backaction of a quantum reference. Photonic Fock-state lattices and microwave resonator arrays provide precedents for the spatial implementation [8, 9].

## S5.6 Signed readout and resource accounting

For one reference excitation the resonant binary likelihood is

$$P(h) = \frac{ph^2}{2(1+h^2)}, \qquad I_{\mathrm{click}}(b) = \frac{2p}{(1+b^2)^2[1+(1-p/2)b^2]}, \quad b \neq 0. \tag{S66}$$

The second expression is the Fisher information for a small signed shift about a known bias $b$. At zero bias, $P(h)=P(-h)$, so no number of independent binary trials distinguishes the two signs. At a nonzero bias, $K$ independent preparations yield information $KI_{\mathrm{click}}(b)$. The local information alone does not determine a finite-sample error.

For a bounded signed estimation example, let the unknown shift about the bias lie in the monotone interval $[-0.05, 0.05]$. With independent false-click probability $d$, the observed click probability is $P_d = d + (1-d)p\|S_D(h)\|^2$. The binomial maximum-likelihood estimate is obtained by inverting this probability and clipping to the interval. Its finite-sample mean squared error can differ from the local Cramér–Rao bound, especially when the estimate reaches an endpoint. The simulation in Fig. S3 compares this error for three reference sizes with the local bounds. The reciprocal curve uses the stationary single-photon benchmark $\mathcal{C}_{\mathrm{sym}}(p) = 8c(1-c)$, where $p(1+c)^3 = 8c$ on the small-root branch [10]. It assumes ideal detection and excludes reference preparation, giving an optimistic local unbiased bound. It is not a finite-sample risk bound for the clipped estimator.

Each trial uses one probe and $N$ reference excitations. Dividing the limiting information by $N+1$ counts prepared excitations, whereas an energy comparison weights the reference by its frequency. Neither normalization includes the work or time required to prepare, calibrate and reset the reference. The stationary reciprocal benchmark therefore serves as a per-probe comparison at the same access, rather than a bound on performance at equal total resource cost.

# S6 Numerical methods

The fixed-charge chain is solved in its complete conserved sector. For displaced bosonic references, convergence is checked by increasing the total recoil cutoff. For the finite-frequency calculation, the harmonic cutoff is increased independently.

A truncation check uses the residual of the padded harmonic solution. In units $g=1$, the real-frequency operator is Hermitian minus $i\mathbb{I}/2$, so its inverse has norm at most 2. If $x_K$ and $d_K$ are the padded solution and its bias derivative, with residual norms $r_x = \|\mathsf{L}x_K - u\|$ and $r_d = \|\mathsf{L}d_K + P_1 x_K\|$, then $\|x - x_K\| \leq 2r_x$ and

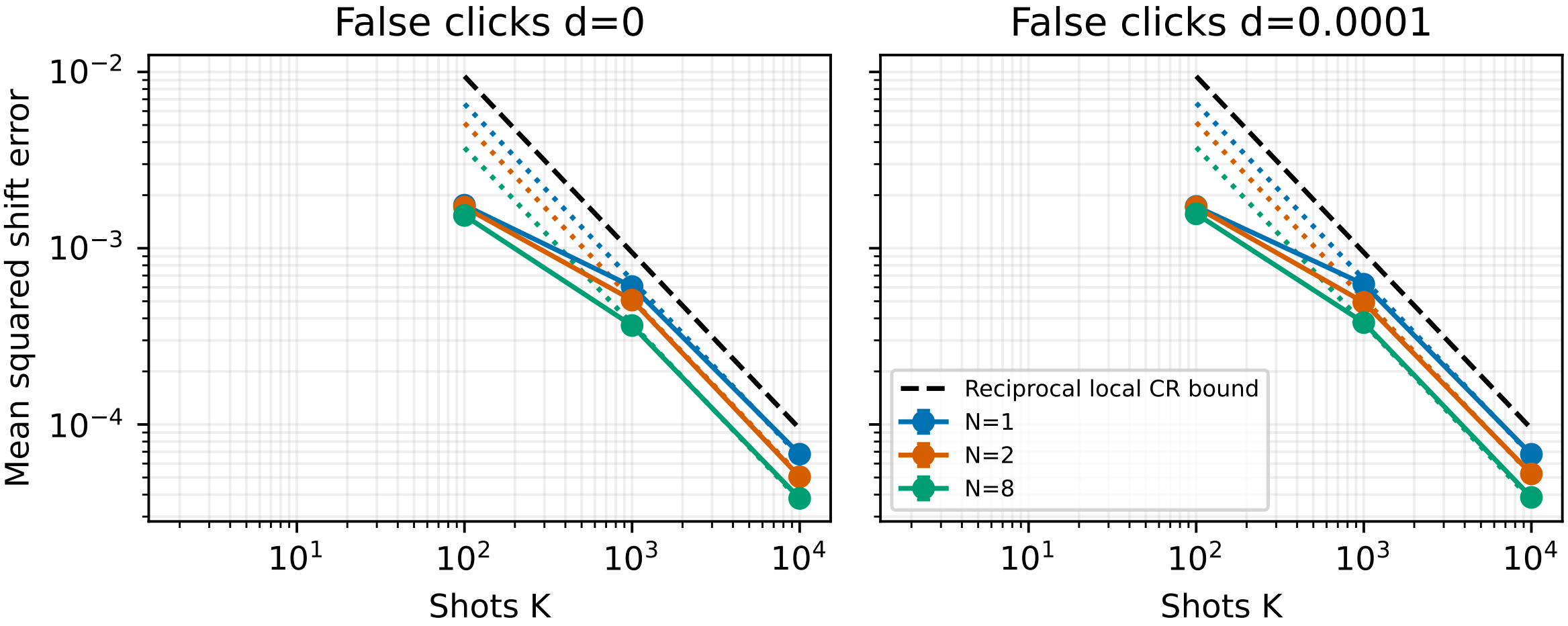


Figure S3: **Signed estimation at finite sample size.** Mean squared error for uniform dark references at known bias 0.15 and shift 0.01, with access $p = 0.81$. Points show the Monte Carlo mean and its standard error over 4000 repetitions at each setting. The false-click probabilities are zero and $1 \times 10^{-4}$. Dotted lines show the local Cramér–Rao bounds of the count model. The dashed line is the ideal stationary reciprocal local bound at the same access. The estimator is restricted to the stated monotone interval and may be biased at its endpoints.

$\|\partial_h x - d_K\| \leq 2(r_d + 2r_x)$. The residual is evaluated on the first omitted harmonic shell. This bound controls truncation; floating-point optimization alone does not certify global optimality.

# References


[1] Šafránek, D. Discontinuities of the quantum Fisher information and the Bures metric. *Physical Review A* **95**, 052320 (2017).

[2] Shirley, J. H. Solution of the Schrödinger equation with a Hamiltonian periodic in time. *Physical Review* **138**, B979–B987 (1965).

[3] Sambe, H. Steady states and quasienergies of a quantum-mechanical system in an oscillating field. *Physical Review A* **7**, 2203–2213 (1973).

[4] Bloch, F. & Siegert, A. Magnetic resonance for nonrotating fields. *Physical Review* **57**, 522–527 (1940).

[5] Bukov, M., D'Alessio, L. & Polkovnikov, A. Universal high-frequency behavior of periodically driven systems: from dynamical stabilization to Floquet engineering. *Advances in Physics* **64**, 139–226 (2015).

[6] Eckardt, A. Colloquium: atomic quantum gases in periodically driven optical lattices. *Reviews of Modern Physics* **89**, 011004 (2017).

[7] Berry, D. W. & Wiseman, H. M. Optimal states and almost optimal adaptive measurements for quantum interferometry. *Physical Review Letters* **85**, 5098–5101 (2000).

[8] Yang, J. *et al.* Realization of all-band-flat photonic lattices. *Nature Communications* **15**, 1484 (2024).

[9] Underwood, D. L. *et al.* Imaging photon lattice states by scanning defect microscopy. *Physical Review X* **6**, 021044 (2016).

[10] Deuyekbe, J., Tchodimou, C., Djorwé, P. & Nana Engo, S. G. Reciprocity bounds quantum sensing of local frequency shifts in passive networks (2026). Preprint, version 1, 20 December 2026, `2612.33601`.


\end{document}